\documentclass{aa}
\usepackage{graphicx}
\usepackage{newtxtext,newtxmath}
\usepackage{xspace}
\usepackage{bm}
\usepackage{longtable}
\RequirePackage[colorlinks=true,linkcolor=blue,citecolor=blue,urlcolor=blue]{hyperref}

\newcommand{\msun}{\,M$_{\odot}$\xspace}
\newcommand{\msunx}{\,M$_{\odot}$}

\newcommand{\param}[1]{} 

\begin{document}


\title{VESTRAL: resolved ISM, sub-parsec, star-by-star cosmological simulations of high-redshift galaxy formation}
\titlerunning{Introducing the VESTRAL Simulations}
\author{Dylan Nelson$^{1,2}$\thanks{E-mail: dnelson@uni-heidelberg.de} 
\and Matthew C. Smith\inst{3} 
\and Annalisa Pillepich\inst{4}
\and Ravishankar Anirudh\inst{4,5} 
\and Bipradeep Saha\inst{4,5}
\and \\Eric Rohr\inst{3}
\and Shalini Kurinchi-Vendhan\inst{4,6}
\and Akanksha Kapahtia\inst{4}
\and Chris Byrohl\inst{1,7}
\and Kiara Jacob\inst{1}
\and Aron Kordt\inst{1}
\and \\Simon C. O. Glover\inst{1}
\and Ralf Klessen\inst{1}
}

\institute{Universit\"{a}t Heidelberg, Institut f\"{u}r Theoretische Astrophysik, Zentrum f\"{u}r Astronomie, AU-Str. 2, 69120 Heidelberg, Germany \label{1}
\and Universität Heidelberg, Interdisziplinäres Zentrum für Wissenschaftliches Rechnen, INF 205, 69120 Heidelberg, Germany \label{2}
\and Max-Planck-Institut f\"{u}r Astrophysik, Karl-Schwarzschild-Str. 1, 85741 Garching, Germany \label{3}
\and Max-Planck-Institut f\"{u}r Astronomie, K\"{o}nigstuhl 17, 69117 Heidelberg, Germany \label{4}
\and Fakultät für Physik und Astronomie, Universität Heidelberg, Im Neuenheimer Feld 226, 69120 Heidelberg, Germany \label{5}
\and McWilliams Center for Cosmology and Astrophysics, Carnegie Mellon University, Pittsburgh 15213, United States of America \label{6}
\and Kavli Institute for Particle Astrophysics \& Cosmology, P.O. Box 2450, Stanford University, Stanford, CA 94305, USA \label{7}}

\abstract{
We introduce VESTRAL, a new series of high-resolution cosmological hydrodynamical simulations of high-redshift galaxy formation. This simulation suite includes $\sim 35$ galaxies across $\sim 11$ zooms, evolved down to $z=5.5$ with stellar masses from $10^5$\msun to $10^9$\msun, and halo masses from $10^8$\msun to $10^{10}$\msun, as well as their many progenitors at earlier times. Our physical model is designed for ultra-high-resolution single-star galaxy formation simulations that explicitly resolves the full phase structure of the ISM as well as feedback from individual supernovae. It incorporates non-equilibrium cooling and chemistry, star formation with explicit IMF sampling, and star-by-star stellar evolution models for mass and metal return, tracking 27 individual species, as well as radiation and feedback energetics. We also model the formation, growth, dynamics, and feedback from intermediate to supermassive black holes. We achieve $\sim 3$\msun baryon mass resolution, resulting in sub-parsec spatial resolution in the star-forming interstellar medium (ISM). Our galaxy sample exhibits a rich phenomenology: highly variable star formation histories, strong feedback-driven outflows and periods of temporary quiescence, porous and clumpy ISM structure, mergers and strong dynamical interactions, rapid early metal enrichment, thin gaseous disk morphologies, and ultra-compact star clusters and nuclear disks. We present a broad overview of the simulation results over the first billion years of cosmic time, focusing on connections with recent high-redshift JWST observations.
}


\maketitle


\section{Introduction}

Structure formation in the early Universe leads to the birth of the first, Pop III stars \citep{klessen23}. Simultaneously, the seeds of the first supermassive black holes collapse \citep{inayoshi20} and produce luminous quasars \citep{fan23}. Ionizing photons from stars and AGN in the first galaxies initiate the Epoch of Reionization \citep[EoR;][]{barkana01}, coupling high-redshift galaxies to their large-scale environments \citep{robertson22}. The resulting co-evolution of stars, black holes, and gas from $z \sim 25-5$ is a unique astrophysical laboratory.

Our observational knowledge of high-redshift galaxies is being rapidly reshaped \citep{stark25}. Recently, it has become possible and even commonplace for observations to probe galaxy populations forming within the first billion years ($z \gtrsim 5.5$). In particular, the James Webb Space Telescope (JWST) offers unprecedented sensitivity and access to the rest-frame optical emission from high-redshift galaxies. Together with the Atacama Large Millimeter/sub-mm Array (ALMA), capable of probing the cooler gas components of galaxies, these observatories have launched an exciting new era of empirical data at high redshift. 

Observations suggest that high-redshift galaxies can have especially bursty and/or highly episodic star formation histories \citep{endsley24}, with evidence for rejuvenation \citep{witten25}. Their spectra are frequently dominated by young stars, that excite strong emission lines \citep{withers23,yang23} due to hard ionizing spectra and high ionization states \citep{sanders23}. Given their young ages, early galaxies are also relatively low metallicity and dust-poor \citep{nakajima23,curti24}. They can host extremely metal-poor stars \citep{topping24}, and peculiar metal abundances incompatible with local enrichment patterns \citep{bunker23} suggests enrichment from high-mass stellar winds \citep{cameron23}. Low-mass galaxies can be quenched at these epochs \citep{looser23}, potentially due to feedback-driven outflows \citep{bluck24}. Rotationally supported, disk-like morphologies are present just $500-600$ Myr after the Big Bang \citep{robertson23, huertascompany24, rowland24, fujimoto25}. Galaxies are \textit{small} at $z \sim 6-10$, with high star formation rate surface densities \citep{morishita24} and compact half-light radii of only $100 - 200 \rm{pc}$ \citep{ormerod24}.

The unique conditions of high-redshift galaxies have led to a number of distinct classes, with puzzling physical properties and origins. As an exemplar, little red dots \citep[LRDs;][]{matthee24} are ultra-compact red sources with broad emission lines that have been interpreted as accreting supermassive black holes (SMBHs), i.e. active galactic nuclei \citep[AGN;][]{greene24}. In at least some cases, time variability of broad-line equivalent widths supports this interpretation \citep{furtak24}, and inferred accretion rates can approach or even exceed Eddington \citep{deugenio25}. More broadly, JWST inferences of SMBH masses imply black hole to stellar mass ratios as large as $M_{\rm SMBH} / M_\star \sim 0.1$, above local relations \citep{pacucci24}. Although suggestive of efficient black hole seeding mechanisms and/or early growth channels \citep{natarajan24,jeon25}, significant systematic uncertainties complicate these interpretations \citep{li25}. Low-luminosity broad-line AGN and moderate mass SMBHs are also present and already common at high redshift \citep{harikane23,kocevski23}.

JWST is also a demographics machine, revealing that bright, high-mass galaxies are abundant even at $z > 8$ \citep{finkelstein23, labbe23}. An accurate census of galaxies is complicated by many factors, such as gas emission lines biasing fits due to their contribution to broadband fluxes \citep{tacchella23b}. Nonetheless, the high number counts may be in tension with some, although not all, theoretical models \citep{vijayan21, mauerhofer23}. 

Observations from ALMA provide powerful and complementary information on EoR-era galaxies. In particular, the strong $158 \mu m$ [CII] emission line \citep{maiolino05} traces multi-phase gas, from cold, to warm/neutral, to ionized \citep{lagache18}. It is a bright probe that directly correlates with galaxy star formation rate \citep{vallini15,leung20}. ALMA has also enabled the surprising detection of extended [CII] halos around high-redshift galaxies \citep{fujimoto20}. This enables direct imaging of the CGM in gas emission at these redshifts \citep[e.g. in the ALPINE and REBELS surveys;][]{lefevre20,bouwens22}, complementing resonantly scattered Lyman-$\alpha$ halo emission in the rest-frame optical \citep{farina19,byrohl20}. Extended CGM emission may signpost feedback-driven outflows transporting metals out of the ISM while contributing to heating and ionization of extended gas \citep{pizzati23}, while mergers and gravitationally-driven galaxy interactions will also contribute \citep{ginolfi20b}.

Overall, it is becoming clear that assessing the abundances and even moreso the physical properties of high-redshift galaxies benefits enormously from the predictions made available from current, and public, state-of-the-art simulations and models \citep{nelson15b,mcalpine16,nelson19a,katz23,garaldi24,helly26}. Interpreting the observable and intertwined signatures of galaxy assembly, feedback, radiation, and the baryon cycle at high-redshift requires sophisticated theoretical models.

Although all large-volume cosmological simulations capture the high-redshift galaxy population, evolving these models to $z=0$ is a significant computational challenge \citep{ni24}. As a result, simulations that focus on galaxy formation only through the end of reionization (i.e. stopping at $z-5-6$) shift this balance, and can significantly increase the numerical resolution \citep{ma18,kannan25}, volume and so statistics \citep{wilkins16}, and/or physical model complexity \citep{katz25}.

Full radiation-hydrodynamics simulations of cosmic reionization that encompass large volumes and also begin to resolve the formation of individual galaxies include CROC \citep{gnedin14}, Renaissance \citep{oshea15}, Aurora \citep{pawlik17}, SPHINX \citep{rosdahl18}, THESAN \citep{smith22,kannan22,garaldi22}, and most recently SPICE \citep{bhagwat24}. Other full box projects such as FiBY \citep{johnson13}, FOREVER22 \citep{yajima22}, and MARIGOLD \citep{khatri25} omit radiation but focus on the formation and evolution of EoR-era galaxies. Such $\sim 10-100 \,\rm{cMpc}^3$ volumes provide statistics and the ability to make robust comparisons with observational samples.

The alternative is individual zoom simulations of specifically constructed samples of galaxies. These can also include on-the-fly RT to self-consistently capture the radiation-gas interactions: SERRA \citep{pallottini22}, Pandora \citep{martinalvarez23,martinalvarez26} and Azahar \citep{yuan25,martinalvarez27}, MEGATRON \citep{katz25,katz26}, and the recent THESAN-ZOOM suite \citep{kannan25}. All employ different models for high-redshift galaxy physics, and it is increasingly clear that details such as star formation histories and outflow properties are sensitive to the interplay of resolution, stellar feedback, chemistry and cooling, and star formation \citep{smith21,richings22,kang25}. Other key properties of galaxies such as their metal distributions and UV luminosities are also intricately linked to stellar physics: from formation \citep[efficiencies, the IMF;][]{ceverino24,jeong25} to death \citep[nucleosynthesis, remnant fates, ejecta;][]{hirai25,garcia25}. However, modeling the small-scale structure and complex physics of star-forming gas motivates the need for parsec or even sub-parsec resolution. Similarly, capturing the detailed evolution and properties of stellar populations pushes us towards an accounting of individual (massive) stars. These are grand challenge problems in computational galaxy formation.

Isolated, non-cosmological galaxy simulations have been able to reach the $\sim 1$\msun resolution regime for low-mass dwarfs for several years. These have demonstrated the concept of single-star models \citep{emerick19}, and the importance of capturing variable interstellar radiation fields \citep{hu17,smith18,tress26}. By resolving the sites and dynamics of star formation, they can probe effects such as runaway stars \citep{steinwandel23}. For example, the GRIFFIN project includes unsoftened gravitational dynamics and the resulting star cluster formation \citep{lahen23,lahen25}, nuclear star formation \citep{partmann25}, and black hole growth \citep[RABBITS simulations;][]{liao24}. By resolving the phase structure of the interstellar medium, they can better model galactic-scale outflows \citep{steinwandel24a}, cosmic ray transport processes \citep[CRISPy model;][]{thomas25}, on-the-fly radiative transfer i.e. true photoheating and photoionization \citep[RIGEL model;][]{deng24,deng25}, plus non-equilibrium chemistry and dust processes \citep{hu16,hu19}. Extending these idealized disk simulations to cosmological initial conditions is a formidable challenge, in large part due to the computational expense.

Single-star cosmological galaxy simulations are the current state-of-the-art. In particular, the LYRA model is designed around $\sim 4$\msun baryonic mass resolution, enabling it to form individual stars discretely sampled from the IMF, to track the evolution of each massive star, and to resolve each supernova blast wave \citep{gutcke21}. The resulting LYRA simulations include several fully cosmological dwarf galaxies that explore the impact of inhomogeneous Pop III enrichment at early times, and yet are run all the way to $z=0$ \citep{gutcke22,gutcke22b}. LYRA is implemented within the AREPO moving-mesh code.

The EDGE simulations \citep{rey19,agertz20}, as well as their combination with the star-by-star INFERNO model \citep{andersson23,andersson25} are a second notable example. They use the RAMSES-RT adaptive mesh refinement code, reach stellar (baryonic) mass resolutions as low as $\sim 20$\msun, and have also focused on simulating ultra-faint dwarf galaxies down to $z=0$. The inclusion of multi-frequency RT in some EDGE simulations has shown its impact in heating the ISM and CGM, thereby regulating star formation, reshaping outflows and other key characteristics of the baryon cycle \citep{rey25}.
The RIGEL model has recently been applied to fully cosmological simulations \citep{deng26}, likewise focusing on $z=0$ ultra-faint dwarfs. They reach a baryonic mass resolution of $\sim 18$\msun, and include on-the-fly RT, emphasizing the important role of non-uniform large-scale radiation fields during reionization.

Finally, the SIEGE simulations \citep{calura22,pascale23,calura25} include several halos run down to $z \sim 6$ at a dark matter mass resolution of $\sim 160$\msun i.e. baryonic mass resolution of $\sim 27$\msun. The RAMSES-based model similarly forms individual stars via sampling of the IMF, and incorporates a delayed-cooling stellar feedback method for individual massive stars. Highly resolved star formation leads to the efficient formation of $\sim$\,parsec size stellar clumps, that may be progenitors of present-day globular clusters \citep{pascale25}.

In this work we present the VESTRAL galaxy formation project: $\sim 3-24$\msun, $\lesssim 1$\,parsec resolution, single-star, cosmological simulations. We showcase its outcome with a suite of galaxy simulations that span a wide range of masses throughout the Epoch of Reionization. The rest of this paper is organized as follows: Section \ref{sec_methods} details our methodology, including the physical model (Section \ref{sec_model}), the numerical code (Section \ref{sec_code}), and the galaxy sample (Section \ref{sec_sample}). Our results are given in Section \ref{sec_results}, and we conclude and summarize in Section \ref{sec_conclusions}.


\section{Simulations} \label{sec_methods}

\subsection{The VESTRAL physical model} \label{sec_model}

The VESTRAL model is based on Imladris \citep{smith26}, that itself builds on previous developments \citep{smith18,smith19,smith21}. It is designed for ultra-high-resolution $\sim 1-100 $\msun baryon mass resolution simulations. The corresponding spatial resolution of star-forming gas is typically $\sim 1$\, parsec or better. This enables it to explicitly resolve the phase structure of the ISM and CGM, as well as the energy release from individual supernovae and the resulting galactic-scale outflows. The cooling, chemistry, star formation, and stellar feedback physics of VESTRAL comes directly from the Imladris model \citep{smith26}, and we briefly review the key details below. Furthermore, VESTRAL incorporates additions and modifications for our cosmological simulations, including the redshift-evolving UVB, and adds supermassive black hole physics, as we now describe.

\subsubsection{Cooling and chemistry}

For cooling we use a non-equilibrium primordial (H and He) chemistry, coupled to tabulated metal cooling, based on the Grackle chemistry and cooling library \citep{smith17}. We use the 9 species network and explicitly follow H, H$^+$, H$^-$, H$_2$, H$_2^+$, He, He$^+$, He$^{++}$, and e$^{-}$. We assume a time-variable and spatially uniform UV + X-ray background (UVB), adopting the \citet{fg20} model with rescaled photo-heating rates to better match the observed IGM temperature evolution \citep{gaikwad21}. The FG20 UVB has a rapid onset i.e. `turns on' at $z \sim 8$.

The metal cooling tables are based on new calculations for collisional and photo-ionization processes and assuming ionization equilibrium in the presence of the UVB, run with CLOUDY \citep[v23;][]{chatzikos23}. We use single-zone mode and iterate to equilibrium, with no radiatively induced processes \citep[following][]{wiersma09}, adopting \citet{grevesse10} abundances, and including CMB heating. In the CLOUDY calculations we omit molecular H$_2$, as it is not guaranteed to be in equilibrium across the full density-metallicity space resolved by these simulations \citep[see additional discussion in][]{glover12,krumholz12,ploeckinger20}. Instead, we can include H$_2$ cooling directly via Grackle. Similarly, and in contrast to Imladris, we omit cosmic rays. Our fiducial Grackle chemistry solver does not include cosmic ray (CR) heating or ionization, so including them in the CLOUDY models would lead to inconsistent free electron abundances. In addition, the CR ionization rate in the high-redshift galaxy regime of our simulations is theoretically uncertain and not empirically constrained.

When accounting for photoionization from the UVB, our CLOUDY models include a density (and frequency) dependent shielding at high densities \citep[following][]{bird14,rahmati13,nelson23}. This is needed in order to avoid over-ionization of metals and an incorrect free electron abundance, and thus incorrect metal cooling rate, that would occur if metals were optically thin to the UVB at all densities. During the simulation itself we use Grackle self-shielding for both HI and HeI \citep[based on the results of][]{rahmati13}, but ignore HeII ionization and heating from the UVB\param{GrackleSelfShieldingMethod}. This is the most self-consistent choice, given the similar ionization potentials of HI and HeI, while HeII is treated as optically thick since HeII ionization requires the hard spectra of quasars at $z<6$. Self-shielding of molecular H$_2$ is based on the fits of \citet{wolcott19}.

In addition to the radiation of the UVB, we also include local radiation fields from stars (described below). We extend Grackle to include the heating from the photo-dissociation of H$_2$ by Lyman-Werner photons, and the UV pumping of H$_2$ \citep[see Appendix A of][]{smith26}. Overall, this treatment of radiative cooling lets our simulations reach temperatures down to that of the CMB, improving upon the $\sim 10^4$\,K temperature floor of large-volume models like TNG. We adopt an initial metallicity floor of $Z_0 = 10^{-4} Z_{\rm sun}$ \citep{bromm01}, representing a low-level of unresolved early enrichment from Pop III stars \citep[with abundances from][]{asplund21}, and do not include specialized Pop III IMF or enrichment models\param{MinimumMetallicityOnStartUp}.

Our choices in the CLOUDY physics are designed to be as self-consistent as possible with the non-equilibrium Grackle solver used within the hydrodynamical simulation, particularly with respect to the free electron abundance and ionization states. As the CLOUDY calculations are only used for metal cooling, ignoring dust and photoelectric (PE) heating on dust is justified since it will have a minimal impact on the metals. This could be modeled, since we compute a time and space-varying FUV radiation field on-the-fly \citep{smith21}. Dust could also impact metal cooling by further attenuating the UVB, but at sufficiently high column densities that local sources are likely to dominate regardless. During the simulation, our PE heating model assumes an empirical metallicity-dependent dust to gas ratio \citep[DGR;][]{remy14}. This dust value impacts dust-related processes in Grackle such as H$_2$ formation, gas-dust grain heating, PE heating, and recombination onto dust grains. We adopt a heating rate $\Gamma_{\rm PE}$ that scales linearly with DGR, and so neglect any role of changes in the dust grain size distribution or PAH-to-dust ratio with metallicity. These in turn depend on the local radiation field, that self-consistently combines the UVB and local stellar sources.

The Grackle-based metal cooling is based on a single set of CLOUDY calculations at solar metallicity that are then linearly rescaled. Incorporating a realistic dust abundance in CLOUDY would therefore require yet another dimension in the tables. Given the significant uncertainties at high redshift, i.e. that our dust relations come from the Milky Way or at best local galaxy samples, we exclude dust when creating the tabulated metal cooling rates.

\subsubsection{Star formation}

The process of gravitational collapse becomes unresolved in our simulations long before the scale of an actual star is reached. We therefore define gas that is locally unstable to gravitational collapse as star-forming. In particular, stars can form when the local (per-cell) Jeans mass $M_{\rm J} = \pi^{5/2} c_{\rm s}^3 / (6 G^{3/2} \rho^{1/2} )$ falls below a value $N_{\rm J}$ times the gas cell mass. We adopt $N_{\rm J} = 8$\param{SfrCritJeansMassN} for our fiducial simulations, i.e. star-formation occurs when the Jeans length is no longer resolved by two cell lengths or more. At this point, star formation proceeds with a constant efficiency of $\epsilon_{\rm SF} = 1$\param{SfrEfficiency} per free-fall time $t_{\rm ff} = (3 \pi / 32 G \rho)^{1/2}$. The resulting star formation rate (SFR) is $\dot{\rho}_\star = \epsilon_{\rm SF} (\rho / t_{\rm ff})$. The difference between our maximal value of 100\% and other common choices such as a constant 2\%, or variable virial-parameter schemes, is minor \citep{smith26}. To avoid unresolved collapse and facilitate the prompt conversion of gas into stars at high densities, gas is immediately converted into stars\param{SFR\_MCS\_FORCE=1} when the ratio $(M_{\rm J} / m_{\rm gas}) < 1/2$\param{SfrForceJeansMassN}, or when the physical gas density exceeds $n > 10^6 \rm{cm}^{-3}$\param{ForceDensThreshold}. This upper threshold is chosen to avoid gas at higher densities, where we do not model much of the necessary chemistry, and to approximately match the gravitational force resolution between (adaptive) star-forming gas and (constant) newly formed collisionless stars. In either case, a newly formed star waits a free-fall time before its evolutionary i.e. feedback processes begin.

Gas with a given SFR stochastically converts into collisionless stellar particles. Instead of treating star particles as single stellar populations (SSPs), we explicitly sample individual stars from the \citet{kroupa01} initial mass function (IMF). We consider stars from $0.08$\msun\param{MinimumIMFStarMass} to $150$\msun\param{MaximumIMFStarMass}, storing and keeping track of those above either $5$\msun (L15 and below) or $3$\msun (L16) individually\param{MinimumImportantStellarMass}. Our lower resolution runs (L13 and L14) store such massive stars as discrete members of more massive stellar particles. In contrast, our high resolution `single star' or `star-by-star' runs (L15 and L16) represent all individual massive stars as individual star particles, while other star particles represents the combined populations of lower mass stars. These unresolved star particles have the same mass as the mean particle mass of the individual stars,\footnote{For a minimum resolved stellar mass of $5$\msun and a maximum IMF sampled mass of $150$\msun, individual star particles have an average mass of $14$\msun (L15) or $3$\msun (L16), slightly better than (or equal to) the gas mass resolution.} or the mean target gas cell mass, whichever is smaller. 

The formation of massive stars can require more mass than available in the originating gas cell. In this case, we obtain this mass from neighboring gas cells. Momentum, metals, and other conserved quantities are also accreted into the newly formed star.

\subsubsection{Stellar evolution and yields}

Stellar mass and metal return, radiation and energetics use star-by-star stellar evolution models. As a function of zero age main sequence (ZAMS) mass and metallicity, we tabulate and use the: stellar lifetimes, ionizing photon ($>13.6$\,eV) rate, luminosity in the $6-11.2$\,eV and $11.2-13.6$\,eV (Lyman-Werner) FUV (PE) bands, the end-of-life fate, and yields. These include (`early') stellar winds from massive and AGB stars, and SN ejecta. All mass return occurs instantaneously at end-of-life. The momentum and energy released in AGB winds are minimal, so we include only metals from this channel. We consider the radiative contributions for these three channels only for stars above 5\msun, where it is non-negligible.

The stellar tracks including yields are from PARSEC v2 for non-rotating stars \citep{nguyen22,costa25}.\footnote{In the future, we can explore more complex stellar evolution models, particularly those also including the role of binary stars from e.g. SEVN \citep{spera19,mapelli20,iorio23}, with radiative outputs from GALSEVN \citep{lecroq24}.} Radiative outputs are computed from the stellar tracks by generating stellar spectra using various libraries. To do so, we interpolate within a spectral library given effective temperature, bolometric luminosity, surface gravity, and metallicity along each track. We use spectra from either Tlusty \citep[including OSTAR2002 and BSTAR2006;][]{lanz03,lanz07} or Kurucz \citep{castelli04}, when within their bounds, or a blackbody spectrum otherwise. For all three radiative outputs we opt to use main sequence time-average (constant) values over the lifetime of a star, excluding post-main sequence evolution that we find to have negligible impact due to its short time scales. Since the ionizing rate $Q_{\rm HI}$ does not evolve significantly with age, the lifetime average and ZAMS values are similar, while this is a larger assumption for the two $L_{\rm FUV}$ values, that increase steadily over the lifetime. These values are overall similar to simpler blackbody estimates and agree closely with the zero rotation results of \citet{klessen23}. The results are also in good agreement with the PARSEC release, with caveats for the Wolf-Rayet phase \citep[see][for details]{smith26}. 

We explicitly track the production and evolution of the following 27 species: H, He, C, N, O, F, Ne, Na, Mg, Al, Si, P, S, Cl, Ar, K, Ca, Sc, Ti, V, Cr, Mn, Fe, Co, Ni, Cu, Zn, plus a $Z_{\rm other}$ that accounts for all additional untracked metals. The mass fractions of these abundances sum to unity. Yields combine several sources: \citet{costa25} for stars $\geq 14$\msun, extended down to 8\msun interpolating results from \citet{goswami22}, and down to $0.5$\msun based on \citet{ritter18}. Star particles return mass and metals to their parent gas cell and its (natural) neighbors.

The end-of-life fates from PARSEC are given for stars with ZAMS $\geq 14$\msun. These are core-collapse SN (CCSN), failed SN (FSN), (pulsational) pair-instability SNe (PPISN and PISN), and direct BH collapse. We assume that PPISN, PISN, and CCSN are all equivalent and explode with a constant energy, as discussed below \citep{heger02}. This simplifying choice avoids uncertainties on these more exotic explosions, that are in any case rare in our current simulations.

\subsubsection{Stellar feedback: winds and radiation}

Stars return mass, metals, momentum, and energy in the form of winds. These are coupled to the host gas cell and its natural neighbors\param{WindHostCellFraction}. We assume that stellar winds are momentum conserving and include the kinetic energy lost due to the wind-ambient gas collision as thermal energy. We assume high-mass winds have a constant velocity of $200 \,\rm{km s^{-1}}$\param{StellarMassiveWindVelocity}, and that AGB winds have a velocity of $15 \,\rm{km s^{-1}}$\param{StellarAGBWindVelocity}. However, we note that the momentum output of stellar winds has negligible impact in the regime of our simulations \citep{smith26}.

Massive stars can ionize their local environments. We treat stellar ionizing radiation (photoionization feedback) with a local, Healpix-based (anisotropic) overlapping Str\"{o}mgren approximation \citep{smith21}. The extent of HII regions is such that the ionizing photon rate (possibly from multiple contributing sources) equals the recombination rate. Gas with $n > 1 \,\rm{cm}^{-3}$\param{HiiDensCut} within these HII regions, with maximum radii of 50 pc\param{R\_Stromgren\_Max}, is heated to a constant temperature of $10^4$\,K\param{PhotoionizationGasTemp} and all hydrogen is ionized. 

We also track non-ionizing radiation (Lyman-Werner, FUV) that forms the interstellar radiation field (ISRF). We follow two bands, $6-11.2$\,eV and $11.2-13.6$\,eV that are critical to model photoelectric heating and photodissociation. We do so via a tree-based, optically-thin scheme \citep{smith21}. Attenuation at the source (star) and sink (receiving gas cell) is based on the local Jeans length. The energy densities are also subjected to a local dust attenuation as $\exp(-\sigma_d D \rho l)$ where $\sigma_d$ is the dust cross section, $D$ is the dust-to-gas ratio, $\rho$ is the gas cell density, and $l$ is the attenuating length scale, taken to be the sum of the local Jeans length and gas cell size. These dust-attenuated radiation fields are used in Grackle for PE heating and H$_2$ related chemistry \citep[see][for details]{smith26}.

\subsubsection{Stellar feedback: supernovae}

Individual, time-resolved supernovae each inject mass, metals, and $10^{51}$\,erg\param{SNEnergyBoostFactor} of total energy into the surrounding gas. Stars down to a minimum mass of $8$\msun\param{SNIaMaximumMass}\param{SNStarMinMass} explode as core-collapse supernovae (CCSNe), and all stars between $8$\msun and $24$\msun do so. We employ a hybrid thermal-momentum scheme, where feedback is deposited as a pure thermal energy injection into the single parent gas cell if the Sedov-Taylor phase is resolved \citep[following][]{kim15}. In particular, if the host cell spherical-equivalent diameter is less than 0.1\param{SNResolveFactor} times the shell radius at the end of the ST phase, $r_{\rm shell} = \rm{30 pc} (E_{\rm SN} / 10^{51} \rm{erg})^{0.29} (\rho / 1.4 m_{\rm p})^{-0.46}$ where $\rho$ is the host cell gas density in $\rm{g\,cm}^{-3}$. At the (high) resolutions of the present simulations, this is almost always the case.

We guarantee that stars with a pending supernova are separately time-resolved. In addition, given that the explosion times of future SNe are known in advance, we also preemptively decrease the timestep of nearby gas cells using a tree-based time-step limiter scheme \citep[following][]{gutcke21}.

When this condition is not satisfied, the host cell of the SN instead acquires 5\% of the energy\param{HostCellFeedbackFraction}, while its natural Voronoi neighbors receive the rest, as thermal energy and radial momentum. These quantities are all injected isotropically \citep[see][]{hopkins18b}, by weighting with the solid angle subtended by adjoining cell faces \citep{smith18}. The total momentum is the kinetic fraction $f_{\rm kin} = 0.28$\param{SNKineticFraction} of the SNR energy during the (energy conserving) ST phase, or the (ambient density and metallicity dependent) terminal momentum of the SNR, if the latter is lower.

Type Ia SNe are also included, adopting a power-law delay time distribution $\Psi(t) = N_0 t^\beta$ i.e. number of SNIa per unit time per unit stellar mass formed. We adopt an initial time $t_{\rm SNIA} = 4.4 \times 10^7$\,yr\param{SNIaStartTime}, a slope of $\beta = -1.1$\param{SNIaRateSlope} and normalization $N_{\rm 0} = 8.27 \times 10^{12}$\param{SNIaRateNorm} \citep[see e.g.][]{maoz17}. At the time of explosion, each SNIa releases an ejecta mass of $1.375$\msun\param{SNIaEjectaMass} with metal yields from the W7 model \citep{mori18}. As we do not explicitly model the binary systems that give rise to SNIa, we do not associate SNIa to individual progenitor stars, but we do enforce that SNIa are only produced by stars with masses between $3-8$\msun. The lower mass limit ensures mass return can succeed, while the upper limit avoids the CCSNe regime. All SNIa explode with a constant energy of $10^{51}$\,erg.

\subsubsection{Supermassive black hole formation}

We include a simple model for supermassive black hole (SMBH) physics. This provides a baseline expectation for SMBH growth and evolution at high-redshift \citep{volonteri25}, and a reference solution for more sophisticated future models. We base our SMBH model directly on the IllustrisTNG physics for their seeding i.e. formation, growth via gas accretion, mergers, and energetic feedback \citep{weinberger17,pillepich18a}.

In particular, we adopt the halo mass threshold based seeding model of TNG, but pushed down to lower mass scales by a factor of a thousand. We form $M_{\rm seed} = 1000$\msun black holes\param{SeedBlackHoleMass} (i.e. intermediate mass black holes; IMBHs) in every dark matter halo with a mass that exceeds $M_{\rm FoF} = 10^8$\msun\param{MinFoFMassForNewSeed}, if it does not already have a black hole. The single highest density gas cell in the halo is converted into a new SMBH seed. Unlike in the TNG simulations, this seed mass is substantially above our baryon mass resolution. We therefore let this seed acquire its mass from its neighboring gas cells at formation, in order to reach $M_{\rm seed}$. This conserves mass, and allows the initial dynamical mass of the SMBH to equal its actual mass. The initial velocity of the SMBH is the mass-weighted mean velocity of the gas it forms from.

The physical motivation of this SMBH seeding model is intermediate between light and heavy seed scenarios. In the former case, light seed scenarios can produce SMBH seeds from $30 - 100$\msun or even up to $\sim 1000$\msun, and represent the end state of massive Population III stars \citep{madau01,abel02}. They can also be produced by the collapse of a dense nuclear star cluster, where stellar collisions rapidly form a SMBH seed \citep{begelman78,katz15,reinoso23}. The resulting prompt SMBH feedback can inhibit subsequent star formation, while any star formation can likewise inhibit subsequent SMBH growth \citep{partmann25}. In the latter case, heavy seed scenarios can produce SMBHs from $1000 - 10^5$\msun, due to `direct collapse' of the gas in halos \citep{eisenstein95,oh02}. This channel requires the suppression of $\rm{H}_2$ cooling via strong Lyman-Werner radiation fields and/or rapid halo assembly at high redshift \citep{wise19,regan20}.

Our value of $M_{\rm seed} = 1000$\msun is intermediate, and coupled to our halo mass threshold, the first such IMBHs can begin to form at $z \sim 15-17$ in star-free halos with $M_{\rm 200c} \sim 10^{6.5} - 10^{7.5}$\msun. This is in the mini-halo regime ($M_{\rm halo} > 10^5$\msun), and sits somewhat below the atomic cooling halo threshold of $M_{\rm halo} \gtrsim 10^{7.7}$\msun at $z=15$, defined as halos with $T_{\rm vir} \gtrsim 10^4$\,K. We consider the physical conditions of these early IMBH-hosting halos, as well as the relation with various theoretical seed scenarios (\textcolor{blue}{Kurinchi-Vendhan et al. in prep}, \textcolor{blue}{Jacob et al. in prep}).

\subsubsection{Supermassive black hole growth}

Our black holes are sink particles that accrete smoothly from their surrounding gas \citep{springel05,vog13}. We adopt the Bondi-Hoyle-Lyttleton gas accretion rate, $\dot{M}_{\rm BHL} = 4 \pi G^2 M_{\rm BH}^2 \rho / (c_{\rm s}^2 + v_{\rm rel}^2)^{3/2}$ where $\rho$, $c_{\rm s}$ and $v_{\rm rel}$ are the local gas density, sound-speed, and relative velocity estimated in the SMBH neighbor kernel, defined below. This model describes the mass growth of a point mass $M_{\rm BH}$ moving at a constant relative velocity with respect to a gas background of uniform density and sound speed. It further assumes that accreting gas has no angular momentum, self-gravity, or radiative cooling \citep{hoyle39,bondi44}. These are clearly simplifications of the complex physical structure of high-redshift BH accretion. In particular, it could reflect either an underestimate \citep[due e.g. to the infall of low angular momentum cold clouds;][]{curtis16,gaspari17} or a significant overestimate \citep[due e.g. to the unavoidable mass loss in outflows at distances far below the Bondi scale;][]{tchekhovskoy11,guo24}. In the present work, we adopt BHL as a simple choice that encapsulates significant small-scale physical complexity.

We do not include any $\alpha$ boost-factor\param{BlackHoleAccretionFactor}, either above or below unity, to modulate this resolved accretion rate. We also do not accelerate the growth of the dynamical mass up to its actual mass, needed to bring these two values into agreement \citep{sijacki07,dimatteo08}. The resulting mass growth rate is $\dot{M}_{\rm BH} = (1 - \epsilon_{\rm r}) \dot{M}_{\rm BHL}$ where $\epsilon_{\rm r} = 0.1$ is the constant radiative efficiency\param{BlackHoleRadiativeEfficiency} \citep{inayoshi20}. We limit accretion to ten times\param{BlackHoleEddingtonFactor} the Eddington rate $\dot{M}_{\rm Edd} = 4 \pi G M_{\rm BH} m_{\rm p} / (\epsilon_{\rm r} \sigma_{\rm T} c)$.

The local gas properties are evaluated within the SMBH neighbor kernel, defined as the radius $h$ enclosing a weighted number $N = 150 (m_{\rm gas} / 3 \rm{M}_\odot)^{-1/5} = \sum_j (m_j / m_{\rm target}) w(r_j, h)$ nearest gas cells\param{DesNumNgbBlackHole}. Here $r_j$ is the distance to the gas cell $j$ with mass $m_j$, and $w$ is the usual cubic-spline kernel. The parameter $N$ is a resolution-dependent quantity that scales somewhat sub-linearly with spatial resolution. As a result, the spatial volume over which SMBHs can accrete gas takes advantage of increasing resolution by shrinking slightly. Gas accretion is kernel-weighted and continuously drains from gas cells.

We adopt a new `supply limited' mode where accretion can remove at most 90\% of the mass of each available gas cell in one timestep. In this case, our fiducial derefinement criterion will merge such cells with their neighbors promptly. We also limit SMBH accretion to a maximum radius of $r_{\rm acc,max} = 10$\,pc\param{BlackHoleMaxAccretionRadius} (L16, with the same resolution scaling as above), expanding this threshold to contain at least one gas cell as a minimum. This prevents the accretion region from growing unphysically large, i.e. effectively switches to a constant size region that is independent of the local gas cell distribution and does not expand in low density situations \citep[see also][]{weinberger25}. As a result, black holes can enter a supply-limited accretion regime where there is less gas available than required to satisfy $\dot{M}_{\rm BHL} \Delta t$, where $\Delta t$ is the timestep, meaning the accretion rate is no longer actually set by BHL nor limited by its assumptions, but is instead set by the mass flux into the accretion region \citep{beckmann19b}. The timestep $\Delta t$ of a BH is set jointly by the usual gravitational acceleration constraint, the local Courant condition evaluated over the BH neighborhood gas cells, and a limit imposed by the BH accretion rate relative to its mass.

\subsubsection{Supermassive black hole dynamics and AGN feedback}

Black holes move directly as a result of resolved (softened) gravitational accelerations. We do not include any spatial repositioning scheme, wherein SMBHs are effectively pinned to the potential minima of their halos. This is a necessary compromise at low resolution, but unnecessary in the regime of resolution we achieve here (given our seed masses). We do not include any additional modeling for (unresolved) dynamical friction, as our initial mass ratio of $M_{\rm BH} / m_{\rm gas} \sim 300$ i.e. $M_{\rm BH} / m_{\rm DM} \sim 60$ (at seeding, increasing thereafter) already approaches the regime where this is unnecessary \citep{genina24}. SMBHs undergo prompt binary mergers as soon as one is within the neighborhood of another. This occurs irrespective of orbit or relative velocity. 

We model the feedback energy released by accreting SMBHs with a pure quasar-mode, thermal feedback \citep[as in Illustris and TNG;][]{sijacki15,weinberger17}.\footnote{We do not include any separate low-state feedback channel, e.g. the kinetic mode of the TNG model, as our SMBHs do not reach the relevant mass regime. We also keep the thermal feedback mode unchanged when in a super-Eddington state.} This is a time continuous energy injection with a rate $\dot{E}_{\rm high} = \epsilon_{\rm r} \epsilon_{\rm f} \dot{M}_{\rm BH} c^2$ where $\epsilon_{\rm f} = 0.05$\param{BlackHoleFeedbackFactor} is the fraction of the radiated energy that couples to the surrounding gas. Energy is released kernel-weighted into gas in the SMBH neighborhood, defined as above with the same number of nearest neighbor gas cells.

\subsection{The AREPO code} \label{sec_code}

{\renewcommand{\arraystretch}{1.3}
\begin{table}
  \caption{Details of the VESTRAL resolution series. Rows give: (i) the typical number of high-resolution gas cells (equivalently, dark matter particles) in the zoom regions, ranging from a few million to several billion, per halo. This is a strong function of halo mass, and we quote $N_{\rm highres}$ for h15581, an intermediate mass halo in our sample. The (ii) baryonic (gas/stellar) mass resolution, and (iii) the dark matter particle mass resolution. (iv) The gravitational softening of the collisionless components is comoving, and also quoted for reference at $z=6$, while (v) the gas softening is adaptive down to a minimum threshold, and given in comoving parsecs. Finally, the $z < 6$ time-average (vi) minimum gas cell size and (vii) mean gas cell size above a density threshold of $n_{\rm H} > 100\,\rm{cm}^{-3}$, characteristic of the spatial resolution in the dense, star-forming ISM. ($\dagger$) indicates the use of single stars for L15 and L16.} 
  \label{table:res}
  \begin{center}
    \begin{tabular}{lcllllll}
     \hline\hline
                                 &                 & L13      & L14       & L15 & \textbf{L16}     \\ \hline
 $N_{\rm highres}$               & [$10^6$]        & $\mathcal{O}(1)$   & $\mathcal{O}(10)$  & $\mathcal{O}(100)$ & \textbf{$\mathcal{O}(10^3)$} \\
 $m_{\rm baryon}$                & [\,M$_\odot$\,] & 1550     & 190       & 24$^\dagger$   & \textbf{3}$^\dagger$ \\
 $m_{\rm DM}$                    & [\,M$_\odot$\,] & 8300     & 1040      & 130  & \textbf{16} \\
 $\epsilon_{\rm DM}$             & [\,cpc\,]       & 145      & 72        & 36   & \textbf{18} \\ 
 $\epsilon_{\rm stars}$          & [\,cpc\,]       & 36       & 18        & 9    & \textbf{0.4} \\ 
 $\epsilon_{\rm gas,min}$        & [\,cpc\,]       & 2.6      & 1.3       & 0.7  & \textbf{0.3} \\
 $\epsilon_{\rm DM,z=6}$         & [\,pc\,]        & 21       & 10        & 5    & \textbf{2.6} \\ 
 $\epsilon_{\rm stars,z=6}$      & [\,pc\,]        & 5.3      & 2.5       & 1.3  & \textbf{0.06} \\ 
 $\Delta x_{\rm gas,min}$        & [\,pc\,]        & 1.5    & 0.58      & 0.19 & \textbf{0.05} \\
 $\overline{\Delta x}_{\rm gas,n_{\rm H}>100}$ & [\,pc\,] & 4.5  & 2.0       & 0.8  & \textbf{0.5} \\
 \hline
 
    \end{tabular}
  \end{center}
\end{table}}

Our numerical foundation is the AREPO moving-mesh code \citep{springel10} which solves for the coupled evolution of self-gravity and ideal, continuum MHD \citep{pakmor11,pakmor13}. Gravity employs the TreePM approach, and the fluid dynamics use a Godunov type finite-volume scheme discretized on an unstructured, moving, Voronoi tessellation. This includes the updated Runge Kutta time integration and LSF gradient estimator \citep{pakmor16}. We also employ the Hamiltonian-splitting based hierarchical gravity solver, the Tree-HRPM variant with a second nested PM grid covering the high-resolution zoom region, and the per-timestep spatial domain randomization to reduce correlated gravitational force errors \citep[as described for GADGET-4;][]{springel21}. Finally, to alleviate issues with our extremely deep timestep hierarchies, we also incorporate an additional timestep limiter\param{TIMESTEPS\_LOCAL\_VELOCITY\_DIFFERENCE} for gas adapted from AREPO-2, based on the relative velocities of neighboring cells. This helps prevent short timestep, active cells, as commonly arise around supernovae, from failing to wake up inactive neighbors.

In our simulations we also incorporate several on-the-fly analysis capabilities. First, our Monte Carlo tracer particle scheme, which actively follows a large number of tracer particles (equal to the total number of gas cells), allowing the reconstruction of Lagrangian fluid element histories \citep{genel13,nelson13}. Second, a cosmological shock finder that uses a ray-tracing method in the Voronoi mesh to identify shock surfaces and measure their properties \citep{schaal15}. 

A brief note on the physical limitations of the model and thus the simulations we present is warranted. At present, the model does not include magnetic fields via the MHD solver in AREPO \citep{pakmor11}. Although it does approximate the radiative effects of stars and AGN, it does not include true on-the-fly radiative transfer with any of the RT methods in AREPO \citep{petkova11,jaura18,kannan19,peter23,peter25}. It also does not include cosmic rays, nor any of the cosmic ray physics models in AREPO \citep{pakmor16b,pfrommer17,thomas21,girichidis22,ramesh25b}. It omits a live treatment of dust formation and evolution \citep[e.g.][]{mckinnon16,mckinnon18}. Finally, it does not include any of the available more sophisticated chemistry models: non-equilibrium metals \citep[CHIMES;][]{richings14a,richings14b} and molecular networks beyond hydrogen such as CO chemistry \citep{glover12}. These are all potential future model development directions.

\subsection{Initial conditions and simulation setup} \label{sec_sample}

This project is a series of multi-mass zoom re-simulations of high-redshift galaxies. The initial conditions (ICs) are created by selecting galaxies from the TNG50 simulation \citep{nelson19b,pillepich19}. This volume provides us with a large, 50 cMpc-class statistics and sufficient resolution to identify a suitable galaxy sample. We identify target halos at $z=5.5$, the final redshift for all the simulations presented here. Our sample is first selected on halo mass, choosing halos randomly at $\log{(M_{\rm 200c})} \simeq \{8.0, 8.5, 9.0, 9.5, 10.0, 10.5, 11.0\}$. We then impose an isolation criterion, requiring that the distance to the closest halo with mass equal to or greater than the selected halo is at least $1 \,\rm{cMpc \,h^{-1}}$. This preferentially selects the tail of the galaxy distribution in terms of isolation. We further require that each target is the main progenitor of its $z=0$ descendant. Our sample is not intended to be unbiased, but instead to provide a sampling of high-redshift galaxies (in preferentially isolated environments at $z=5.5$) that begins to explore the diversity of the population.

For each target halo, we construct zoom ICs \citep[see additional details in][]{nelson24,byrohl25}. Briefly, we trace all member dark matter particles in each friends-of-friends halo in TNG50 back to their coordinates in the initial conditions (at $z=127$). This high-resolution Lagrangian volume is expanded in total volume by a factor of four, to protect against contamination by low-resolution (i.e. high-mass) particles/cells at later times. The particle spacing in this volume is then refined to reach our target resolution. The resulting distribution of total mass particles is a convex polyhedron filled with a high-resolution unigrid, and surrounded by progressively coarsening shells of lower resolution particles. This particle set is perturbed with the \cite{zeldovich70} approximation, following the same procedure as the original TNG simulation ICs \citep{pillepich18a} and the \textsc{N-GenIC} code \citep{springel05}. The final resolutions reached in the high-resolution region are described in Table \ref{table:res}. Additional technical details on numerical aspects of the simulations are presented in Appendix \ref{sec:appendix}.

Snapshots are stored for $z < 20$ with an approximate time spacing of $\sim$\,1-4\,Myr. This produces roughly $\sim 400$ snapshots until $z=5.5$, giving excellent temporal resolution to study short time-scale processes. The output data of VESTRAL is similar to that of the IllustrisTNG simulations \citep{nelson19b}, for both halo and galaxy catalogs and particle-level snapshots, with additional physical fields corresponding to the information available in the new galaxy formation model. 

Dark matter halos and galaxies are identified with the same two-step process. First, we use the friends-of-friends algorithm to identify associations of dark matter particles \citep[$b=0.2;$][]{davis85}. Then, \textsc{SUBFIND} is applied to each halo to locate and characterize gravitationally-bound subhalos \citep{springel01}. Galaxies are defined as (central) subhalos containing non-zero stellar mass. We track subhalos through time using \textsc{SubLink} merger trees \citep{rodriguezgomez15}.

We adopt a \cite{planck2015_xiii} cosmology with $\Omega_{\Lambda,0}=0.6911$, $\Omega_{m,0}=0.3089$, $\Omega_{b,0}=0.0486$, $\sigma_8=0.8159$, $n_s=0.9667$ and $h=0.6774$. 


\section{Results} \label{sec_results}

\subsection{Overview and galaxy sample}

\begin{figure*}
\centering
\includegraphics[angle=0,width=0.94\textwidth]{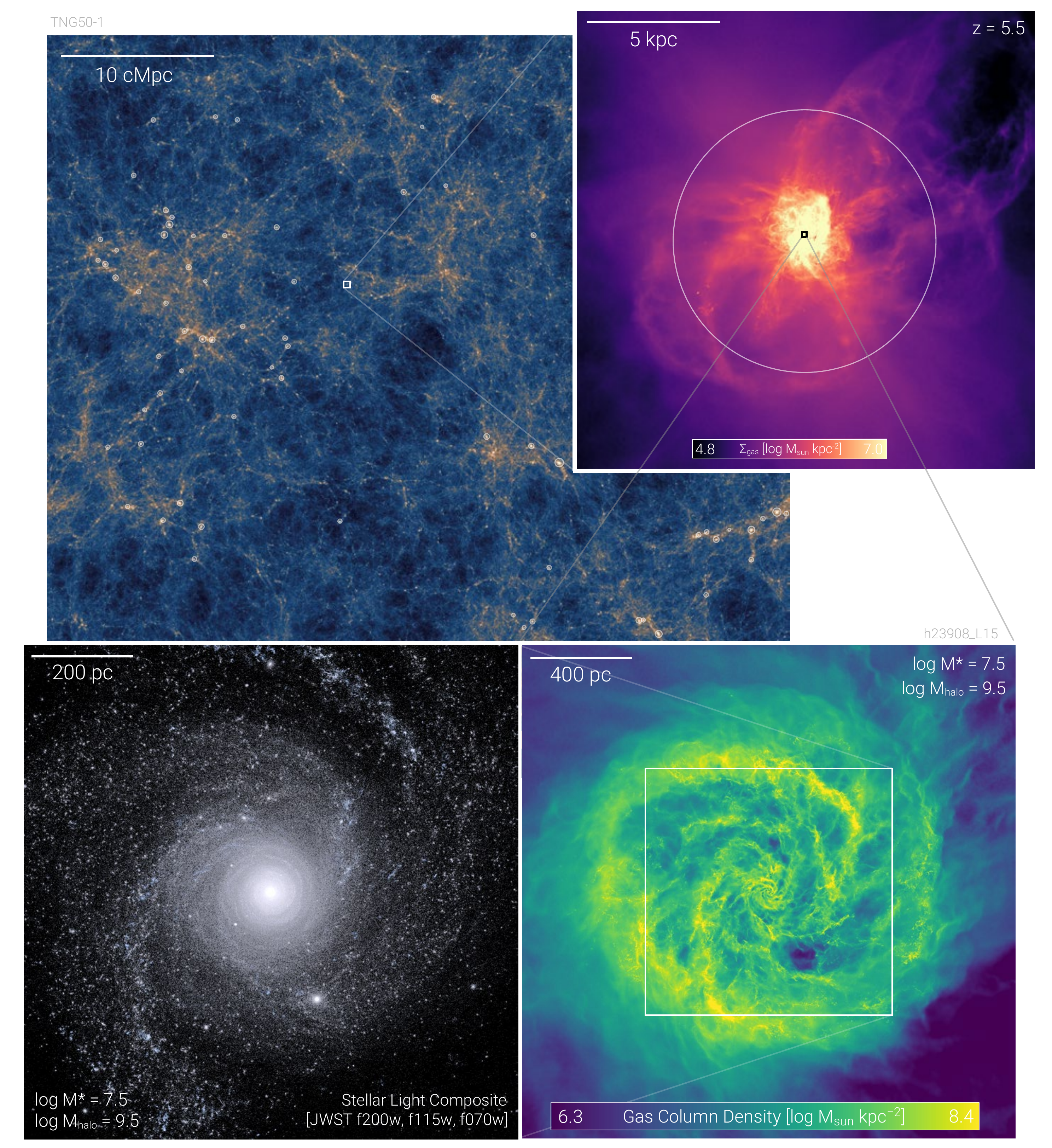}
\caption{ Overview of the VESTRAL project. We initially select galaxies from the TNG50 simulation at $z=5.5$ (top left corner), shown here in dark matter density projection. We then re-simulate each galaxy with our new physical model and $\sim 3$\msun resolution, resolving the assembly of gas into the halo virial region (upper right). The galaxy that forms at the center of this halo is shown in gas column density (lower right), together with a JWST stellar light composite (lower left; dust free). The multi-scale impact of galactic feedback is visible from $\lesssim 50-100 \,\rm{pc}$ bubbles in the star-forming ISM to $\sim 1-5$ kpc cavities in the surrounding CGM. The panels are not to scale, and span a dynamic range of $\sim 10^9$ per dimension, from the $\sim 50$\,cMpc large-scale structure to $\Delta x \sim 0.05$ pc gas cells in the galaxy center.
 \label{fig_overview}}
\end{figure*}

We begin with a visual overview. Figure \ref{fig_overview} shows the parent TNG50 simulation that galaxies are selected from (upper left), where the large-scale structure of the cosmic web is visible on 50\,cMpc scales in dark matter density. We then zoom into an individual low-mass halo at $z=5.5$, shown in projected gas surface density. Indications of complex dynamics are evident. The virial radius of this halo is $\sim 5$\,pkpc (white circle), and on this scale multiple, supernova-driven feedback bubbles are visible as they propagate away from the galaxy at the center, through the halo, and out into the intergalactic medium.

As we zoom in by a further factor of twenty, we see an example of a gaseous disk, shown edge-on, with large local variations in density (lower right). Spiral-like features reflect column densities that are a factor of ten above the mean, while SN-inflated bubbles lead to strong local gas evacuation, and correspondingly high temperatures. Coherent gas flows bring material inwards through the disk, fueling central star formation and massive black hole growth on $\sim$\,pc scales. Zooming in again by a factor of two, the stellar light also reveals a disk-like morphology (lower left). We show a tri-band image from three JWST filters. A strong central stellar concentration is present, that in part causes the small effective radius of this galaxy ($\sim 100$\,pc). Throughout the extended disk, we see indications of stellar clusters, as well tidal wake-like stellar surface brightness features due to their disruption.

\begin{figure*}
\centering
\includegraphics[angle=0,width=0.95\textwidth]{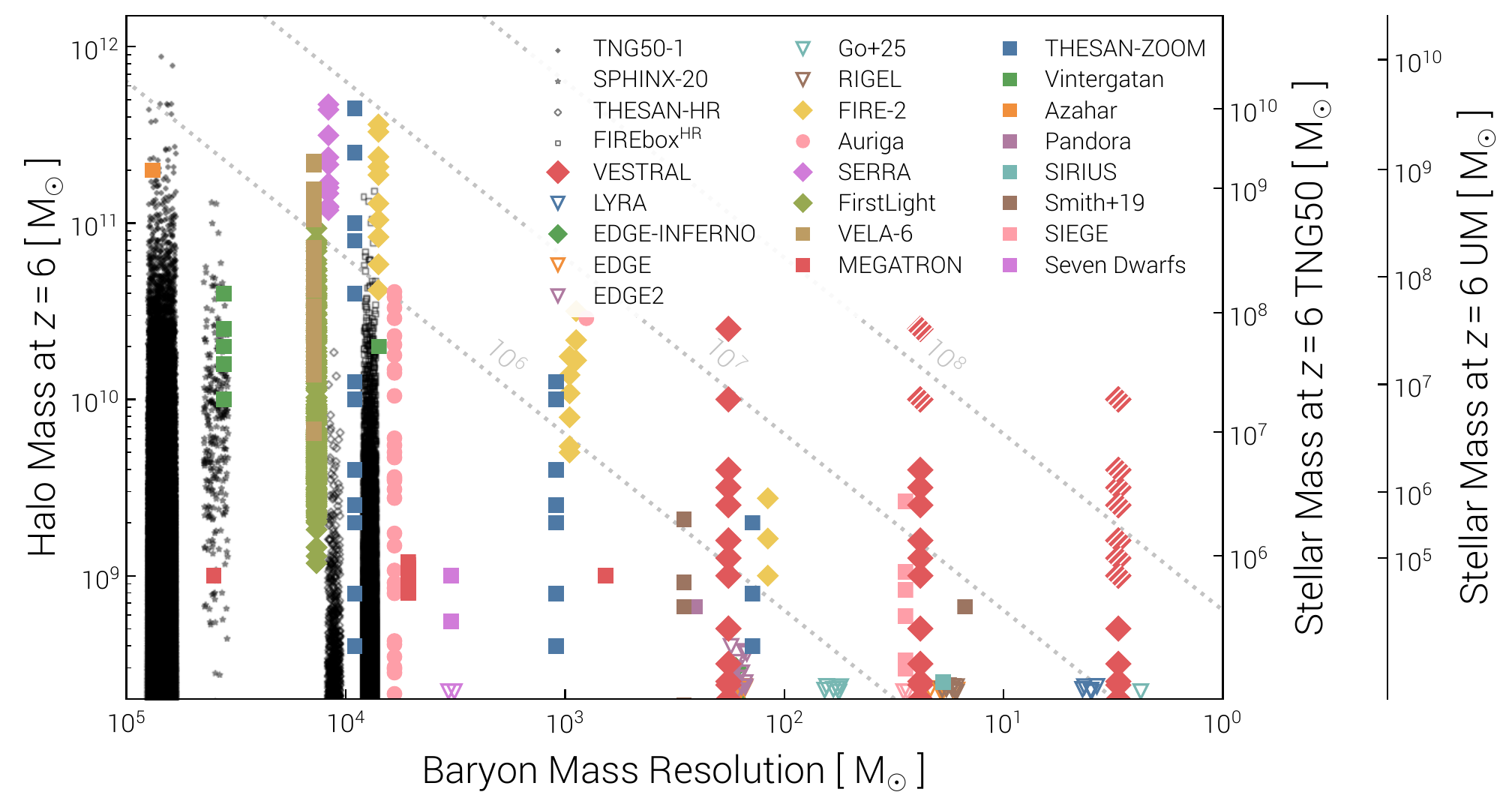}
\caption{ Comparison of the VESTRAL simulations to other simulation projects. For each simulation we contrast the numerical resolution, in terms of gas/baryonic mass resolution (x-axis), versus the mass of the galaxy host halo $M_{\rm 200c}$ (left y-axis). We use halo mass since it is insensitive to baryonic physics, while for reference we include the corresponding stellar masses expected from TNG50 and UniverseMachine (UM; two right y-axes). Note that halo masses are always quoted at $z \simeq 6$ to make a high-redshift comparison. We include only \textit{cosmological} hydrodynamical simulations of galaxies, and individual symbols show \textit{individual} simulated halos. We include uniform boxes (small black markers) that are representative of the highest possible resolution large-volumes, as well as zoom-in suites (colored symbols). Different projects are indicated by different colors. Simulation models with `resolved ISM' are indicated by diamonds or squares, while those with sub-grid ISM pressure/equation of state models, i.e. temperature floors of $\sim 10^4$\,K are indicated by circles. It is difficult to make resolution comparisons against AMR-based simulations,  where gas mass resolution is not well-defined. As a compromise, we use the initial gas mass resolution (i.e. the dark matter resolution times $f_{\rm b}$) or star particle mass resolution, when available, for the least ambiguous comparison. Our new VESTRAL simulations (red diamonds) are focused on low to intermediate-mass galaxies at high resolution. Note: hatched VESTRAL markers indicate simulations that are currently still running, and have not yet reached $z=5.5$ by the time of publication.
 \label{fig_sim_comparison}}
\end{figure*}

To place our current simulation project within the landscape of high-redshift, cosmological hydrodynamical simulations of galaxies, we compare to other recent projects. Figure \ref{fig_sim_comparison} shows the plane of halo mass (left y-axis; $M_{\rm 200c}$) versus baryon mass resolution of the simulation (x-axis). Each marker is an individual simulated galaxy at $z \sim 6$. For reference, the right two vertical axes show corresponding stellar masses for TNG50 \citep{nelson19b,pillepich19} and UniverseMachine \citep{behroozi19}. Diagonal dotted lines indicate constant numbers of $\sim 10^6$, $10^7$, and $10^8$ particles per halo. More massive galaxies are much more difficult to simulate at a given resolution, and this leads to the overall downwards trend of resolution with increasing halo mass in simulated galaxy samples. 

The two clusters of black symbols on the left show TNG50 \citep{nelson19b,pillepich19}, SPHINX$^{20}$ \citep{rosdahl18,katz23}, THESAN-HR \citep{borrow23}, and FIREbox$^{\rm HR}$ \citep{feldmann25}, all at $z \sim 6$. These are examples of uniform-resolution boxes with resolutions better than $10^5$\msun \citep[Romulus25, Marvel Dwarf, OBELISK, SPICE, and MARIGOLD are examples of simulations with roughly similar resolutions;][]{tremmel17,munshi21,trebitsch21,bhagwat24,khatri25}.

All the other (colored) markers are zoom simulation projects, shown at $z \sim 6$: FIRE-2 \citep{hopkins18,ma18}, Auriga \citep{grand17}, SERRA \citep{pallottini22}, FirstLight and VELA-6 \citep{ceverino17}, MEGATRON \citep{katz26}, THESAN-ZOOM \citep{kannan25}, Vintergatan \citep{agertz21,joshi24}, Azahar \citep{yuan25}, Pandora \citep{martinalvarez23}, SIRIUS \citep{hirai25,kaneko26}, Seven Dwarfs \citep{mina21,baumschlager25}, SIEGE \citep{calura22,pascale25}, and the \citet{smith19} simulations.


We also include the $z=0$ focused projects (open symbols): EDGE \citep{rey19,agertz20}, EDGE2 \citep{rey25} and EDGE-INFERNO \citep{andersson25}, as well as LYRA \citep{gutcke21}, the six halos of \citet{go25}, and the eight UFDs of RIGEL \citep{deng26}. The latter are most comparable to our simulations, as they approach $\sim 1-10$\msun resolution. We also note that LYRA, INFERNO, RIGEL (and SIEGE) are the only other `single star' models. However, these suites all target $z=0$ ultra-faint dwarf galaxies, and their halo masses at $z=6$ are correspondingly small, so we indicate them as upper limits when appropriate (open triangles).

Finally, we omit simulations that do not intersect this space: either because they have too low resolution, lack gas or hydrodynamics, lack sufficiently massive halos, or end significantly prior to $z=6$ \citep[including Pop III and direct collapse simulations stopping at $z=10$, $z=12$, or even earlier, e.g. the Renaissance, PHX, FOREVER22, AEOS, and SEEDZ simulations;][]{clark11,oshea15,wells22,yajima22,brauer25,prole25,jeong25,andalman25,nakazato26,zhu26}.

{\renewcommand{\arraystretch}{1.3}
\begin{table*}
  \caption{Details of the VESTRAL simulation suite. Halo ID corresponds to TNG50-1 at $z=5.5$, where we select our zoom targets, and where all the current simulations end. The halos provide a sample across a broad mass range, from a high-mass $z=0$ Milky Way progenitor (h268) to a low-mass, reionization-quenched ultra-faint dwarf  (h844537). For each, we show the number of available galaxies (at $z=5.5$), defined as $M_\star \ge 10^5$\msun and with contamination mass fraction less than $10^{-3}$. All other information is given for the most massive i.e. primary target halo only: halo mass (at $z=5.5$ and the most massive progenitor(s) at $z=8$), stellar mass (at $z=5.5$ and $z=8$). The remaining quantities are all given at $z=5.5$ only: 100 Myr averaged star formation rate, mass-weighted stellar metallicity, SFR-weighted gas-phase metallicity, stellar size (half-mass radius), ratio of rotational velocity to the velocity dispersion $(V / \sigma)_\star$ of the stars, the number of discrete stellar clusters $N_{\rm cl}$, and supermassive black hole mass. Ellipses ($...$) indicate that there are numerous additional resolved halos, and galaxies, in the larger zoom simulations. For h31619 we highlight the existence of two separate central galaxies `a' and 'b' of roughly equal mass, see text. ($\star$) initial conditions selected differently than the main sample i.e. at lower redshift. ($\dagger$) not currently run at high resolution, and not analyzed in this paper.}
  \label{table:sample}
  \begin{center}
    \begin{tabular}{lcccccccccccc}
     \hline\hline
 Halo ID        & $N_{\rm gal}$ & \multicolumn{2}{c}{$M_{\rm halo}$} & \multicolumn{2}{c}{$M_{\rm \star}$} & $\rm{SFR_{\rm 100 Myr}}$ & $\rm{Z_{\star}}$ & $\rm{Z_{\rm gas}}$ & $\rm{R_{\star,1/2}}$ & $(V / \sigma)_\star$ & $N_{\rm cl}$ & $M_{\rm SMBH}$ \\ 
                &  & \multicolumn{2}{c}{[$\log$\msunx]} & \multicolumn{2}{c}{[$\log$\msunx]}  & [\msun yr$^{-1}$] & [$\log Z_\odot$] & [$\log Z_\odot$] & [pc] & - & - & [$\log$\msunx] \\ 
                &   & ${z=5.5}$   & ${z=8}$    & ${z=5.5}$  & ${z=8}$ &      &       &       &      &      &     &      \\ \hline
 268$^{\star\dagger}$ & 229 & 11.0, ... & 10.0        & 9.7, ... & 8.4   & 16.8 & -0.12 & -0.16 & 664  & 12.2 & 784  & 4.2  \\
 1958           & 11 & 10.1, ...      & 9.1           & 8.7, ... & 8.1   & 1.59 & -1.45 & -1.32 & 324  & 10.3 & 998  & 3.8  \\
 5072           & 7  & 10.0, ...      & 9.4           & 8.5, ... & 7.8   & 0.59 & -0.41 & -0.72 & 175  & 6.4  & 642  & 3.7  \\
 15581          & 1  & 9.6            & 8.8           & 7.5      & 6.9   & 0.10 & -0.24 & -0.71 & 35   & 8.8  & 1447 & 3.3  \\
 23908          & 3  & 9.5            & 9.1           & 7.7      & 7.5   & 0.11 & -0.13 & -0.14 & 36   & 4.5  & 1870 & 3.3  \\
 31619a$^\star$ & 4  & 9.1            & 8.7           & 7.1      & 6.8   & 0.03 & -0.40 & -0.73 & 4.7  & 6.2  & 635  & 3.0  \\
 31619b$^\star$ & 1  & 9.0            & 8.7           & 7.3      & 7.1   & 0.02 & -0.07 & -0.03 & 4.3  & 3.6  & 120  & 3.0  \\
 73172          & 3  & 9.1            & 8.6           & 7.7      & 6.0   & 0.01 & -0.18 & -1.00 & 18.2 & 10.1 & 618  & 3.5  \\
 219612         & 1  & 8.7            & 8.2           & 6.7      & 5.4   & 0.03 & -0.45 & -1.02 & 29.4 & 4.2  & 2763 & 3.0  \\
 311384         & 1  & 8.5            & 8.2           & 6.4      & 6.2   & 0    & -0.51 & -1.12 & 4.8  & 7.1  & 1005 & 3.0  \\
 446076         & 1  & 8.2            & 7.7           & 5.4      & 4.8   & 0    & -1.80 & -1.49 & 66.9 & 5.4  & 427  & 3.0  \\
 539722         & 1  & 8.4            & 8.0           & 5.6      & 5.2   & 0    & -1.44 & -1.26 & 120  & 9.9  & 1359 & 3.0  \\
 844537         & 1  & 8.0            & 6.9           & 4.9      & 4.4   & 0    & -2.17 & -2.89 & 5.2  & 3.0  & 0    & 3.0  \\
 \hline
    \end{tabular}
  \end{center}
\end{table*}}

Our new simulations are shown in large red diamonds. Their current focus is on low to medium-mass galaxies, at very high numerical resolution. Our sample of $\sim 35$ high-redshift galaxies spans $z \sim 5.5$ halo masses of $10^8-10^{10}$\msun at $\sim 3-24$\msun resolution. At present, simulations of comparably massive galaxies are generally at much lower resolution, while simulations of comparable resolution are generally of much lower mass galaxies. We explore the relatively new space of ultra-high-resolution (i.e. single star) simulations of galaxies that are sufficiently massive to be observable with JWST.

Table \ref{table:sample} provides an overview of our simulated galaxy sample. For each simulation, it shows: the simulation name i.e. halo ID,\footnote{Halo IDs are from TNG50-1 at $z=5.5$, with the exception of ($^\star$) entries: 31619 that is selected at $z=3$ and 268 that is selected at $z=0$.} halo masses $M_{\rm 200c}$ at $z=5.5$ and $z=8$ (the most massive progenitor), and stellar masses at $z=5.5$ and $z=8$. At the redshift of $z=5.5$, we also show some integral properties of the main galaxies: star formation rate, stellar metallicity, gas-phase metallicity, stellar size (half-mass radius), $V / \sigma$ of the stars and of the star-forming gas, and SMBH mass.

By construction, the simulations contain the single targeted halo (galaxy) at $z=5.5$ as well as its nearby neighbors of lower mass. For the more massive galaxy targets, the number of additional galaxies can be substantial. In addition, h268 and h31619 are selected at lower redshift and thus contain multiple large progenitors already at $z=5.5$. In all cases, each simulation generally contains many galaxies at $z > 6$, since the zoom regions must by definition encompass all of the progenitors at earlier times. The simulated galaxy sample is thus much larger than the number of zoom simulations, particularly at $z=8, z=10$, and earlier. All simulations are run to $z=5.5$.\footnote{Throughout this paper we include results from the highest resolution run of each halo that is complete to $z=5.5$ at the time of publication. The remaining simulations are currently running. This is L16 for h219612 and higher, L15 for h23908 and higher, and L14 for h5072 and h1958. We do not present results from h268.}

The halos provide a sample across a broad mass range, from a high-mass $z=0$ Milky Way progenitor (h268) to a low-mass, reionization-quenched ultra-faint dwarf (h844537). Galaxy properties are similarly diverse. Stellar masses range from $M_\star \sim 10^4$\msun to $M_\star \sim 10^{9}$\msun, and 100\,Myr time-averaged SFRs from zero to $\sim 1 \rm{M}_\odot \rm{yr}^{-1}$. Stellar and gas-phase average metallicities span $\{0.01 - 0.5\} \rm{Z}_\odot$, galaxy half mass/light radii are as small as $\sim 1$\,pc and as large as $\sim 200$\,pc, and $3 < (V / \sigma) < 10$ indicate a broad range of rotation at these early epochs.

\begin{figure*}
\centering
\includegraphics[angle=0,width=0.9\textwidth]{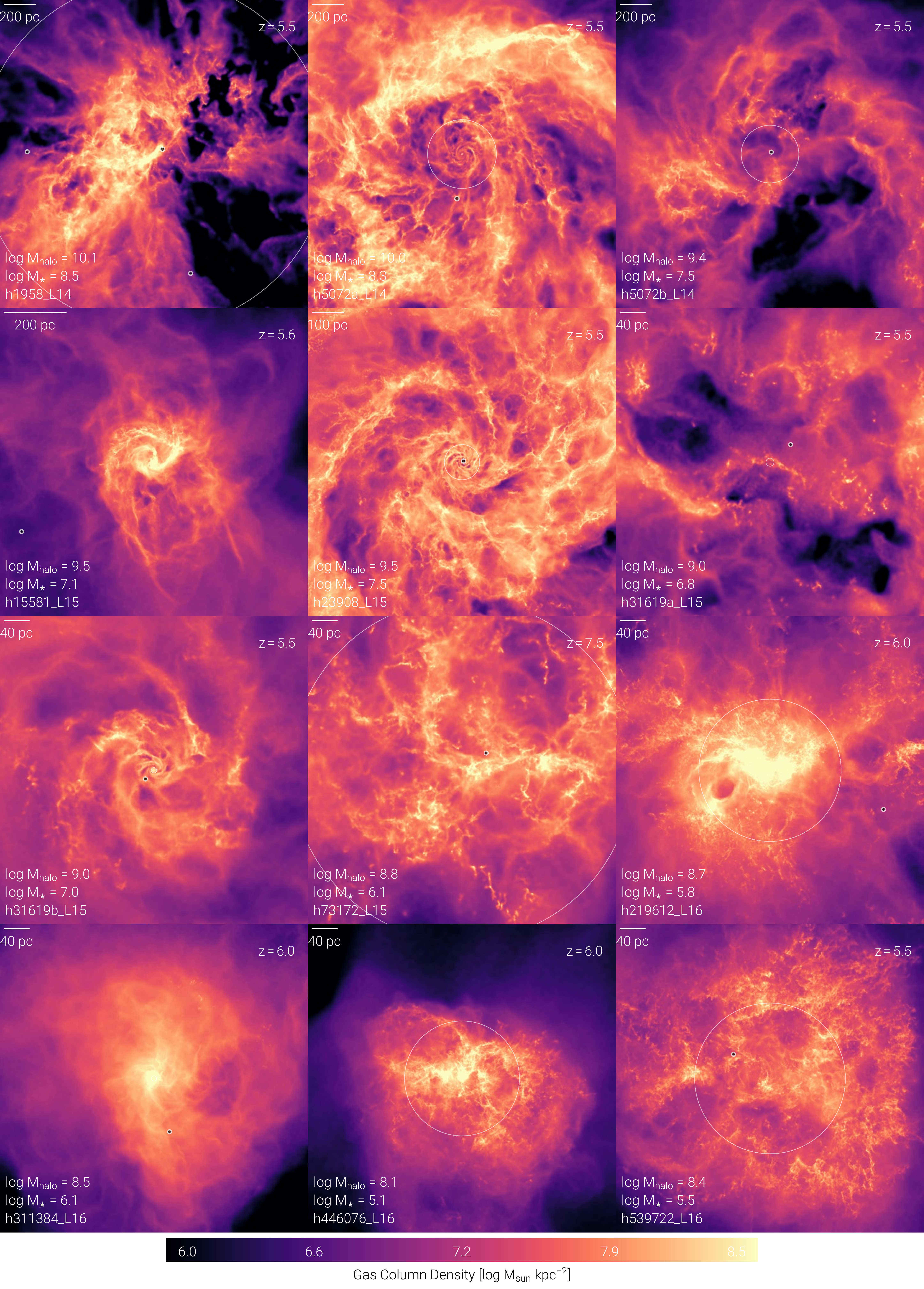}
\caption{ Gallery of gas morphologies on galactic scales. We show selected VESTRAL galaxies, face-on, each at only one redshift, near $z \sim 5.5-7$ (`b' denotes a second galaxy from the same zoom). The extent of each image is 500\,pc, 1\,kpc or 2\,kpc (physical) depending on mass. In all cases, we show total projected gas column density maps, indicating the stellar half-mass radii with white circles. When these appear missing, they are in fact extremely small, and trace dense, nuclear stellar structures (see text). Massive black hole(s) are indicated with a small black circle outlined in white. The structure of the ISM of high-$z$ galaxies is diverse and has a range of morphological features.
 \label{fig_gallery_gas}}
\end{figure*}

Figure \ref{fig_gallery_gas} visualizes the diversity of our simulated galaxy sample, showing gas structure on the scale of a few times the galaxy radii. In particular, we show total gas column density in $1$\,kpc across regions (500\,pc for the two smallest galaxies), and white circles indicate stellar half-mass radii. We show each simulated galaxy at most once, always between $z \sim 5.5 - 7$.

The interstellar medium of high-redshift galaxies has rich small-scale structure as well as population-level diversity \citep{smith26}. Bubbles and cavities created by supernovae are common, although not ubiquitous. They can be nuclear or off center, with a spectrum of sizes from at least $\sim 10$\,pc to $\sim 200$\,pc in radius, and are characterized by low density, hot, and fast moving gas. When sufficient feedback energy is spatially and temporally coherent, the ISM of some galaxies resembles collective, supernova-driven superbubbles (e.g. third row down, left and right). Clumping and fragmentation is common, with filamentary and cloud-like gas structures particularly concentrated around the edges of cavities. Gas clumps with characteristic sizes of a few parsecs to a few tens of parsecs, and gas filaments with similar diameter, are sites of high gas density and correspondingly clustered star formation.

Other galaxies are between such stellar feedback-driven outbursts (e.g. middle panels of top and bottom rows). These systems have smoother large-scale ISM distributions, and more clearly evident gravitationally-induced flows including accreting gas streams and gas stripping from ongoing mergers. They also have significantly less clumpy small-scale gas structure, suggesting lower levels of feedback-driven turbulence (\textcolor{blue}{Saha et al. in prep}). In some cases, the angular momentum of the ISM is sufficient to form disk-like and highly rotationally supported structures (e.g. top row center, roughly face-on, and top row right, roughly face-on; \textcolor{blue}{Anirudh et al. in prep}). The lowest mass galaxy in our sample lies just at the threshold where heating from the UVB at $z=6-8$ prevents any substantive cooling or accretion from the IGM, rendering this halo largely devoid of gas at $z < 6$.

Small black circles outlined in white indicate the locations of SMBHs. All our halos host at least one massive black hole by $z=5.5$, although the SMBH of the least massive halo has just recently formed. The more massive halos can host several black holes, and binary mergers of black holes contribute to their growth. Spatially, the SMBHs are distributed throughout the inner halo, and tend to wander within the stellar extent of galaxies, with particularly large excursions during merger and starburst-type events.

\begin{figure*}
\centering
\includegraphics[angle=0,width=0.9\textwidth]{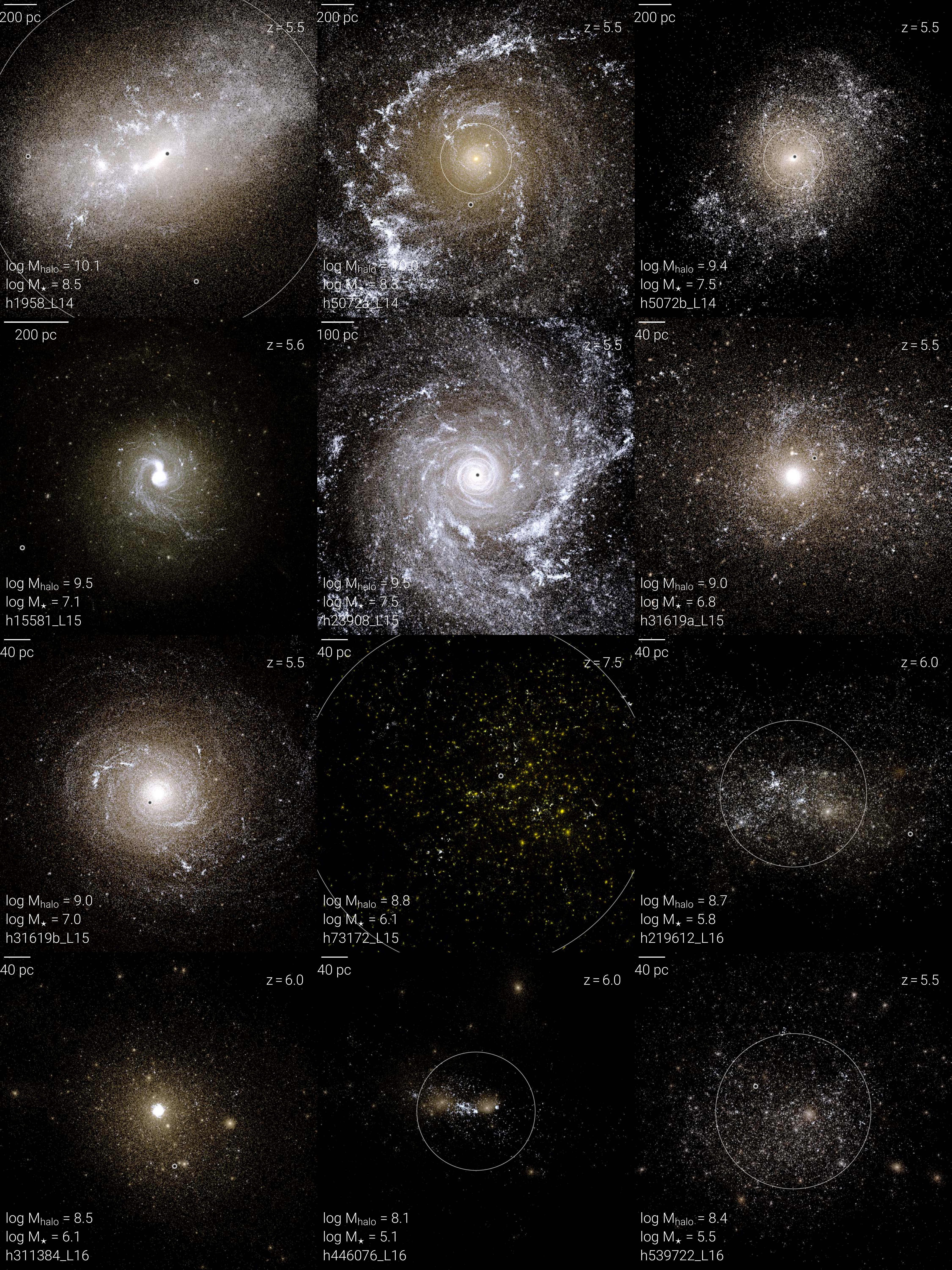}
\caption{ Gallery of mock JWST stellar light images, combining f200w, f115w, and f070w into a three-band color image. We show VESTRAL galaxies face-on, at $z \sim 5.5-7$. The extent of each image is 500\,pc, 1\,kpc or 2\,kpc (physical) depending on mass. A rich diversity is present, from compact bulges to extended, disk-like galaxies, to irregular and disturbed morphologies. In most cases, a large fraction of the stars, particularly younger, blue stars, are found in stellar clusters. White circles are stellar half-mass radii, and outlined black markers are massive black hole(s).
 \label{fig_gallery_stars}}
\end{figure*}

Figure \ref{fig_gallery_stars} visualizes the same galaxies at the same times, with a mock JWST stellar light view.\footnote{This 3-band color composite is meant to be indicative only, and not quantitative -- for these images we adopt a simplified treatment of the stellar spectra that is not fully consistent with our single star models.} Dust as well as nebular emission are neglected. Some galaxies are essentially ultra-compact stellar cores i.e. clusters, or largely spheroidal, with few additional extended components (h15581, h311384). Others are morphologically disturbed and could be classified as irregular (e.g. h219612, h446076, h539722), while some cases present clear disk-like, thin structure (h31619, h23908). Spiral arms are often visible in these cases (e.g. h5072), and their character tends to evolve from thin, narrow, and tightly wound within the inner disk to flocculent and clumpy arms at larger distances.

\begin{figure*}
\centering
\includegraphics[angle=0,width=0.8\textwidth]{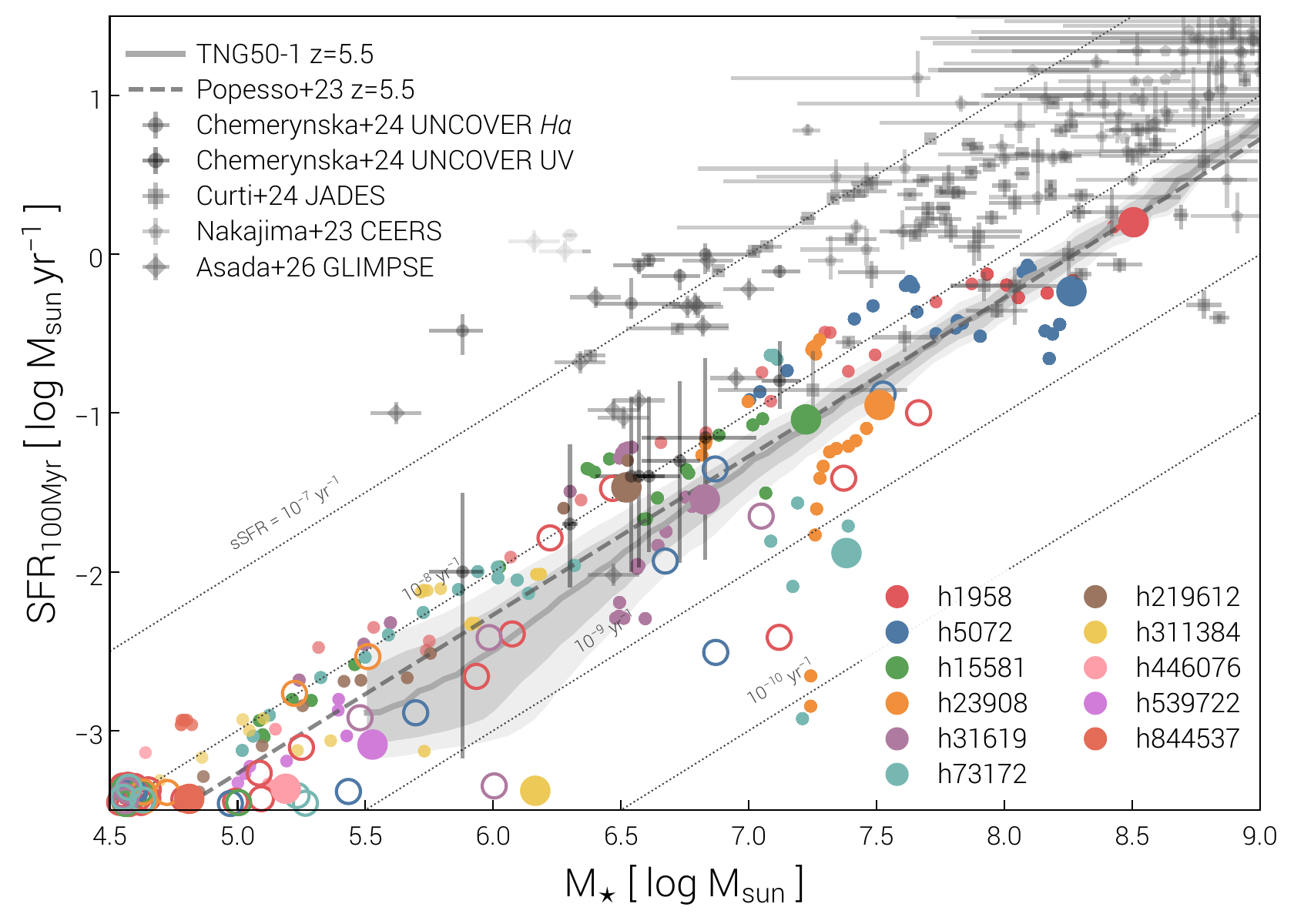}\\
\includegraphics[angle=0,width=0.195\textwidth]{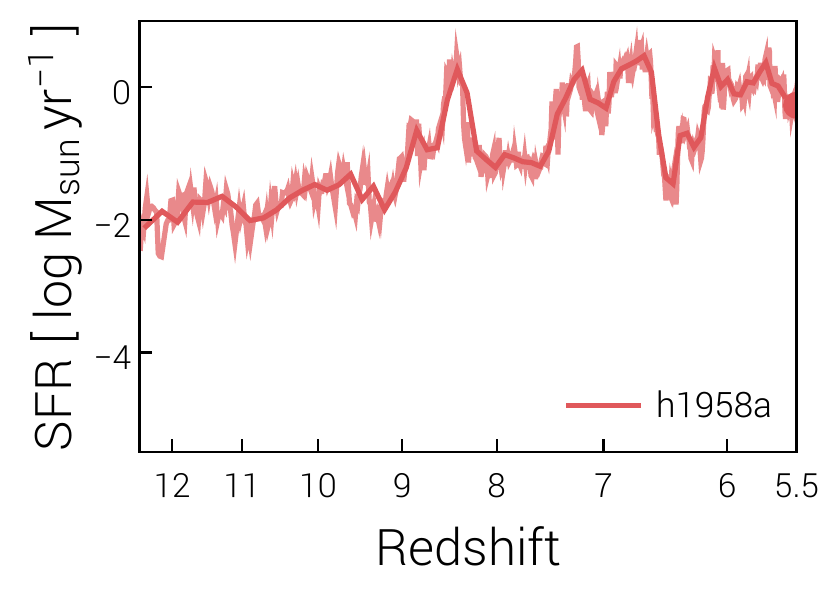}
\includegraphics[angle=0,width=0.195\textwidth]{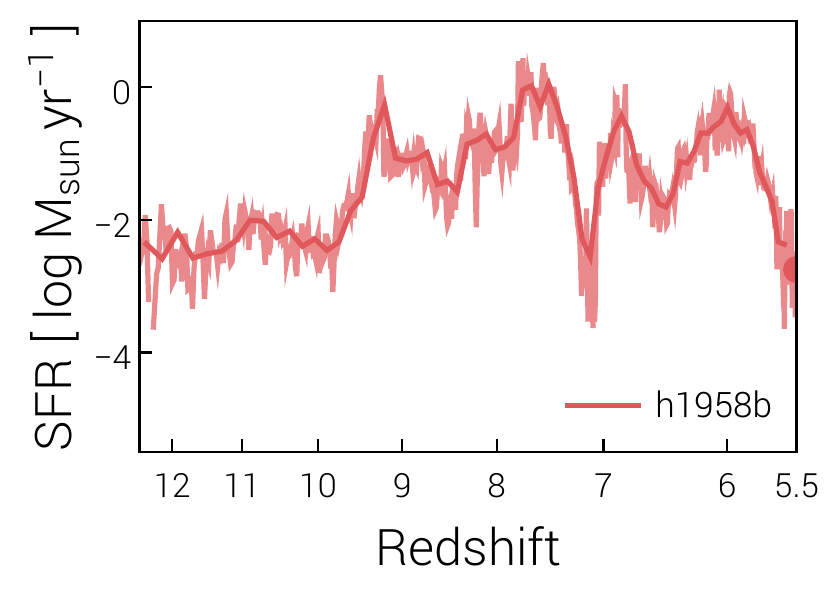}
\includegraphics[angle=0,width=0.195\textwidth]{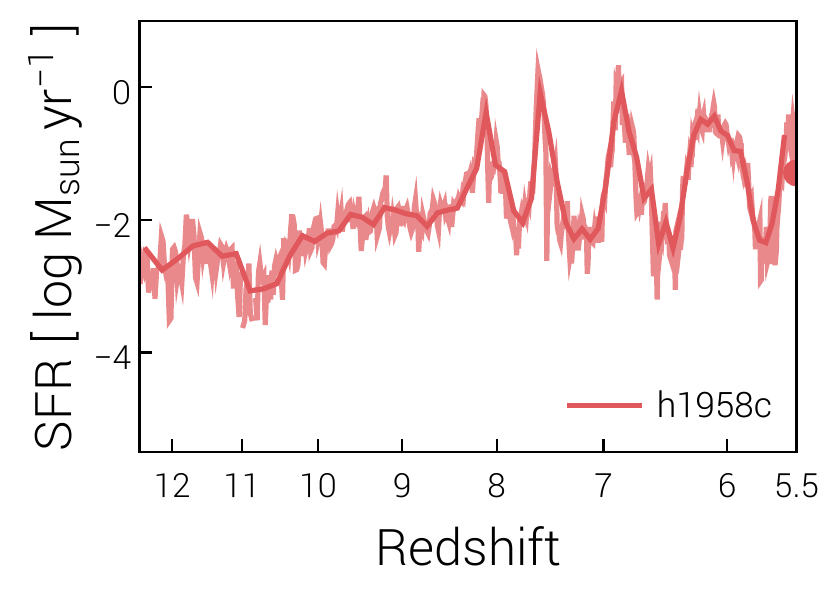}
\includegraphics[angle=0,width=0.195\textwidth]{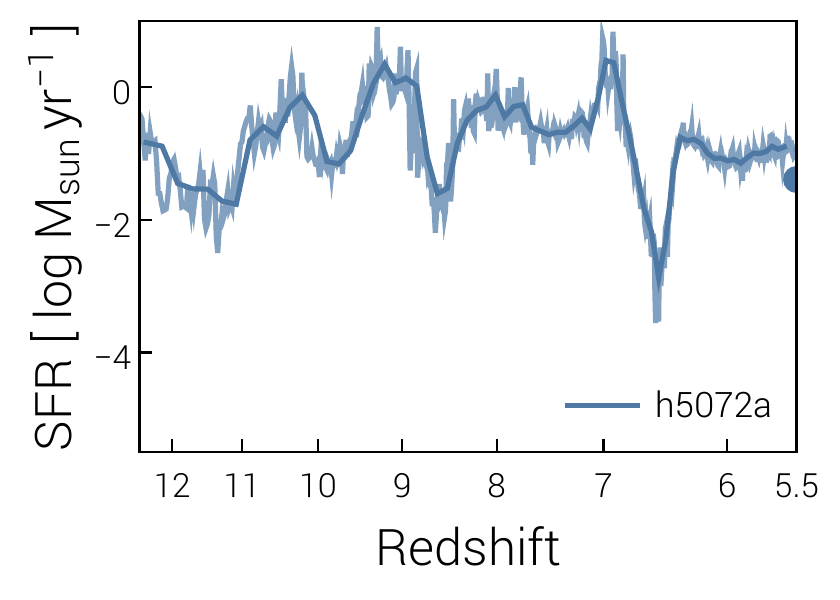}
\includegraphics[angle=0,width=0.195\textwidth]{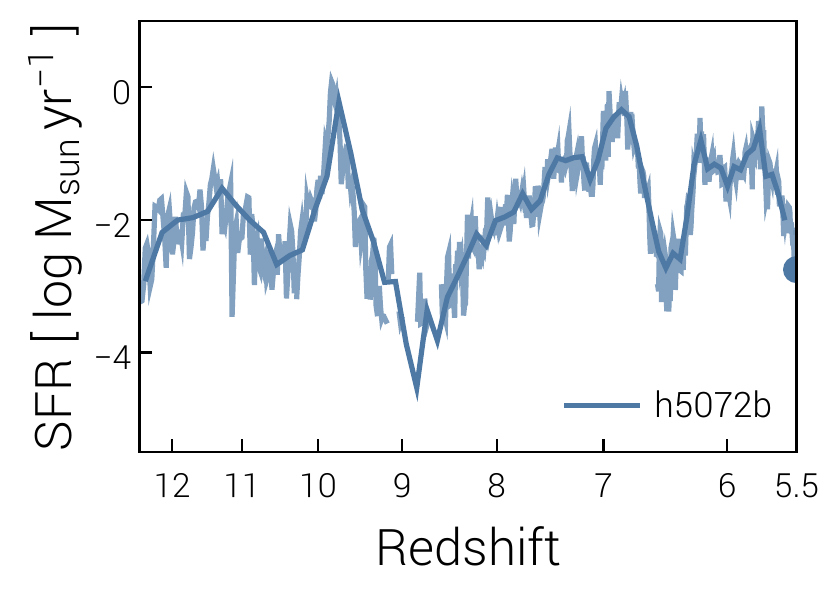}
\includegraphics[angle=0,width=0.195\textwidth]{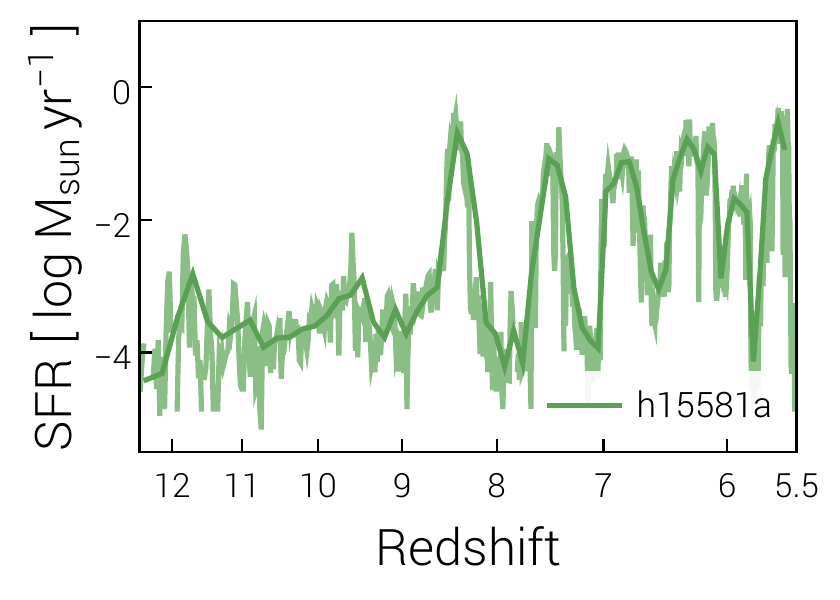}
\includegraphics[angle=0,width=0.195\textwidth]{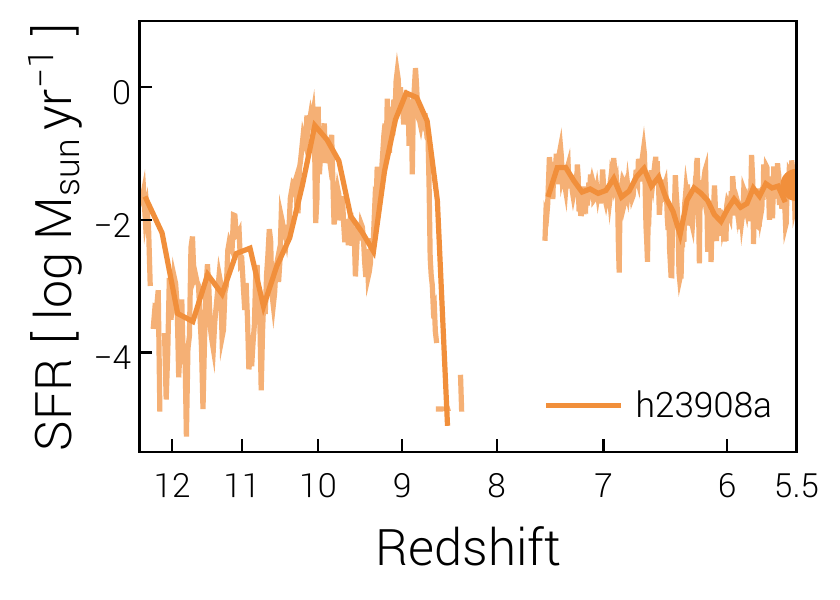}
\includegraphics[angle=0,width=0.195\textwidth]{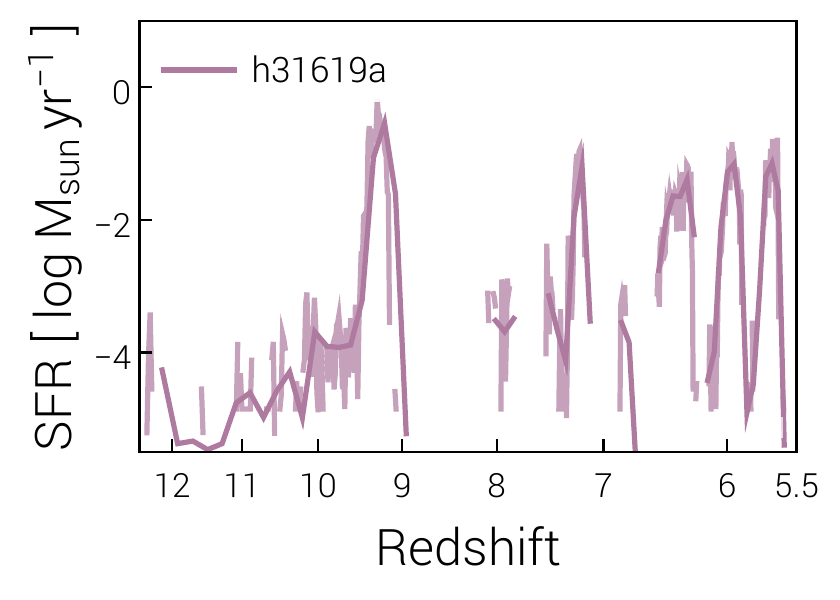}
\includegraphics[angle=0,width=0.195\textwidth]{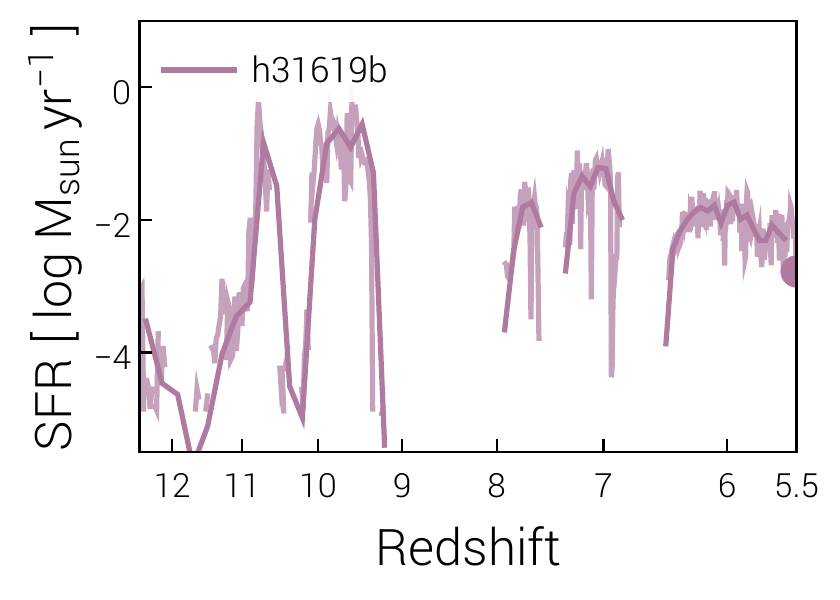}
\includegraphics[angle=0,width=0.195\textwidth]{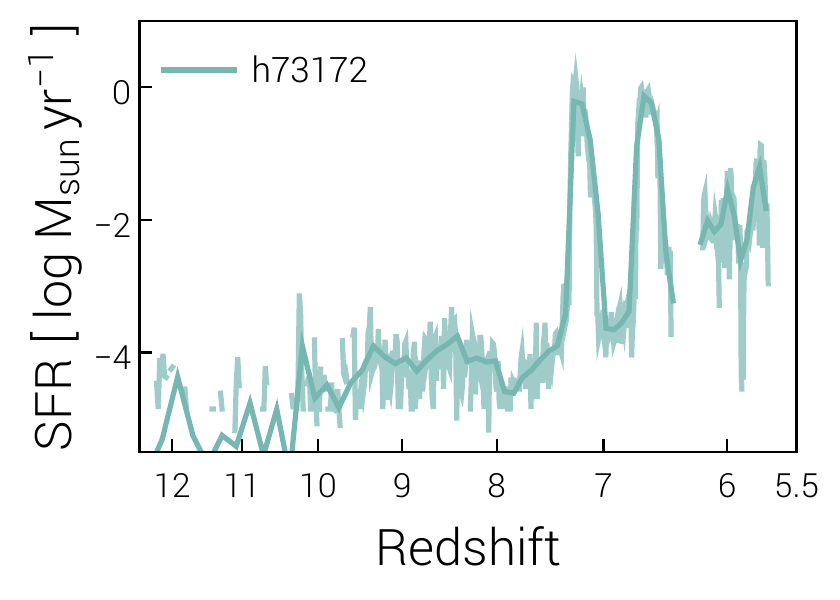}
\includegraphics[angle=0,width=0.195\textwidth]{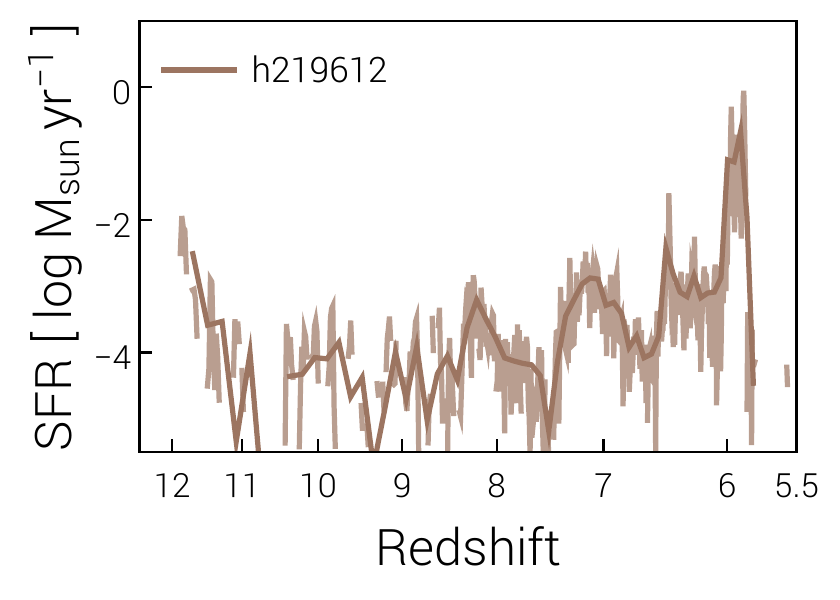}
\includegraphics[angle=0,width=0.195\textwidth]{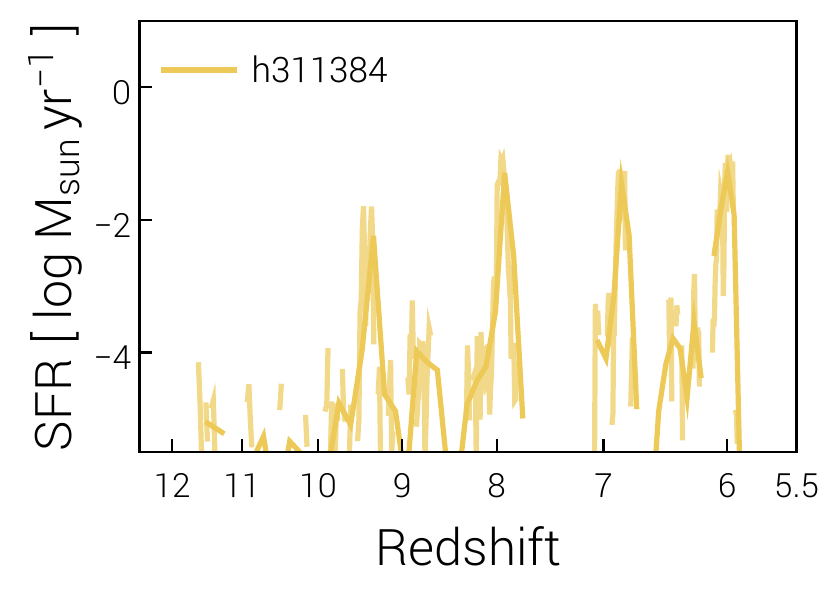}
\includegraphics[angle=0,width=0.195\textwidth]{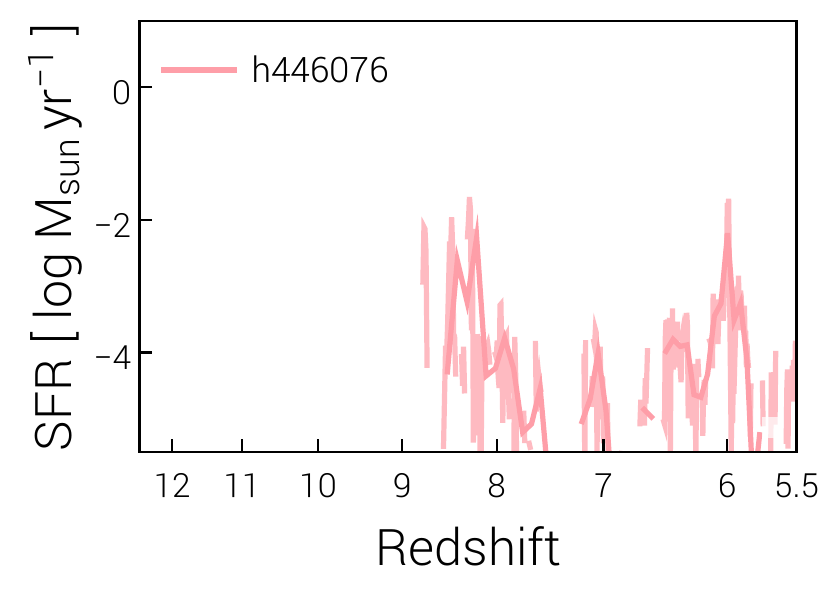}
\includegraphics[angle=0,width=0.195\textwidth]{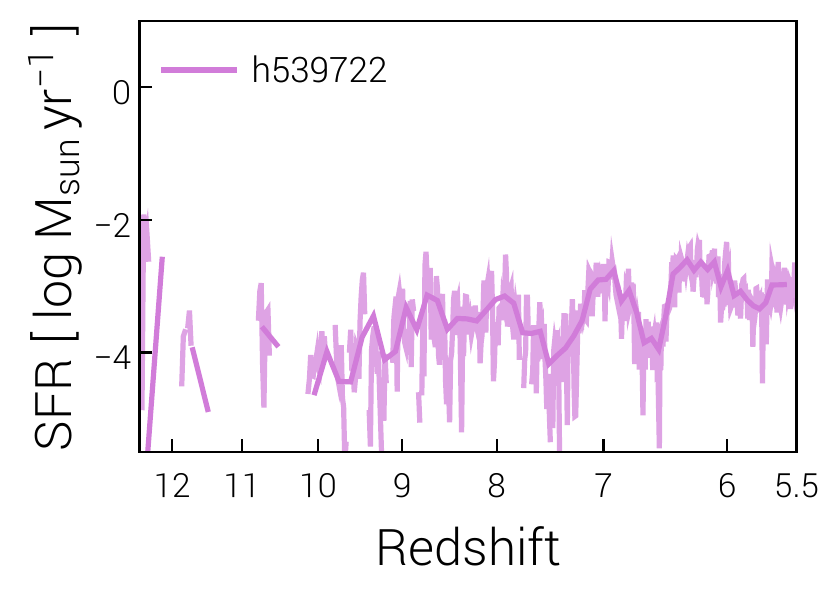}
\includegraphics[angle=0,width=0.195\textwidth]{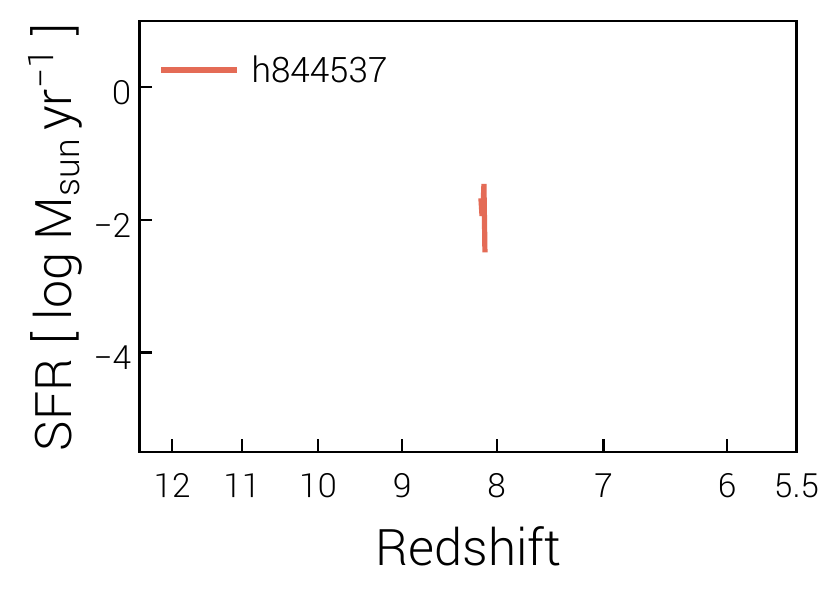}
\caption{ Star formation activity in VESTRAL. Top panel: galaxy star formation rate (SFR) versus stellar mass at $z=5.5$, where SFR is averaged over 100 Myr. The large colored circles show the primary target galaxy from each of our simulations at $z=5.5$, while the smaller filled circles show their evolutionary trajectories, and the open circles show additional nearby galaxies at $z=5.5$ within each zoom region (see text). We compare to TNG50 (shaded band) as well as various observational datasets at $z \sim 6$ \protect\citep{popesso23,chemerynska24,asada26,curti24,nakajima23}. Lower panels: individual SFHs from $z=12$ to $z=5.5$, binning on 1\,Myr (light) and 10\,Myr (dark) time scales. The $\rm{SFR_{100 Myr}} - M_\star$ relation has a well defined main sequence across our sample, while individual galaxy SFHs are highly variable.
 \label{fig_sfr}}
\end{figure*}

Most strikingly, the stellar bodies of these galaxies are often (although not always) characterized by a large number of stellar clusters. From visual inspection alone, these span a wide spectrum of masses, sizes, and ages. Observations with JWST have revealed the existence of compact star clusters at $z \gtrsim 6-10$ \citep{vanzella23,adamo24} that can comprise a large fraction if not the majority of the total stellar mass \citep{mowla24,adamo25}. These are potentially seed sites of massive black hole formation via stellar collisions \citep{greene20}, as well as the progenitors of low-redshift globular clusters \citep{claeyssens26}. Future work will study the formation mechanisms and physical properties of star clusters (\textcolor{blue}{Nelson et al. in prep}) and other ultra-dense stellar structures including nuclear stellar disks (\textcolor{blue}{Pillepich et al. in prep}) in these simulations.

\subsection{Star formation}

Figure \ref{fig_sfr} provides an overview of the star formation activity of the simulated galaxies. The top panel shows the $\rm{SFR}-M\star$ relation, i.e. the star formation main sequence (SFMS). Here we measure SFRs on 100\,Myr time-scales for the simulated galaxies. To do so, we sum the total stellar mass formed over this time period, considering all stars in the subhalo. Diagonal lines indicate constant values of specific star formation rate (sSFR) from $10^{-7} \rm{yr}^{-1}$ to $10^{-10} \rm{yr}^{-1}$.

In this and many subsequent figures, we adopt the following plotting style for our simulation suite. The primary zoom targets i.e. the most massive galaxies from each simulation at the final redshift of $z=5.5$ are shown with the large filled color circles. Each color shows a different simulation. Smaller filled color circles show the evolutionary trajectory of these galaxies on this plane. Each shows the main progenitor of the galaxy going backwards in time, with steps of $\Delta z = 0.2$ up to a maximum of $z=10$ or $\log(M_{\rm \star,min} / \rm{M}_\odot) = 4.5$. Opacity decreases towards high redshift. Large open color circles indicate other, additional galaxies within each zoom simulation, also at $z=5.5$. These are only included if they are within the high-resolution regions (i.e. contamination free). Finally, if a galaxy falls off the edge of the plot, we plot it (as an upper limit) on the axis line, for visibility.

As two benchmarks, we show the result for the $\rm{SFR-M_\star}$ relation from TNG50 at $z=5.5$ \citep[thick gray line and percentile bands][]{pillepich19,nelson19b}. We also compare to the empirical model of \citet{popesso23}, likewise at $z=5.5$, which is in remarkable agreement. We then make several comparisons to recent observations with JWST.\footnote{Throughout this paper, we do so at face-value, by contrasting values directly from the simulations with those inferred from observations, the latter of which are sensitive to assumptions related to the stellar IMF, line luminosity to SFR conversion factors, and so on. Future work with detailed forward modeling will instead produce synthetic observations that can be directly compared to data.} First, \citet[][JADES; squares]{curti24} and \citet[][CEERS; pentagons]{nakajima23} infer SFRs using $\rm{H\alpha}$ or $\rm{H\beta}$ emission lines. We sub-select on redshift and require $\Delta z < 1.0$ and $\Delta z < 2.0$, respectively, to avoid comparing with galaxies at significantly different times. On average, these samples show SFRs elevated above the \citet{popesso23} relation (and TNG50) by $\sim 0.5$\,dex, indicating measurement differences, sample bias, and/or preferentially high SFRs at high redshift. However, they primarily contain more massive galaxies than our simulation sample, and the overlap in mass is minimal.

We also compare to JWST results obtained in strong-lensing fields: \citet{chemerynska24} from UNCOVER (A2744; circles), and \citet{asada26} from GLIMPSE (AS1063; diamonds). These much smaller samples probe the faint end and begin to have excellent overlap with our simulations. In both cases, SFRs are based on the $\rm{H\alpha}$ line luminosity and several additional assumptions, i.e. \citet{asada26} assume ten percent solar (stellar) metallicity, BPASS binary spectra, and a Chabrier IMF. As SFR tracers, this makes them sensitive to $\sim$\,10 Myr timescales. The inferred values tend to be higher than our simulated values, by factors of a few to ten, at fixed stellar mass. However, \citet{chemerynska24} also provide UV-based SFRs (dark gray circles), sensitive to longer $\sim$\,100 Myr timescales, as we measure here from our runs. In this case, inferred values are much lower, have significantly more uncertainty, and are broadly comparable to the simulations.

\begin{figure}
\centering
\includegraphics[angle=0,width=0.47\textwidth]{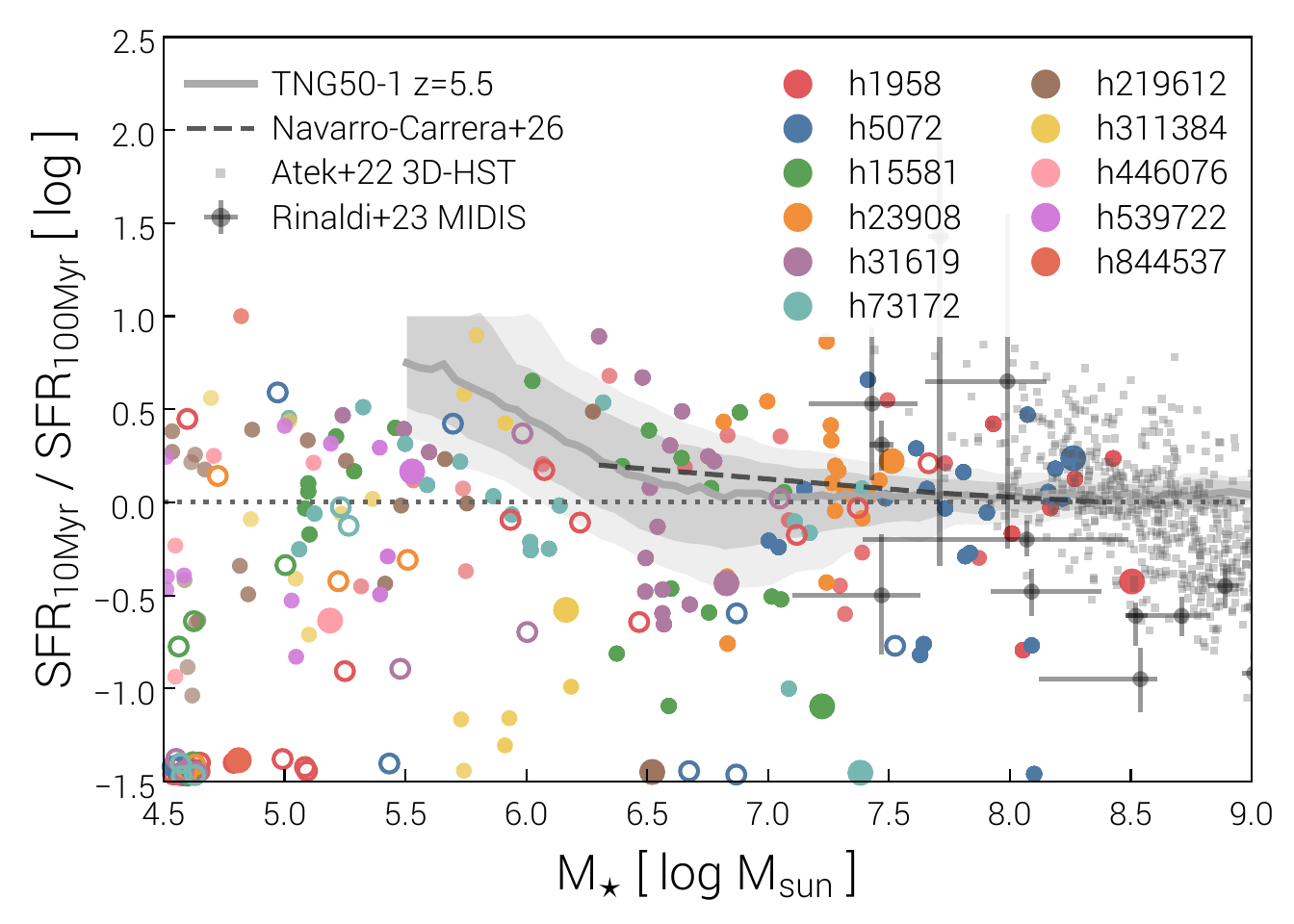}
\caption{ Ratio of galaxy star formation rate measured on 10\,Myr versus 100\,Myr timescales, as a proxy for star formation variability. Deviations from unity indicate that the short time-scale SFR differs substantially from longer time-scale activity. We make face value comparisons to several observational measurements, from high redshift \protect\citep{rinaldi23,navarrocarrera26} to low redshift \citep{atek22}.
 \label{fig_burstyness}}
\end{figure}

\begin{figure*}
\centering
\includegraphics[angle=0,width=0.8\textwidth]{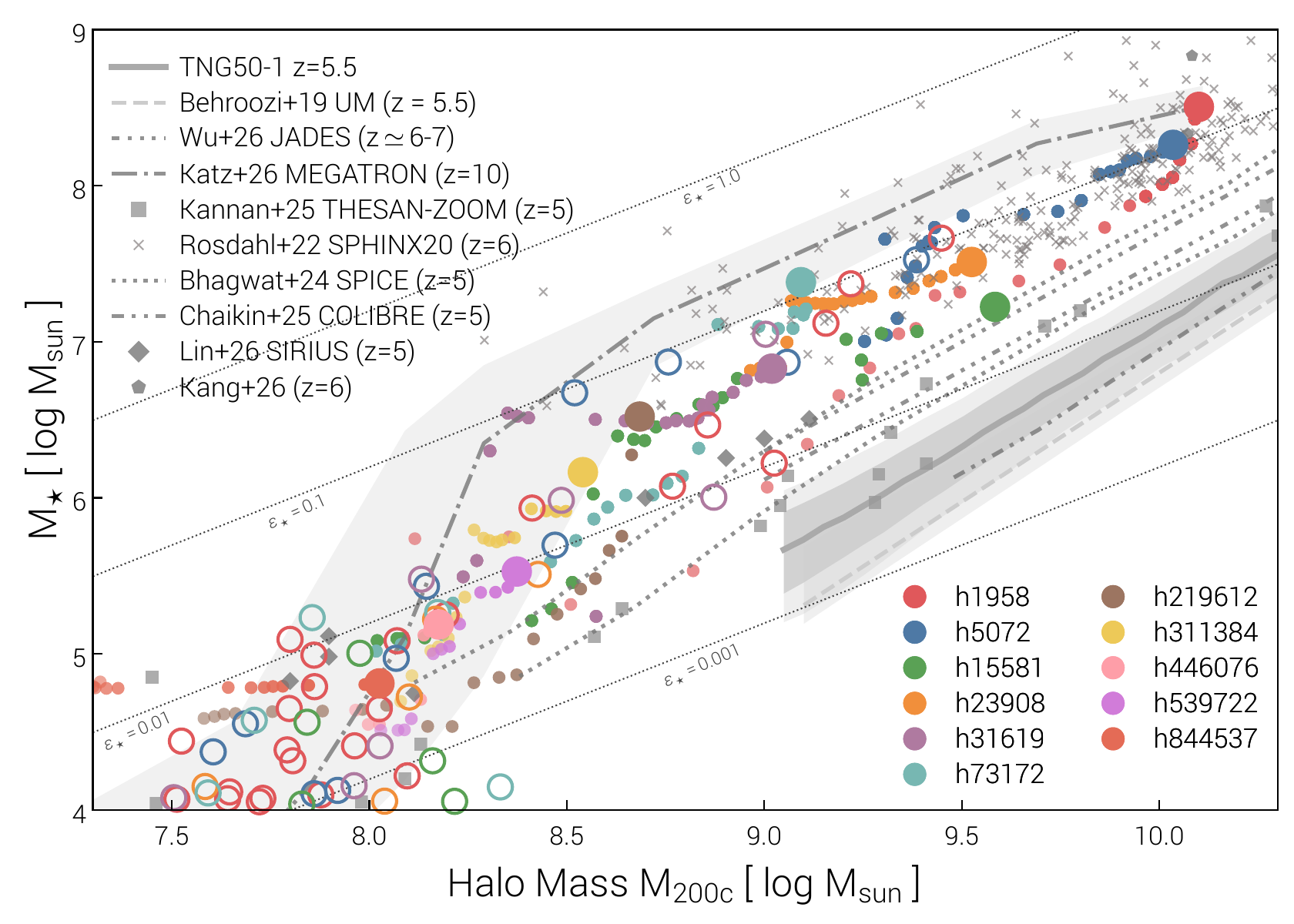}
\includegraphics[angle=0,width=0.49\textwidth]{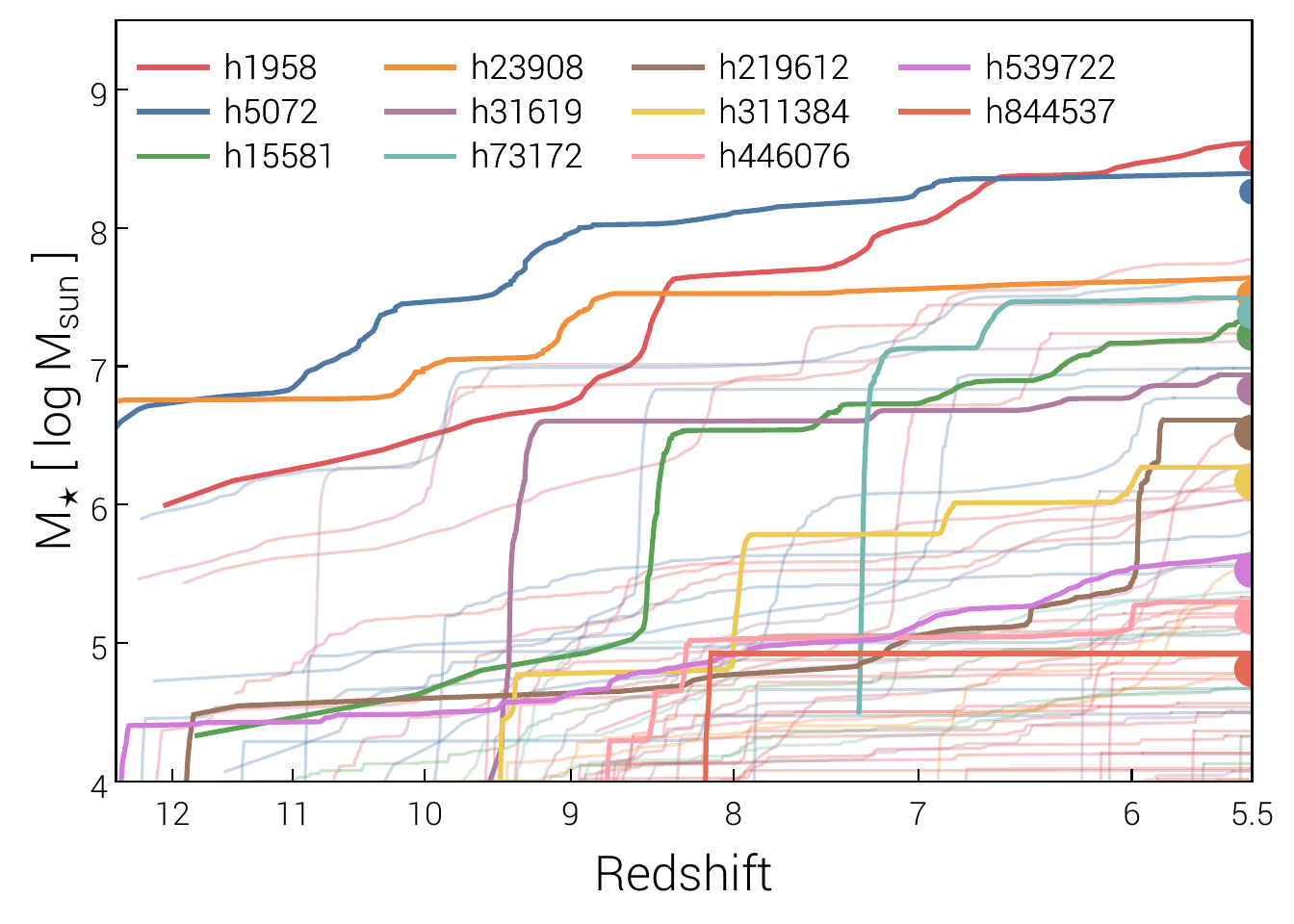}
\includegraphics[angle=0,width=0.49\textwidth]{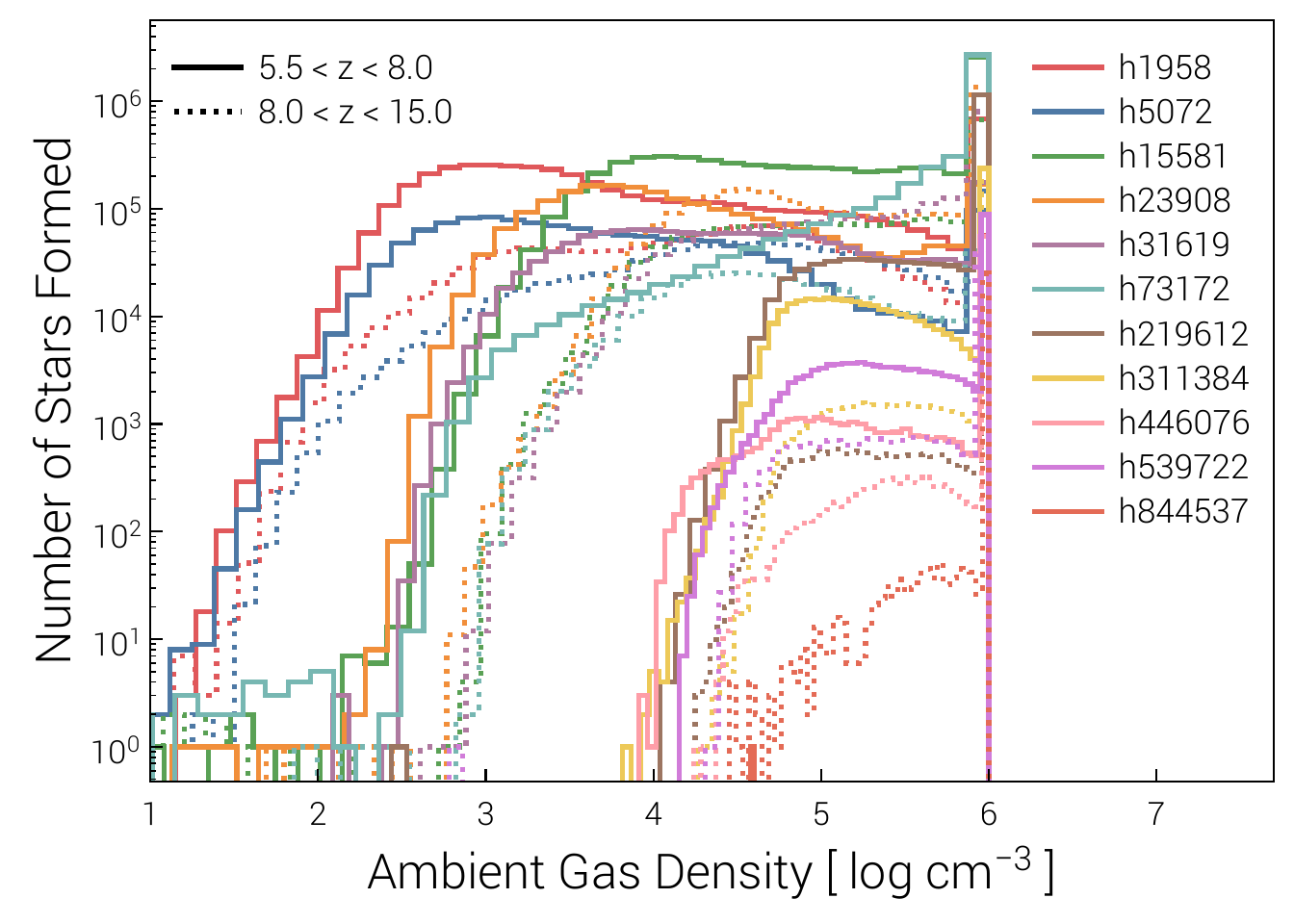}
\caption{ Stellar mass growth in VESTRAL. Main panel: stellar mass to halo mass relation at $z=5.5$. The (large, small) colored circles show our ($z=5.5$, past evolution) simulation results, as before. Comparisons are made to empirical abundance matching constraints \protect\citep{behroozi19}, recent dynamical pair constraints \protect\citep{wu26}, TNG50 \protect\citep{nelson19b,pillepich19}, and several other galaxy formation simulations \citep{rosdahl22,bhagwat24,kannan25,chaikin26,katz26,lin26,kang26}. Lower left: individual stellar mass evolution tracks versus redshift. Thick lines show the primary zoom targets, while thin fainter lines show other galaxies within their Lagrangian regions. Lower right: the gas density distribution at the sites of star formation, split into two redshift bins.
 \label{fig_mstar}}
\end{figure*}

If we decrease the measurement timescale from $100$\,Myr to $10$\,Myr, the scatter significantly increases, by a factor of $\sim 5-10$, without appreciably shifting the normalization of our $\rm{SFR-M_\star}$ relation (not shown). We reach values up to factors of $\sim 4-5$ larger than those shown, albeit only rarely i.e. for short periods of time. On $100$\,Myr timescales we find few `starbursts', i.e. outliers far above the nominal relation. However, we do find examples of outliers far below. Any SFR values below the bottom of the panel are placed at the bottom x-axis for visibility, and we find (rare) cases where a galaxy, having undergone an intense recent star formation and stellar feedback-driven outburst event, finds itself having negligible star formation activity over the past 100\,Myr.

The lower panels of Figure \ref{fig_sfr} show individual star formation history examples. They are ordered in descending galaxy stellar mass, from our most massive (h1958) to least massive (h844537), and derived from the formation times of all the stars that form each galaxy at $z=5.5$, rather than tracking the main progenitor branch of each merger tree through time. High-mass galaxies are characterized by continuous star formation that still varies by $\sim 2$\,dex in a quasi-episodic fashion. These simulations have numerous additional galaxies available for study, some are shown as indicated by the `b' or `c' labels next to the halo numbers. Intermediate mass galaxies are much more variable, and have 10\,Myr SFHs that drop to zero for extended periods of time, up to $\sim 100$\,Myr. These mini-quenching episodes and their mass-dependent duty cycles are an important aspect of galaxy self-regulation at high redshift \citep{attard26}. Our lowest mass halo has a single burst of star formation, after which it is permanently quenched by reionization.

Figure \ref{fig_burstyness} presents a common measure of SFR variability: the ratio of 10\,Myr to 100\,Myr averaged SFR values. This is accessible via observations with the ratio of $\rm{H\alpha}$ to UV derived SFRs, and we compare to inferences from MIDIS at $z \simeq 7-8$ based on LePHARE modeling \citep{rinaldi23}. We also include the median trend at $z=4-6$ from JADES \citep{navarrocarrera26}, as well as measurements at lower redshift $z \sim 1$ from 3D-HST \citep{atek22}. All suggest significant scatter and values ranging from $0.1$ to $10$. For reference, the horizontal dotted line indicates unity i.e. a smooth SFH. Across our sample we see similar population-level variability (at $z=5.5$). At the same time, the highly variable small colored circles reveal that individual galaxies have comparable or even larger scatter during their evolution.

Observationally, the UV to $\rm{H\alpha}$ luminosity ratio can be of order 100, and depends on galaxy mass as well as galactocentric distance \citep{mehta23}. Lower mass galaxies are more frequently outliers from this value, indicating increased variability on $< 100$\,Myr time-scales, with little evolution with cosmic time \citep[$1 < z < 7$;][]{perry25}. At the same time, the scatter in the $\rm{H\alpha}$-inferred SFMS increases towards high redshift (and towards lower stellar mass), suggesting more variable and perhaps shorter burst time-scale SFHs at early times \citep{clarke25}. The observed ratio between $\rm{SFR_{UV}}$ and $\rm{SFR_{H\alpha}}$ has large scatter, easily up to a factor of ten, and may be larger for lower-mass galaxies \citep{rinaldi23,simmonds25}. At low mass ($M\star \lesssim 10^7$\msun), the apparent similarity of starburst and main sequence trends suggests that star formation is either incredibly variable, or that current sensitivity limits favor detections of recently bursting i.e. high $\rm{H\alpha}$ luminosity galaxies that are, at the time of observation, rapidly assembling a large fraction of their stellar mass, with corresponding low stellar ages \citep{rinaldi22,endsley25,mitsuhashi26}.

\subsection{Stellar mass assembly}

Figure \ref{fig_mstar} shows the stellar-to-halo mass relation (SHMR; main panel), the evolutionary tracks of stellar mass growth (lower left), and the gas density distribution sampled by newly formed stars (lower right). In the main panel, the colored circles show our primary zoom targets, their evolutionary history, and other available galaxies, as in the previous figure.

The four diagonal dotted lines indicate constant star formation efficiencies $\epsilon_\star = M_\star / f_{\rm b} M_{\rm halo}$ of unity (top), 10 percent, one percent, and 0.1 percent (bottom). Our simulations can approach or exceed $\epsilon_\star = 0.1$ but do not closely approach unity, above which galaxy stellar masses would be in tension with a full conversion of the available baryon reservoir into stars, assuming that halos host the universal baryon fraction \citep{boylankolchin23}.

Even the classic and rather indirect abundance matching method is limited by completeness and sensitivity at high redshift. The resulting SHMR inference currently provides, at best, constraints down to $M_\star \gtrsim 10^{8}$\msun i.e. $M_{\rm halo} \gtrsim 10^{11}$\msun, providing no direct overlap with our simulated galaxies \citep{shuntov25}. Nonetheless, at slightly higher masses, the inferred star formation efficiencies, or baryon conversion efficiencies, $\epsilon_\star = M_\star / f_{\rm b} M_{\rm halo} \sim 1$ approach unity, signaling rapid growth wherein galactic SFRs are progressively closer to halo growth rates $\dot{M}_{\rm halo}$ at early times \citep{paquereau25}.

\begin{figure*}
\centering
\includegraphics[angle=0,width=0.48\textwidth]{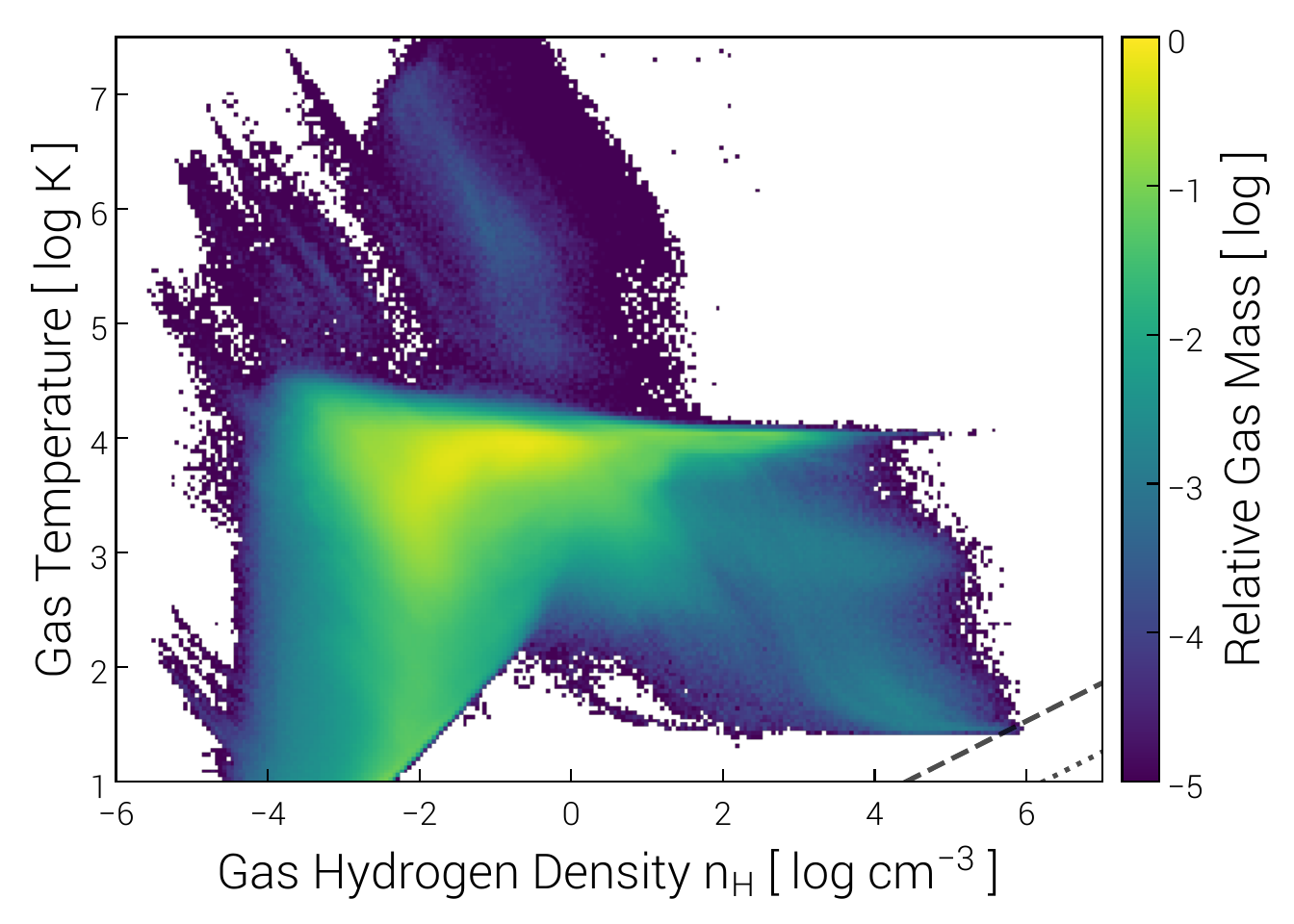}
\includegraphics[angle=0,width=0.48\textwidth]{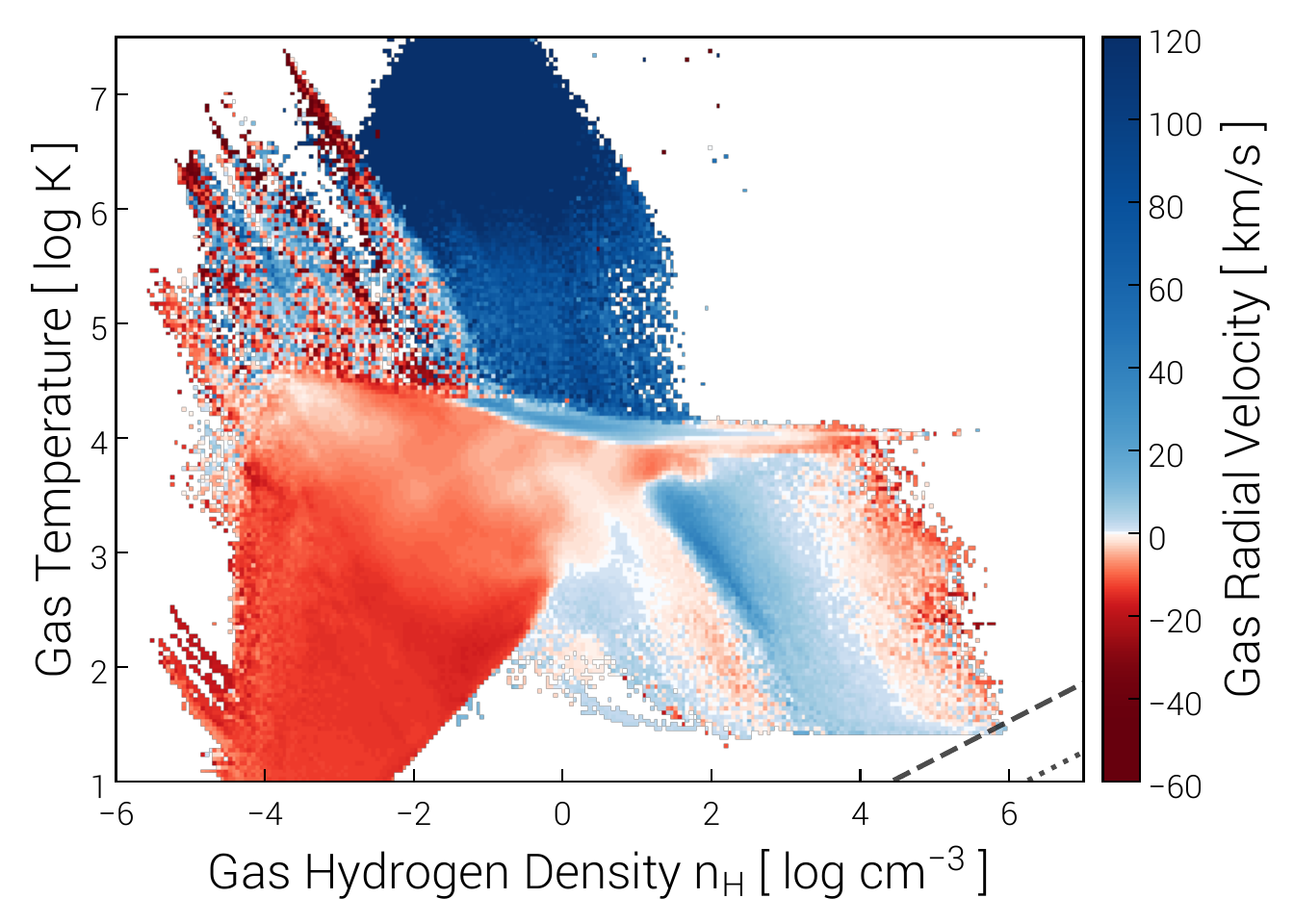}
\caption{ Representative density-temperature phase diagram in VESTRAL (h73172 at $z \simeq 9$). The left panel shows the distribution of gas mass, while the right panel shows the mean radial velocity in each bin. We include all high-resolution gas within $5 R_{\rm 200c}$, and plot as a function of H nuclei (physical) number density. For reference, the diagonal lines mark one and eight times the local Jeans mass, beyond which star formation occurs.
 \label{fig_phase}}
\end{figure*}


Despite potential caveats, we also show the empirical UniverseMachine (UM) model at $z=5.5$ \citep{behroozi19}, with the caveat that this SHMR has been shown to under-predict JWST galaxy number counts at high redshift \citep{finkelstein23}. Recent dynamical measurements from JADES using a sample of ten galaxy pairs suggest a higher normalization \citep[][dynamical and velocity-only models shown]{wu26}. Unfortunately, both are entirely extrapolations in our mass regime, and only start to provide constraints at $M_\star \gg 10^{8.5}$\msun. Therefore we do not attempt to make any direct comparison, but include them only as reference points. In general, our simulations have a somewhat steeper stellar mass to halo mass relation, and overall higher normalization, resulting in larger stellar masses than would be expected from UM at a given halo mass. However, galaxies can reside on the inferred low-redshift SHMR but have significant early growth, such that there is little to no regulation of stellar mass assembly at (sufficiently) high redshift \citep[see discussion in][]{katz25}. Finally, we note the recent $z \sim 0$ photometric abundance matching results of \citet{xu26} with DESI. That work finds a strong upturn of the low-mass SMF, due to a previously missed and significant presence of low-mass, central, red dwarfs. The implication is a \textit{rising} SFE for low-mass galaxies with $M_{\rm halo} < 10^{10}$\msun, and a SMHM relation significantly above the other empirical constraints we show here. Future realizations of our galaxy physics model for higher mass halos, and to lower redshift, will be able to quantify the level of (dis)agreement with observational SHMR constraints. At present, it is not possible to make strong statements in either direction.

We also compare to several other theoretical models at $z=6-10$. In particular, TNG50 at $z=5.5$ (thick gray line and shaded bands) has a SHMR essentially in agreement with UM at $M_\star > 10^{9}$\msun, down to $M_\star = 10^{5.5}$\msun which is the minimum mass accessible with TNG50 \citep{pillepich19,nelson19b}. 
MEGATRON (dot-dashed line and shaded band; $z=10$, the lowest redshift available) has a steeply rising SHMR up to $M_\star \sim 10^{6.5}$\msun, before flattening. We show the fiducial model result, while the other variations explored in MEGATRON are similar at low mass, and vary between this relation and the UM result at $M_\star > 10^{8.5}$\msun \citep{katz26}. Our stellar masses tend to be towards the lower edge of their lower $1\sigma$ band.

We include the individual THESAN-ZOOM target galaxies at $z=5$ \citep[variable numerical resolution, gray squares;][]{kannan25}, the median relation from SPICE, including their `smooth' (upper) and `bursty' (lower) models \citep[dotted lines;][]{bhagwat24}, and the $z=6$ galaxies of SPHINX20 \citep{rosdahl22}. Both are RT simulations that tend to have stellar masses about $\sim 0.5$\, dex lower, at fixed halo mass. We also include the median SHMR relation from COLIBRE at $z=5$ \citep[m5 resolution;][]{chaikin26, schaye26}, as a recent example of a low-redshift robustly calibrated cosmological hydrodynamical simulation model. We show results from the SIRIUS simulations, that are most similar to ours in terms of single-star modeling and resolution \citep{lin26}, as well as the recent \citet{kang26} simulations (upper and lower pentagons marking their GTT and SINK models, respectively).

Broadly, at fixed halo mass, our simulations produce galaxy stellar masses at $z \sim 6$ that fall within the ranges of these other models. For a given halo mass, the stellar masses expected from different cosmological hydrodynamical simulations at these early epochs can vary by up to a factor of ten. This is larger than the variation between $z=0$ calibrated models with respect to the $z=0$ SHMR, but not unexpected at such high redshift.

The lower left panel of Figure \ref{fig_mstar} shows evolutionary tracks of stellar mass growth versus redshift, by accumulating the initial masses of all stars when they form. One thick solid line indicates the primary galaxy of each simulation, while fainter lines show the same additional galaxies as open circles in other panels. The assembly of stellar mass is diverse: some galaxies show a smooth and continual increase, while others feature rapid starbursts (i.e. vertical segments) wherein the bulk of stars can be formed. These are interspersed with horizontal segments, indicating extended periods of quiescence during which little star formation occurs.

The lower right panel of Figure \ref{fig_mstar} characterizes star formation in terms of the distribution of gas density at the locations, and moments, when stars form. As our star formation criterion is based on a local Jeans mass threshold, this reflects the evolving density of gas unstable to collapse in high-redshift galaxies. Star formation occurs essentially above a threshold of $n > 100 \,\rm{cm}^{-3}$, and extends up to $n \simeq 10^{6}\,\rm{cm}^{-3}$, our imposed maximum for standard conditions, particularly for more massive halos. The distributions shift towards higher densities for more massive galaxies, and for stars formed at earlier times (dotted).\footnote{The average density at which stars form also increases with numerical resolution (not shown), since higher resolution shifts the Jeans-allowed region for star formation i.e. the diagonal lines towards higher density at fixed temperature. As a result, more massive galaxies also have more prominent low-density tails because they have currently been run at lower resolution, so star formation is permitted earlier.} Often well-characterized as single, strongly-peaked distributions, some galaxies nonetheless have more complex behavior, with extended tails and/or additional peaks indicative of altered ambient gas conditions for star formation during certain evolutionary periods. Star formation at $n \simeq 10^6 \,\rm{cm}^{-3}$ is particularly noteworthy, and we find this occurs preferentially in the most intense starbursts, possibly due to extreme compression in overlapping supernovae-driven outflows and/or high-density gas on the periphery of dying HII regions.

\subsection{Interstellar medium}

Figure \ref{fig_phase} presents a typical density-temperature phase diagram at $z \sim 9$. Gas within five virial radii of the halo is included. We show two views: the distribution of mass (left) and the galactocentric radial velocity at each point (right). Gas densities and temperatures span a large range, from $\sim 10^{6} \rm{cm}\,^{-3}$ (in the densest ISM clouds) to $\sim 10^{-5}\,\rm{cm}^{-3}$ (in the distant IGM voids), and from $\sim 10-30$\,K (in cold ISM clouds) to $10^{8.3}$\,K (supernovae-heated outflows), respectively. Note that the CMB temperature at $z = 9$ of $\sim 28$\,K prevents gas cooling down to extremely low temperatures. In addition, $z=9$ is before the onset of the metagalactic UVB, while at $z \lesssim 8$ the characteristic density-temperature relation of the IGM establishes, and the gas feature in the lower left of these panels is absent i.e. there is no low density gas with $n_{\rm H} < 10^{-2}\,\rm{cm}^{-3}$ with temperatures less than $\sim 10^3$\,K. Within the halo, a large fraction of gas is concentrated at the radiative cooling pile-up near $\sim 10^4$\,K. Hot, feedback-heated halo-scale flows can carry large amounts of energy but are generally sub-dominant to cooler outflow phases, the balance shifting with galaxy mass (\textcolor{blue}{Smith et al. in prep, Saha et al. in prep}). In contrast, we see substantial cooling below 10,000\,K.

Distance from the halo center increases along the diagonal in this space: low-density gas at $n_{\rm H} < 10^{-3}\,\rm{cm}^{-3}$ is beyond the virial radius ($R_{\rm 200c} = 2$\,kpc at this redshift), while high-density gas exceeding $10^2\,\rm{cm}^{-3}$ (at $\sim 10^4$\,K) to $10^4\,\rm{cm}^{-3}$ (at $\sim 10^2$\,K) resides within one percent of the virial radius, i.e. within 20 pc (not shown). As a result, the red bands of cool inflows (right panel) reflect accretion across the inner halo. Such inflows are preferentially metal-poor in comparison to metal-rich outflows, and such outflows can enrich the nearby IGM out to large scales (\textcolor{blue}{Kapahtia et al. in prep}). The region of feedback-heated hot gas at $> 10^5$\,K is strongly dominated by SN-driven outflows, extending from the galaxy-scale to the halo-scale and beyond. While the velocities shown are means in small regions of phase space, local kinematics can be more striking: the maximum outflow velocity for gas within the halo virial radius is $1,900\,\rm{km \,s^{-1}}$, while the fastest inflow velocity is $-\,600\,\rm{km \,s^{-1}}$.

At high densities, there is also a non-negligible amount of photoionized (HII region) gas at $\sim 10^4$\,K. For this galaxy at this moment of time, a large fraction of gas with $n_{\rm H} > 10^2\,\rm{cm}^{-3}$ is in such HII regions near young stars. In the simulations, we do not allow star formation in this gas. In general, star formation proceeds when gas crosses the diagonal lines in the lower-right of each panel, or when its density exceeds $10^6\,\rm{cm}^{-3}$. At this particular snapshot, only a small tail of gas exceeds the local Jeans criterion, and there is little ongoing star formation. In general, we consider the temperature-density structure of gas to be well captured up to $\sim 10^6\,\rm{cm}^{-3}$, and do not attempt to resolve it further, as physical processes we do not model, including optically thick dust cooling, cause temperature to begin to rise with increasing density \citep{klessen16}.

\begin{figure*}
\centering
\includegraphics[angle=0,width=0.94\textwidth]{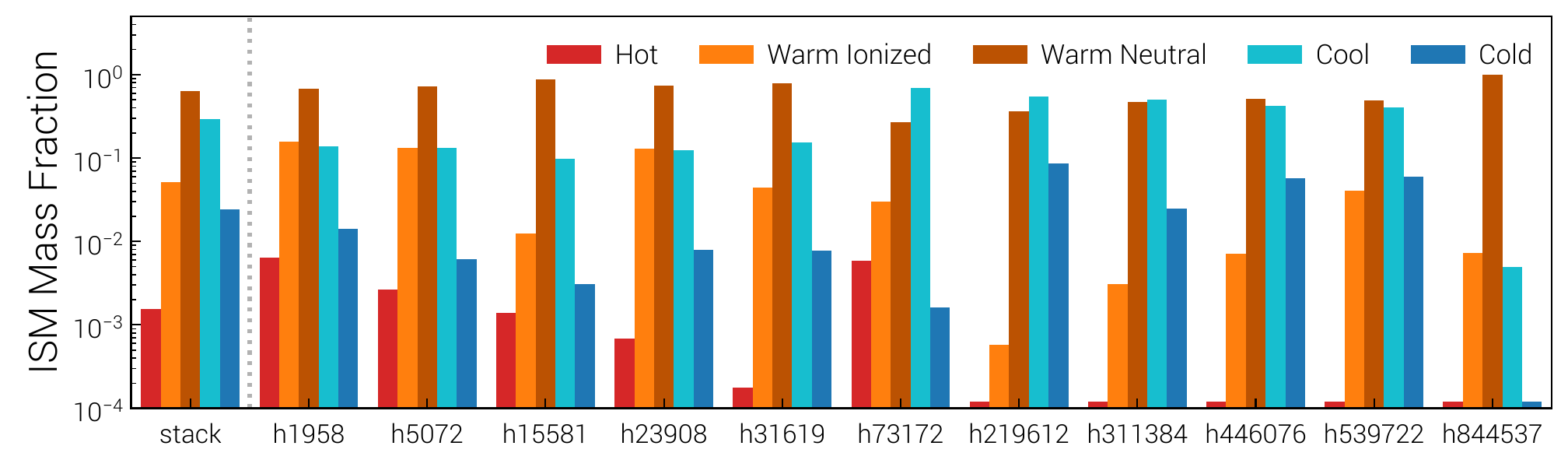}
\includegraphics[angle=0,width=0.94\textwidth]{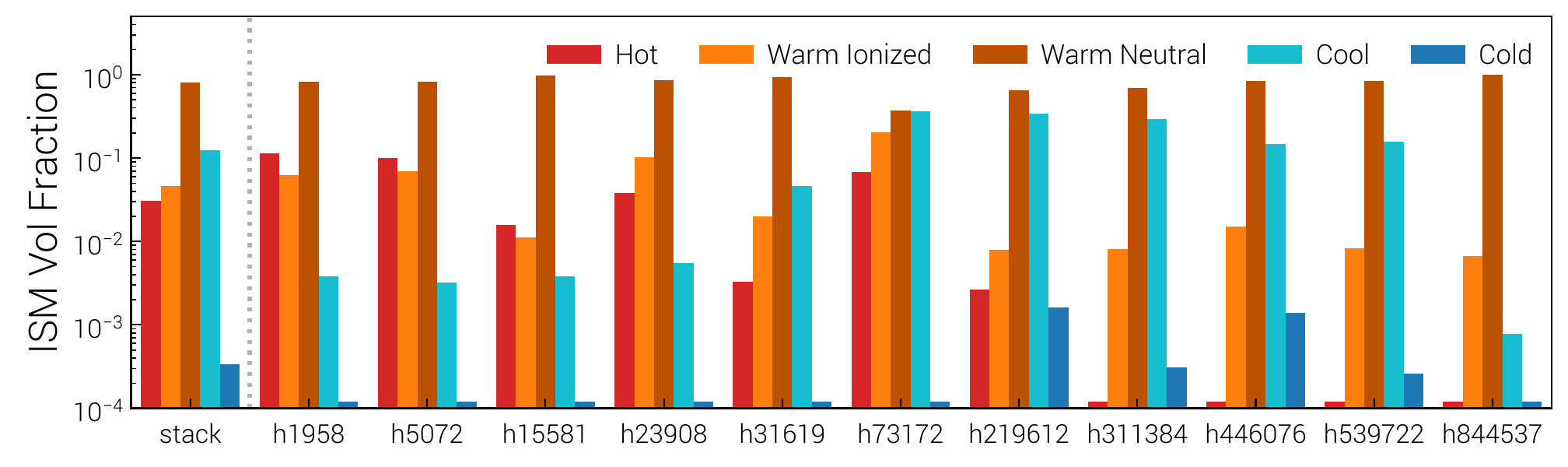}
\caption{ Mass (top) and volume (bottom) fractions for different phases of the ISM at $z=5.5$ in VESTRAL. The leftmost set of bars shows the stacked mean across galaxies, while the other sets show each individual galaxy. We decompose the ISM in into the following phases: hot $(T \geq 5 \times 10^4$\,K), warm ionized ($5000 \,\rm{K} \leq T < 5 \times 10^4$\,K, $x_{\rm HI} < 10^{-2}$), warm neutral ($5000 \,\rm{K} \leq T < 5 \times 10^4$\,K, $x_{\rm HI} \geq 10^{-2}$), cool ($100 \,\rm{K} \leq T < 5000$\,K) and cold $(T < 100$\,K), the fractions summing to unity. We include all gas within $r < 0.15 r_{\rm 200c}$, a spatial region that encompasses the galaxy.
 \label{fig_fracs}}
\end{figure*}

Figure \ref{fig_fracs} shows a decomposition of interstellar medium gas into its different principal phases. These are: hot $(T \geq 5 \times 10^4$\,K), warm ionized ($5000 \,\rm{K} \leq T < 5 \times 10^4$\,K, $x_{\rm HI} > 10^{-2}$), warm neutral ($5000 \,\rm{K} \leq T < 5 \times 10^4$\,K, $x_{\rm HI} \geq 10^{-2}$), cool ($100 \,\rm{K} \leq T < 5000$\,K) and cold $(T < 100$\,K). We show the mass fractions (top) and volume fractions (bottom), which in all cases sum to unity. Each halo is shown separately, as well as the composite stack (left). We consider all gas within $r < 0.15 r_{\rm 200c}$ that is meant to be characteristic of the galaxy scale, while remaining independent of the (highly variable) stellar half mass radius, and in general $r_{\rm 1/2,\star} / r_{\rm 200c} \sim 0.05 - 0.1$ in non-compact phases, i.e. this selection is similar to taking all gas within twice the stellar half mass radius.

The (SN-heated) hot-phase is abundant in more massive halos but negligible at lower mass, while the cool and cold phases have the opposite trend. The prevalence of the hot phase in high-mass halos shows that these galaxies have sustained and ongoing star formation sufficient to continually generate a hot, pressurized ISM component. The hot phase mass fraction peaks at $\sim 1$\%, and reaches $\sim 10$\% by volume, in the more massive halos. The cold phase can likewise reach $\sim 10$\% by mass, by is always negligible by volume. This reflects a highly clumpy, fractal-like ISM where the highest density peaks and sites of most intense star formation are localized to small, dense regions. The cold mass content is observationally traced by e.g. dust and [CII] emission with ALMA \citep{lagache18}. The cool (light blue) phase is always much more abundant than either. In the lower mass halos it can be roughly equal, in both mass and volume fractions, to the warm-neutral phase. 

The warm phase tends to be the most abundant, both in mass and volume, in all galaxies. The mass balance between the warm ionized medium (WIM) and warm neutral medium (WNM) varies from galaxy to galaxy, although the WNM is always dominant. It can make up $\gtrsim 80$\% of the interstellar medium, for galaxies at these masses and epochs. Overall, the phase structure we see reflects a heating-cooling balance between the various radiative cooling channels and heating driven by accretion as well as feedback. The WIM is particularly sensitive to the ionizing radiation from young massive stars, that is highly variable in time. The WIM is observationally traced by optical emission lines such as H$\alpha$ and [OIII] and accessible via JWST \citep{pirie25}. 

\subsection{Metal enrichment}

\begin{figure*}
\centering
\includegraphics[angle=0,width=0.8\textwidth]{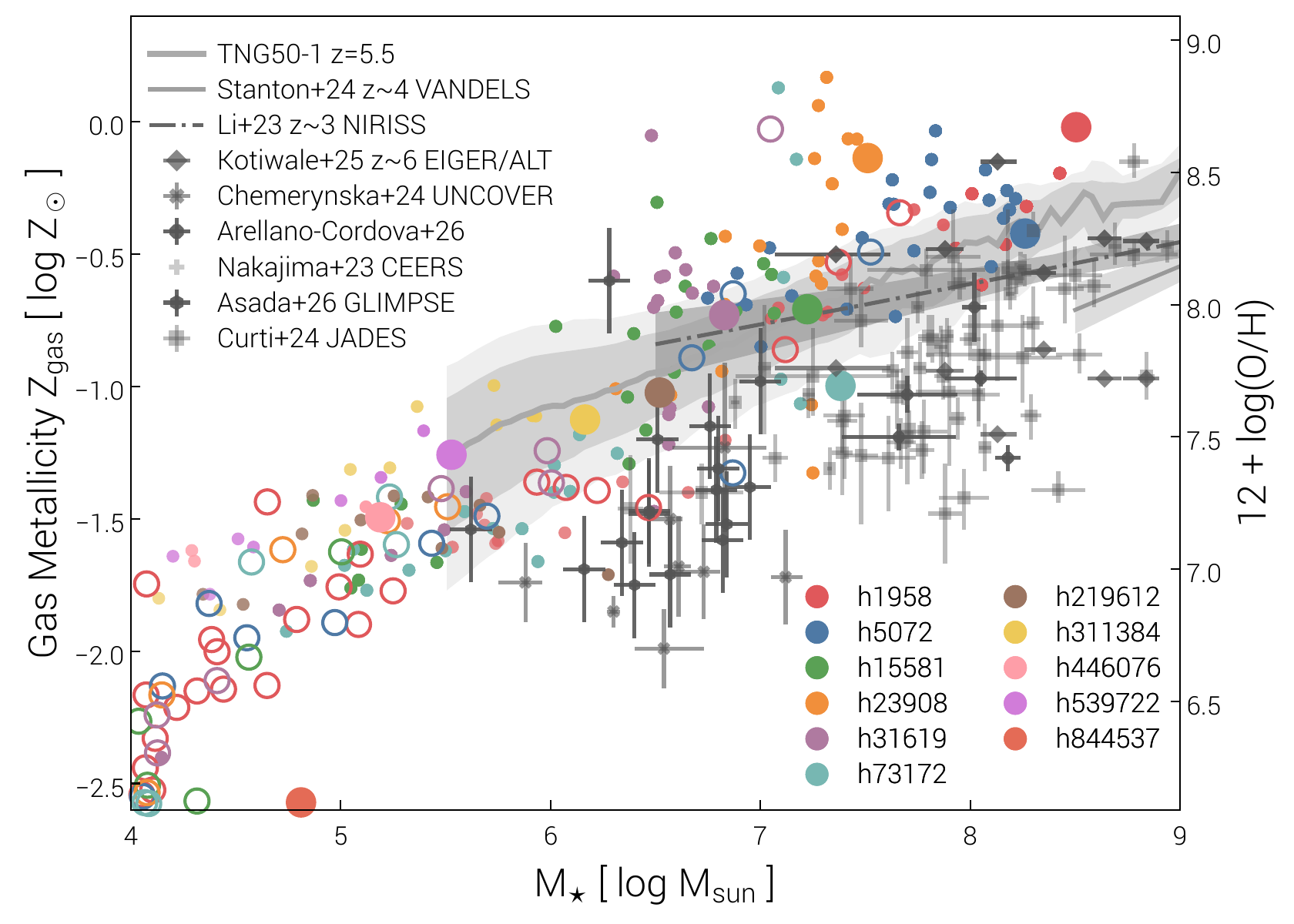}
\includegraphics[angle=0,width=0.49\textwidth]{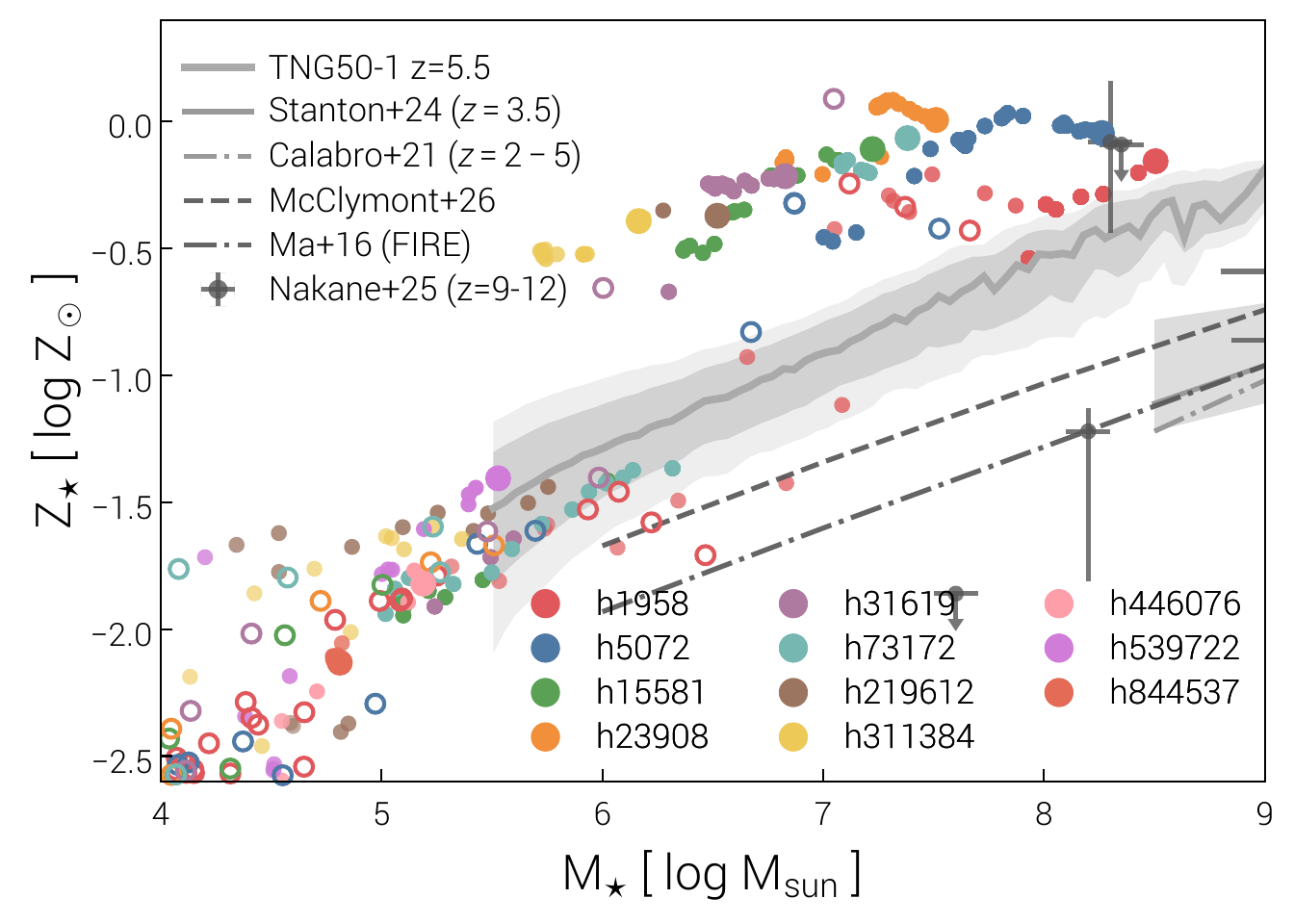}
\includegraphics[angle=0,width=0.49\textwidth]{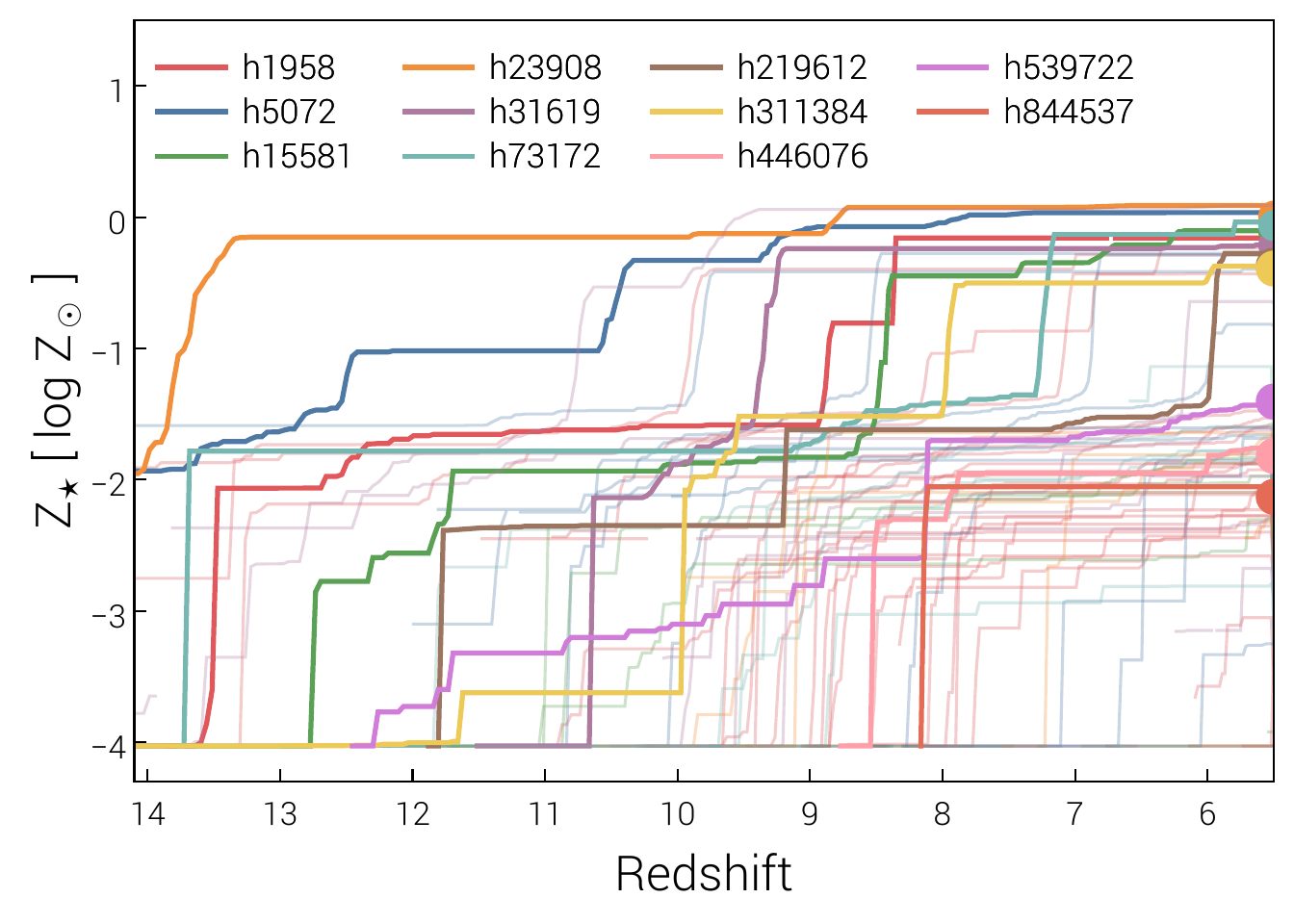}
\caption{ Metal enrichment in VESTRAL. Main panel: gas mass-metallicity relation at $z=5.5$ (star-formation rate weighted). Lower left: stellar mass-metallicity relation at $z=5.5$, with comparisons to observations primarily at $z \lesssim 5$ \protect\citep{cullen19,calabro21,stanton24}, JWST results at $9 < z < 12$ \citep{nakane25}, as well as the FIRE and THESAN-ZOOM simulations at $z \simeq 6$ \citep{ma16,mcclymont26}. Lower right: enrichment histories showing the buildup of galaxy stellar metallicity versus redshift. To avoid spurious oscillations and visual clutter due to merger tree noise, we enforce monotonicity. In general, both gas-phase and stellar MZRs form well-defined sequences, albeit with appreciable scatter. Galaxy metallicities range from $\sim$ one percent solar to $\sim$ solar over $M_\star = 10^{5-9}$\msun. Particularly in the case of the (mass-weighted) stellar metallicity, short episodes of enrichment can lead to rapid increases.
 \label{fig_metal}}
\end{figure*}

Figure \ref{fig_metal} shows metal enrichment and galaxy metallicities: the gas-phase mass-metallicity relation (MZR; main panel), the stellar MZR (lower left), and the evolutionary tracks of metallicity versus redshift (lower right).\footnote{In the simulations, we set initial metal species abundances as well as a solar metallicity value of $Z_\odot = 0.0139$ following \citet{asplund21}.} The simulated gas MZR is well-defined with relatively small scatter, both at $z=5.5$ (large colored circles) and throughout the evolutionary histories of galaxies (smaller colored circles). As a reminder, these markers show $\Delta z = 0.2$ increments up to $z=10$. Gas-phase metallicities increase from roughly one percent solar at $M_\star \sim 10^{5}$\msun to ten percent solar at $M_\star \sim 10^{7}$\msun and reach one third solar by $M_\star \sim 10^8$\msun. There is at least a factor of several scatter at fixed stellar mass, suggesting significant diversity in the metal enrichment of high-redshift galaxies. There is mild, if any, evolution in the slope and normalization of the MZR over this redshift range \citep[see also EXCELS and RUBIES;][]{stanton26,lewis26}.

For comparison, we include the TNG50 gas MZR at $z=5.5$ (thick gray line and two percentile bands), which is similar in its overall normalization but shallower in slope, tending to produce low-mass galaxies with somewhat higher metallicities, and high-mass galaxies with somewhat lower metallicities, than the current simulations. We also compare to observational inferences at lower redshift $z \sim 3-4$ \citep{li23,stanton24} that both adopt the \citet{bian18} empirical calibration, as well as $z \sim 5-7$ \citep{kotiwale26} based on the R3 calibration \citep[][both branches shown]{chakraborty25}, and the direct method inferences at $5 < z < 9$ for six galaxies from \citet{arellanocordova26}.

Given the significant systematic uncertainties inherent in gas-phase metallicity measurements, particularly those based on strong emission line ratio diagnostics \citep{sanders26}, together with the large theoretical uncertainties on metal yields, we do not draw any strong conclusions from these comparisons. Broadly speaking, additional empirical constraints at low mass ($M_\star < 10^{7}$\msun) would be useful. In the intermediate mass range of $10^6 < M_\star / \rm{M}_\odot < 10^7$ the simulations have metallicities broadly similar to data, but are larger than inferred values at higher masses, showing a relatively `steep' gas-phase MZR up to at least $10^8$\msun at $z=5.5$ with little sign of flattening or turnover. We leave the study of individual elemental abundances, the possible origin of nitrogen enhancements in high-z galaxies \citep{cameron26}, and the fundamental metallicity relation \citep{nishigaki26}, for future work.

The lower left panel of Figure \ref{fig_metal} shows the stellar mass-metallicity relationship. To provide a point of reference, we include previous simulation results from FIRE \citep[dark dash-dot line;][]{ma16} and THESAN-ZOOM \citep[dark dashed line;][]{mcclymont26}, both at $z=6$. We also include the TNG50 result. All three have comparable slopes, albeit with $\sim 0.3-0.5$ dex offsets in normalization. Observationally, even with JWST, stellar metallicity measurements at high redshift are available predominantly for galaxies more massive than those we simulate here \citep[e.g.][]{leung26,hamadouche26}. We include results from the (NIR)VANDELS survey at somewhat lower redshifts $z < 5$ \citep{calabro21,stanton24}. These only extend to $M_\star \gtrsim 10^{8.5}$\msun, making the overlap with our simulated sample minimal.

At high redshift we show the $9 < z < 12$ measurements of seven galaxies from \citet{nakane25}, where iron abundances [Fe/H] are fit using BPASS models, under the assumption that the UV light of these galaxies is dominated by their stellar components. As the FUV part of the spectra is strongly influenced by the iron content of massive stars, the iron abundance and inferred stellar metallicities are equated i.e. $\log{(Z_\star / Z_\odot)} = \rm{[Fe/H]}$. The two visible systems with constrained metallicities are GS-z11-0 and GS-z9-0, while the two upper limits are MACS0647-JD and JADES6438 (GHz2 and GN-z11 are visible off the right edge of the plot). Jointly, these suggest two dex scatter, i.e. galaxies with $M_\star \sim 10^8$\msun ranging in metallicity from nearly solar to one percent solar. Either the stellar metallicities of early galaxies are extremely diverse \citep{curti23}, or large uncertainties and/or systematics remain in these observational measurements.

Our simulations show a rather well defined stellar MZR at low-mass, with typical values of $Z_\star \sim 0.01 \,\rm{Z}_\odot$ for $M_\star = 10^{5}$\msun galaxies, increasing to $Z_\star \sim 0.04 \,\rm{Z}_\odot$ at $M_\star = 10^{6}$\msun and $Z_\star \sim 0.1 \,\rm{Z}_\odot$ at $M_\star = 10^{7}$\msun. However, we see a secondary sequence at high stellar metallicities of $Z_\star \sim 0.4 \,\rm{Z}_\odot$. More massive galaxies appear to reach this level during episodes of metal enrichment that can be either extremely rapid (e.g. h31619, green) or more gradual (e.g. h73172, red), as indicated by the evolutionary sequences of smaller colored points.  

\begin{figure*}
\centering
\includegraphics[angle=0,width=0.8\textwidth]{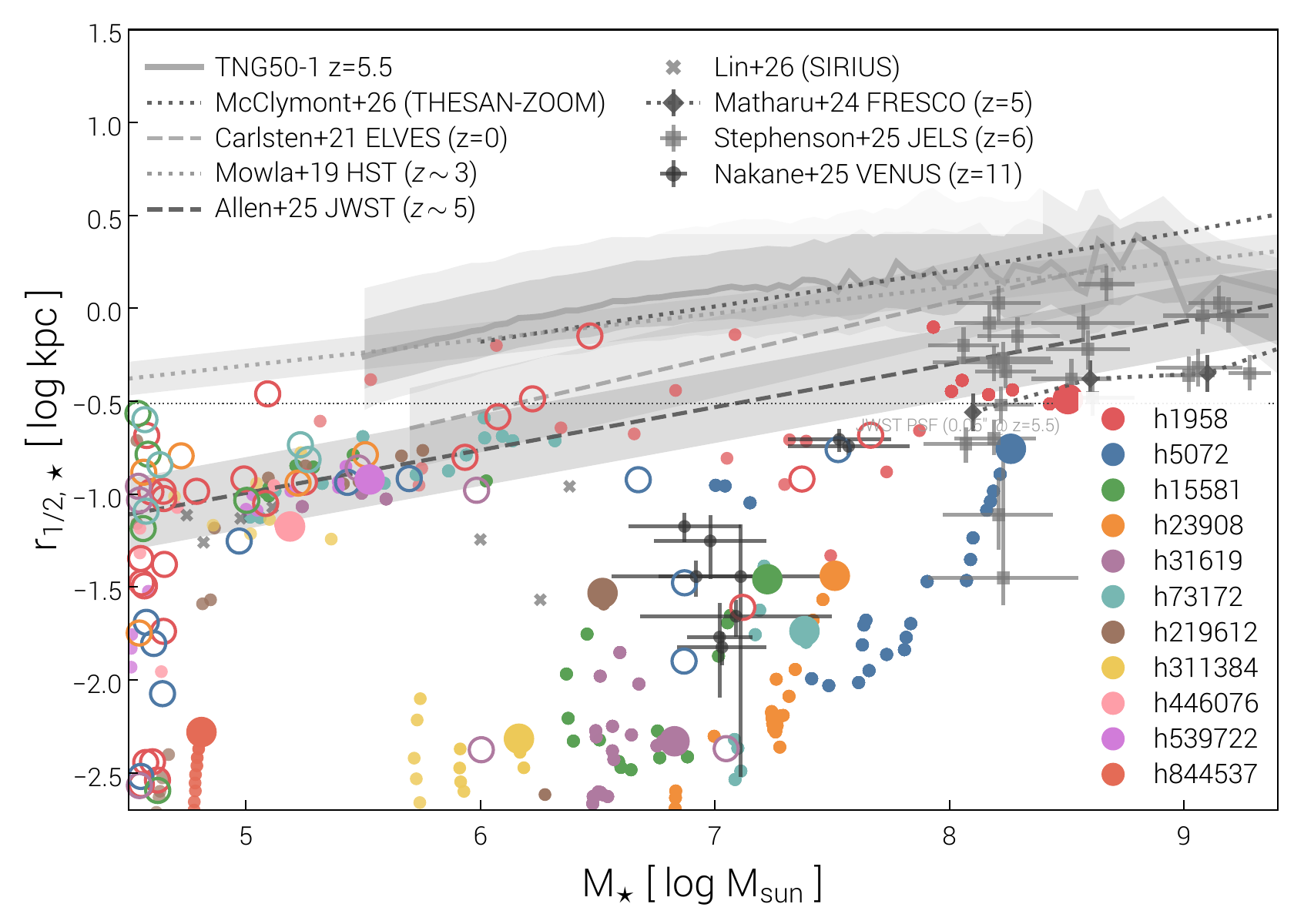}
\includegraphics[angle=0,width=0.49\textwidth]{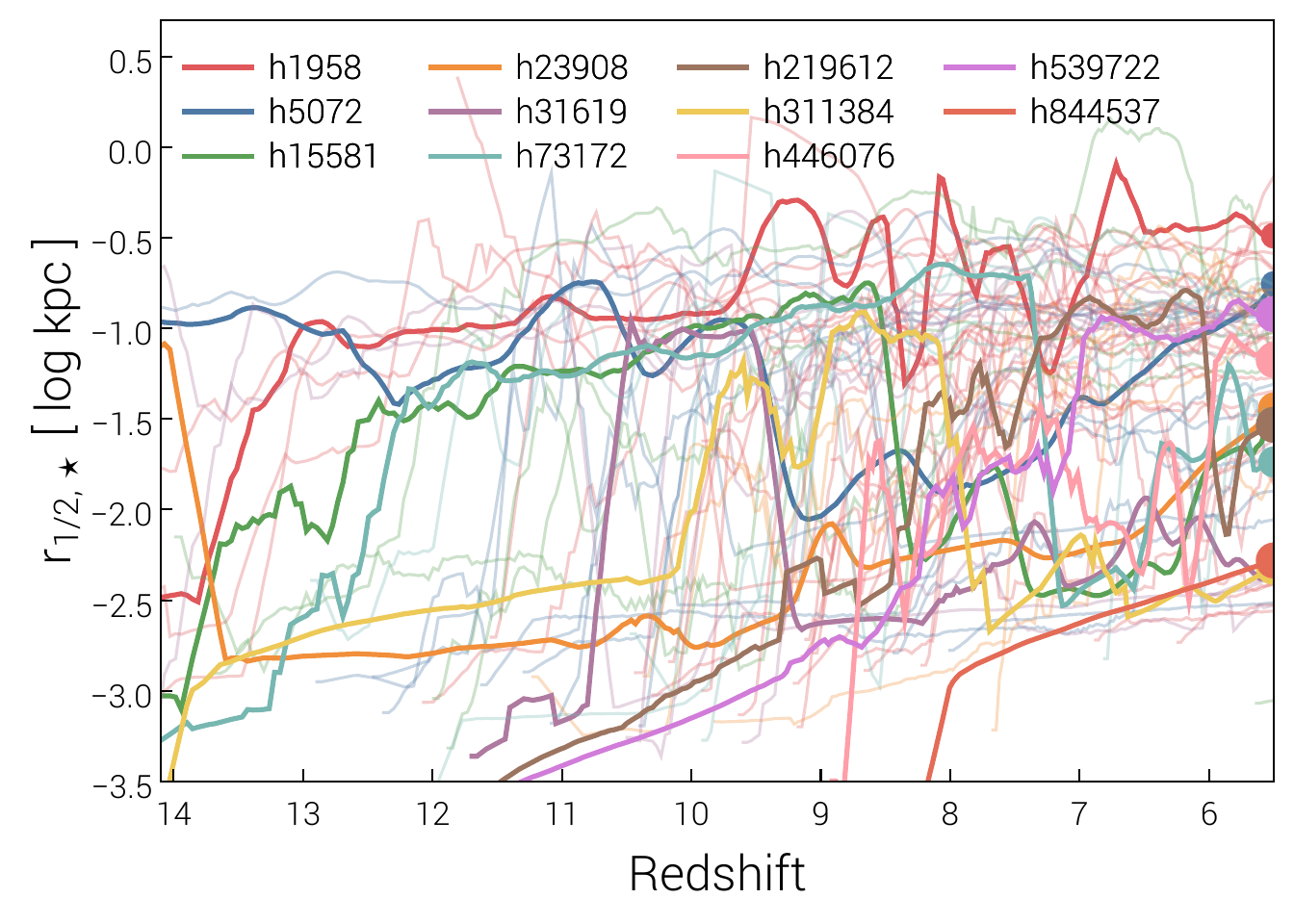}
\includegraphics[angle=0,width=0.49\textwidth]{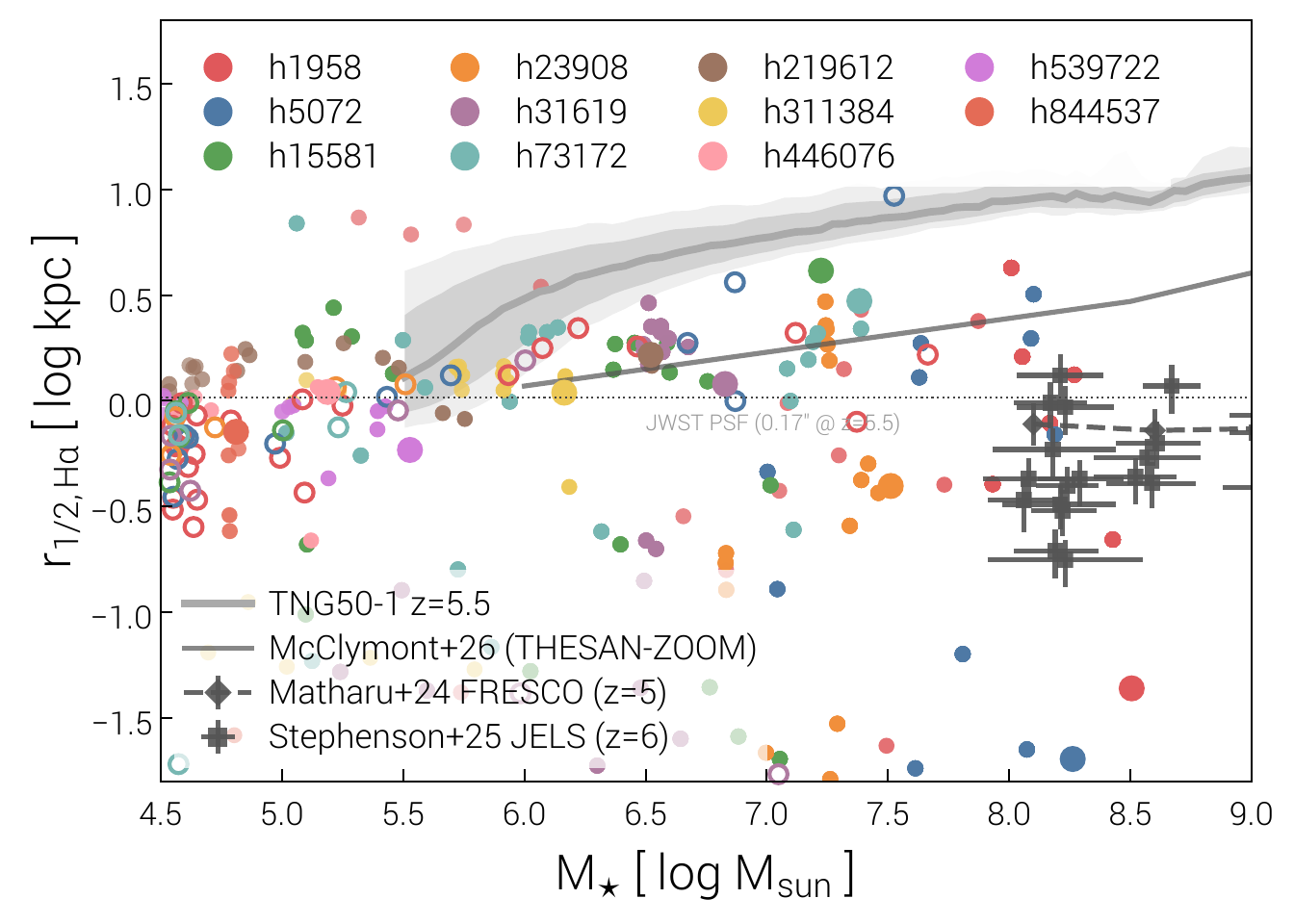}
\caption{ Galaxy sizes in VESTRAL. Main panel: stellar size mass relation, comparing the stellar half-mass radii in the simulations to stellar light effective radii measurements from JWST observations at $z \sim 5-11$ \protect\citep{matharu24,allen25,stephenson25,nakane26}. For reference, we also include the $z=0$ Local Volume results from ELVES \protect\citep{carlsten21}, as well as HST results at $z \sim 3$ \citep{mowla19}. Lower left: time evolution of stellar sizes from $z = 5.5$ to $z = 14$. Lower right: H$\alpha$ half light radii versus stellar mass, an observable tracer of gas sizes, in comparison to JWST data \protect\citep{matharu24,stephenson25}. We indicate JWST PSF FWHM values of 0.05'' (stars) and 0.17'' (narrow-band) arcsec at $z=5.5$ as horizontal lines \protect\citep{pirie25}. Galaxy stellar sizes are characteristically small, $\sim 100$\,pc, increase with mass, and occasionally undergo strong compaction events. Gaseous, H$\alpha$-traced sizes are larger, $\sim 1$\,kpc, albeit with large scatter.
 \label{fig_sizes}}
\end{figure*}

The lower right panel of Figure \ref{fig_metal} shows stellar enrichment histories from $z=14$ to $z=5.5$, a period of 750\,Myr. Here, we show instantaneous values based on merger tree tracking of the main progenitor. All galaxies begin at our metallicity floor of $10^{-4}\,\rm{Z}_\odot$, as the first star to form in each could be considered a pristine Pop III star. Subsequently, prompt enrichment occurs and establishes a Pop II metallicity floor of $\sim 0.01 \,\rm{Z}_\odot$. This value is remarkably uniform, across our wide range of galaxy masses and initial enrichment redshifts, that span from $z > 14$ to $z \sim 8$, depending on halo mass. More massive systems form their first stars, and experience initial enrichment, earlier. After this, galaxy metallicity generally builds up due to slow and steady self-enrichment that is, in some cases, enhanced by a particularly rapid phase. This tends to occur in our intermediate mass galaxies at $z \sim 6-8$ as a result of explosive starburst episodes. Systems that experience such events can reach maximal stellar metallicities of $\sim \rm{Z}_\odot / 3$, values that are comparable to those achieved in significantly more massive halos.

These periods of significant star formation, stellar mass growth, and metal enrichment preferentially produce young stars in the densest, central regions of galaxies. Stellar sizes can rapidly decrease as a result, reminiscent of the idea of galaxy compaction at lower redshift \citep{dekel14,zolotov15}.

\subsection{Sizes}

Figure \ref{fig_sizes} explores galaxy sizes, in terms of the stellar size-mass relation (main panel), the time evolution of stellar half-mass radii (lower left), and the star-forming gas size-mass relation, as traced by the $\rm{H}\alpha$ half-light radii (lower right). We measure stellar sizes as stellar half mass radii. Overall, $R_{\rm 1/2,\star} \sim 100$\,pc at $M_\star \sim 10^{5}$\msun, increasing to $R_{\rm 1/2,\star} \sim 300$\,pc at $M_\star \sim 10^{7}$\msun. Over this mass range, there is a well defined size-mass relation with moderate scatter. As galaxies exceed $M_\star \sim 10^{7}$\msun, however, they frequently -- although not always -- appear to undergo significant compaction events, that can decrease stellar sizes by factors of several to ten.

As in previous plots, we compare to TNG50 at $z=5.5$ (thick gray line and two percentile bands). Particularly at these low masses, we expect TNG sizes to be too large, due both to its limited resolution and sub-grid interstellar medium model \citep{pillepich19}. The $2\sigma$ scatter from TNG50 reaches stellar half-mass radii values as small as a few hundreds of pc, but not smaller. We also include simulation results from SIRIUS at $z \sim 5$ \citep[crosses;][]{lin26}, as well as the median relation from THESAN-ZOOM at $5 < z < 7$ \citep[dark solid line;][]{mcclymont26}. While the latter is similar to TNG50, the former produces stellar half mass sizes more similar to our results, including the potentially non-monotonic size-mass relation, and the existence of intermediate mass galaxies ($10^6 < M_\star / \rm{M}_\odot < 10^7$) with typical sizes of only a few tens of pc \citep[see also MAGE;][]{yao26}.

Observationally, we compare to two datasets that are for reference only: the $z=0$ size-mass relation for Local Volume dwarfs \citep[ELVES;][]{carlsten21}, as well as $z \sim 3$ results from HST \citep{mowla19}. The latter is an extrapolation for $M_\star < 10^{9.5}$\msun, i.e. over the full range shown here -- it is similar to TNG50 and above the stellar sizes we simulate here. On the other hand, the $z=0$ local dwarfs have a size-mass relation in impressive agreement with our $z = 5.5$ findings, albeit only for those high-$z$ galaxies that have not undergone strong starbursts and concomitant reductions in their stellar sizes. 

We show recent results from JWST \citep{allen25}, including the FRESCO survey \citep{matharu24} and JELS \citep{stephenson25}. All provide direct constraints on stellar sizes at $5 < z < 6$, albeit only at the massive end of our sample, $M_\star > 10^8$\msun. When relevant we take the rest-V-band (F356W) measurements. At the higher mass end of our sample, there is evidence for significant scatter in observed sizes, ranging from $\sim 30$\,pc to $\sim 1$\,kpc at fixed stellar mass. If this is also present at $M_\star \sim 10^7$\msun, it would be in nice agreement with our simulations. Although only an extrapolation, the \citet{allen25} trend is in excellent agreement with our size-mass joint distribution at the low-mass end. The $z \sim 11-12$ lensing observation of VENUS resolves an ensemble of $M_\star \sim 10^7$\msun galaxies with sizes ranging from $\sim 10-100$\,pc \citep{nakane26}, similar to several of our smaller, post-compaction galaxies.

Note that these observed sizes are generally based on 2D Sersic light profile modeling, i.e. not directly comparable to our 3D stellar half mass radii. Careful forward modeling via the mocking of stellar light and key observational effects will be crucial for an apples-to-apples comparison \citep{rodriguezgomez19}. Neglecting such effects prevents comparisons beyond the factor of two level \citep{genel18,parsotan21}, where the wavelength-dependence of sizes also becomes non-negligible for JWST \citep{popping22,constantin23}.

\begin{figure*}
\centering
\includegraphics[angle=0,width=0.99\textwidth]{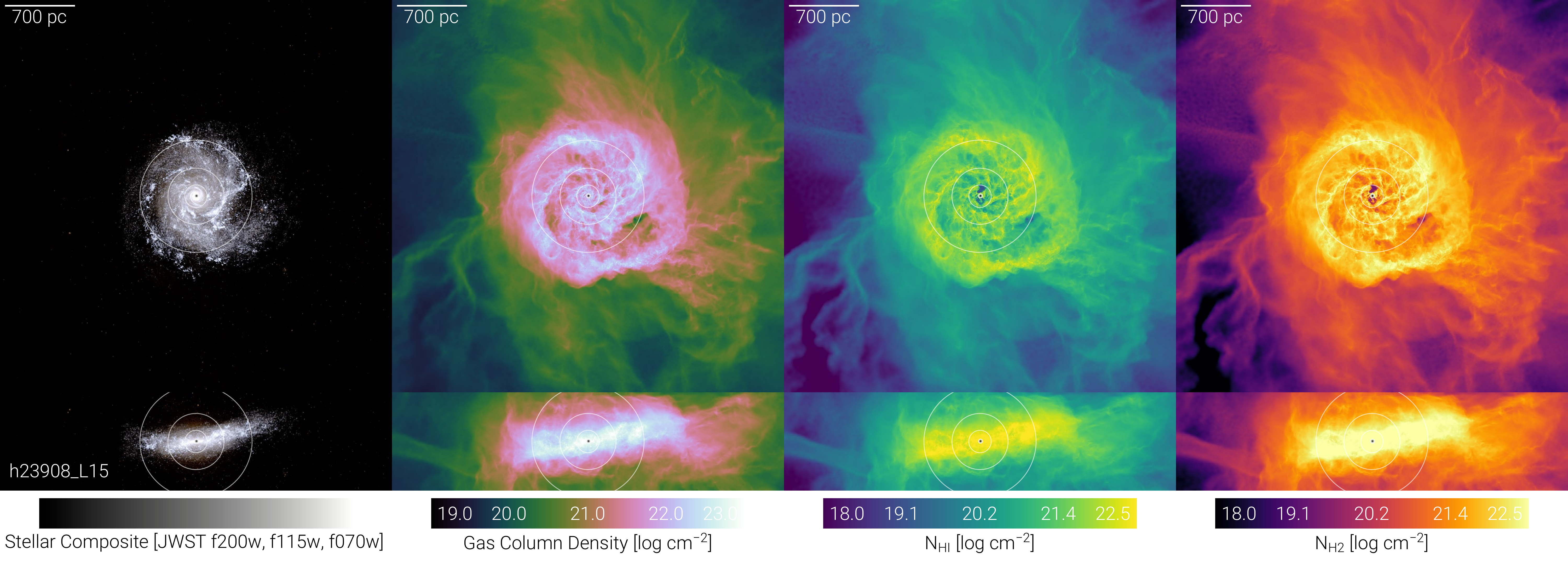}
\includegraphics[angle=0,width=0.99\textwidth]{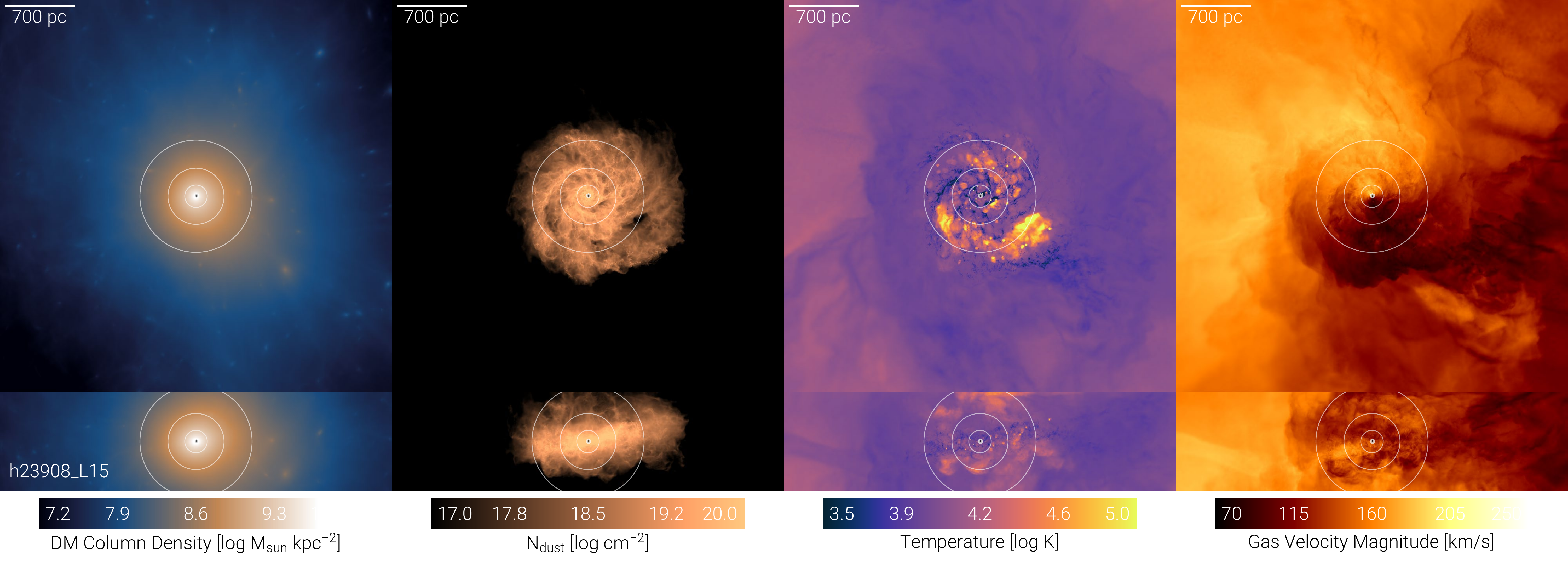}
\includegraphics[angle=0,width=0.99\textwidth]{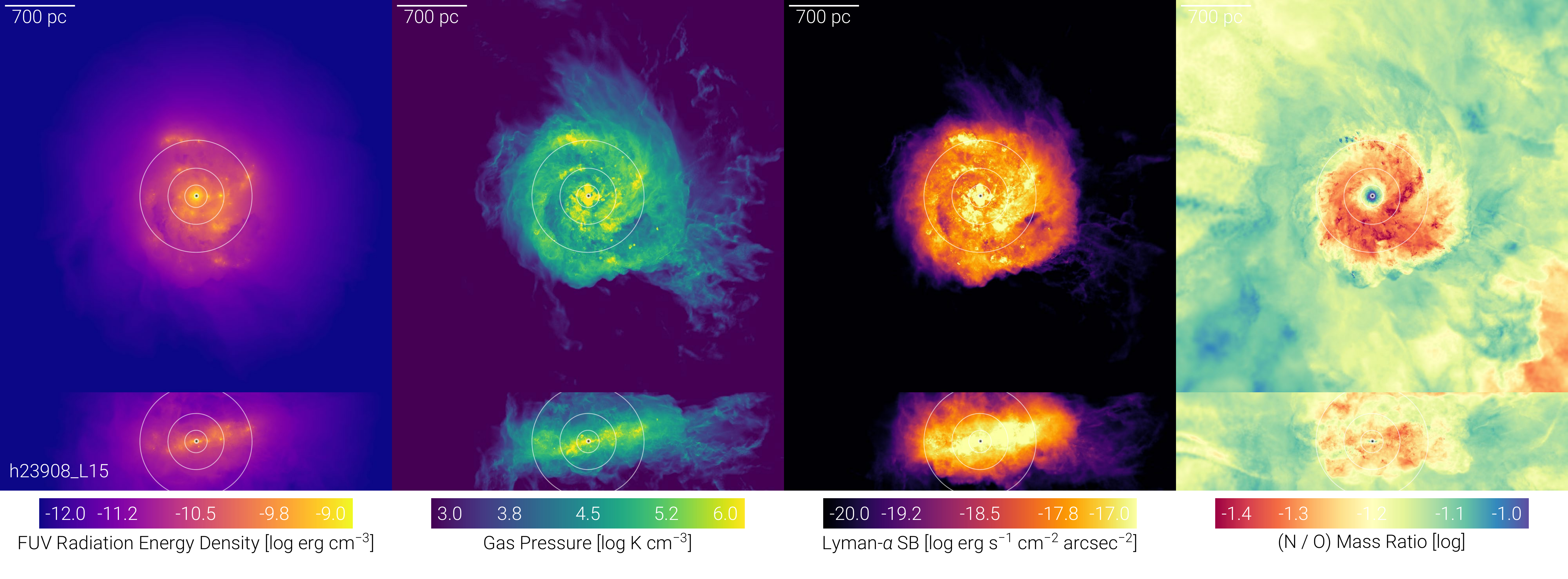}
\caption{ Visualization of a single VESTRAL galaxy (h23908 at $z=5.5$), emphasizing small-scale structure in the gas and stars and the breadth of available information. This system has a disk-like morphology, particularly in its stars, and so we orient the disk and show face-on (top) and edge-on views (bottom). We compare twelve quantities: a JWST stellar light mock, gas column density, HI column, molecular $\rm{H_2}$ column, dark matter density, dust column density, temperature, velocity, energy density in the FUV radiation band, gas pressure, Lyman-$\alpha$ surface brightness (intrinsic), and $\rm{(N/O)}$ mass ratio. The three circles show twice, five times, and ten times the stellar half mass radius. The panels are 2\,pkpc across.
 \label{fig_vis_single}}
\end{figure*}

The lower left panel of Figure \ref{fig_sizes} shows the redshift evolution of stellar size. As above, one thick solid line indicates the primary galaxy of each simulation, while fainter lines of the same color show additional galaxies in the same simulation. In their earliest stages, galaxies have $R_{\rm 1/2\star} \sim 1$\,pc. Stellar mass growth can cause this size to steadily increase to $\sim 100$\,pc, a value where a number of galaxies spend a significant period of their lifetimes. The lowest mass system (h844537) forms all its stars prior to quenching due to reionization, so that its size experiences only marginal growth and reaches only an ultra-compact $\sim 3$\,pc by $z=5.5$. Impressively, galaxies that are one hundred times more massive -- and correspondingly larger ($\sim 100$\,pc) for most of their lifetime -- can experience rapid compaction events that bring them down to the same size. The resulting stellar surface densities are extreme. This phenomenon is not ubiquitous, and some galaxies avoid this evolutionary stage, at least for $z > 5.5$.


Gas in the interstellar medium is significantly more extended than the stars in the galaxy. The lower right panel of Figure \ref{fig_sizes} shows H$\alpha$ half-light radii, a proxy for (observably) star-forming gas, as a function of stellar mass.\footnote{We compute the H$\alpha$ emission of gas cells using a tabulated CLOUDY-based approach \citep[following the methodology of][]{nelson21}. This will be sensitive to our treatment of ionizing radiative transfer.} Broadly, galaxies tend to have $r_{\rm 1/2,H\alpha} \sim 10 r_{\rm 1/2,\star}$, with typical values $\sim 1$\,kpc. A clear size-mass relation is less evident, and scatter at fixed stellar mass is significantly larger. There are few outliers to larger H$\alpha$ sizes: none of the galaxies we show here surpass 3\,kpc. On the other hand, there are significant excursions to smaller sizes, from tens to hundreds of pc, and the sparsity of the points (along temporal tracks) indicates the rapid and short-lived character of these compact gas phases.

We indicate the FWHM of the JWST PSF in the narrow-band filters used to trace H$\alpha$ at this redshift \citep[0.17 arcsec;][]{pirie25}. This is roughly three times larger than the PSF of the wider, rest-frame stellar continuum bands, suggesting that directly measuring the spatial sizes of compact gas phases is challenging. Available observations extend down to $M_\star > 10^8$\msun and suggest typical $\rm{H}\alpha$ sizes of $\sim 200-1000$\,pc \citep{matharu24,stephenson25}, values that are broadly consistent with our higher mass galaxies \citep[see also][]{miller25}.

\subsection{Structure of gas, stars, and dark matter}

The characterization of stellar morphology in terms of half-mass (or half-light) radii is the simplest summary statistic possible. There is substantial additional structure in the distribution and spatially resolved properties of the constituent stars, and gas. Figure \ref{fig_vis_single} visualizes a single galaxy at $z=5.5$ to emphasize the small-scale information available in the present simulations, and the complexity of the physical interactions at such scales. The stellar component of this galaxy is highly flattened and disk-like, so we perform a rotation based on the moment of inertia tensor, and show both face-on (top) and edge-on (bottom) views. We include twelve different views: a JWST stellar light mock image, gas column density, HI column, molecular $\rm{H_2}$ column, dark matter density, dust column density \citep[using the scaling of][as adopted in our model]{remy14}, gas temperature, velocity, radiation energy density in the FUV band, gas pressure, Lyman-$\alpha$ surface brightness \citep[neglecting resonant scattering;][\textcolor{blue}{Byrohl et al. in prep}]{byrohl26}, and $\rm{(N/O)}$ mass ratio.

Significant clumping, small-scale cloud, and filamentary like structure is visible in the gas. Dense, compact stellar clusters are also numerous, and a more detailed look at the formation and properties of star clusters in our simulations will be presented in future work (\textcolor{blue}{Nelson et al. in prep}). Cold dense gas phases, including molecular hydrogen, are particularly abundant. In the inner halo, regions of ionized gas correspond to high-temperature bubbles inflated by stellar feedback, wherein gas moves at high velocities. Dust traces metallicity (by construction), while individual metal species including $\rm{(N/O)}$ show significant variation across the galaxy, being high in the center and low in outflows. Observable gas emission is richly structured and spatially inhomogeneous on these scales, as is gas pressure and the interstellar radiation field in the FUV band. In contrast, the underlying dark matter halo is remarkably smooth.

In all panels, the black circle outlined in white indicates the current location of the massive black hole, seeded earlier in this galaxy. Due to the gravitational dynamics that are resolved, it is not necessarily located in the nuclear region of the galaxy, but instead orbits throughout the galactic region. As a result, it encounters diverse and highly variable gas environments over time, with significant implications for BH growth via gas accretion (as well as mergers with other massive black holes).

\subsection{Massive black holes}

\begin{figure}
\centering
\includegraphics[angle=0,width=0.48\textwidth]{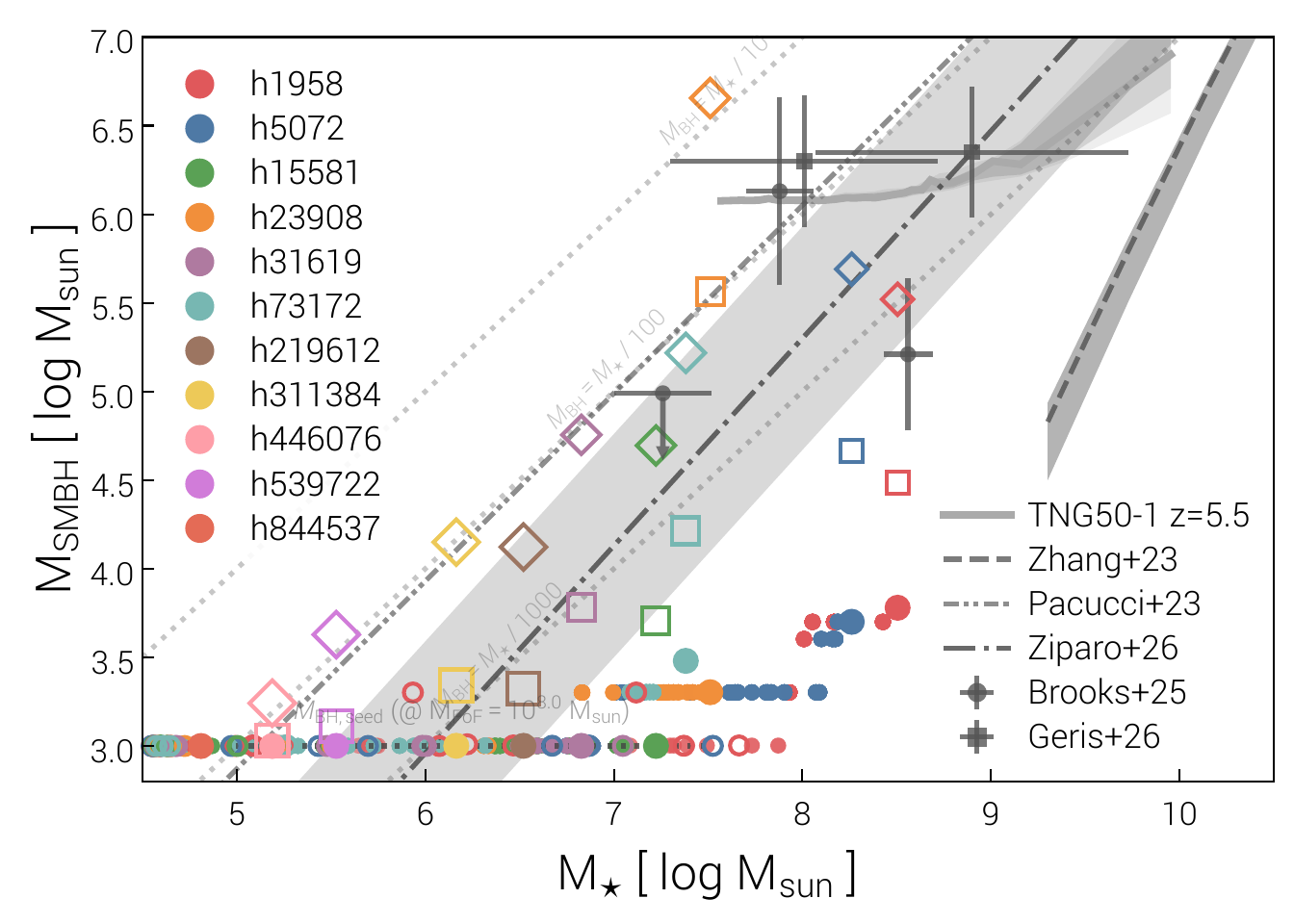}
\caption{ Massive black hole growth in VESTRAL, showing SMBH mass versus stellar mass. Colored symbols are as in previous figures, indicating the final $z=5.5$ galaxies (large colored circles) as well as their progenitors at earlier times (smaller circles). We also show SMBH mass growth assuming free-fall accretion models with $\epsilon_{\rm ff} = 0.01$ (open squares) and $\epsilon_{\rm ff} = 0.1$ (open diamonds; see text). For reference, the TNG50 median relation is indicated with thick gray line and shaded band, that in this mass regime is a largely flat plateau at the TNG SMBH seed mass. We compare to semi-empirical models and observational inferences based on JWST data \citep[see text;][]{zhang23,pacucci23,ziparo26,brooks26,geris26}. Overall, massive black holes have little to no growth by $z=5.5$ with our fiducial Bondi-Hoyle-Lyttleton model, but can undergo significant growth starting from the same seed masses under different gas accretion scenarios.
 \label{fig_bh}}
\end{figure}

We conclude with a first look at the (super)massive black holes in the simulations. Figure \ref{fig_bh} shows black hole mass versus galaxy stellar mass, with simulation results (colored markers) following previous figures: each main galaxy at the final redshift $z=5.5$ (large circles) accompanied by their evolutionary tracks (small circles). For reference we show TNG50 at $z=5.5$ (thick gray line and two percentile bands), which for low mass galaxies with $M_\star < 10^9$\msun is a flat relation at the TNG model seed mass, i.e. TNG does not model such small BHs. Observationally, we compare to the semi-empirical TRINITY model \protect\citep{zhang23}, observationally inferred scaling relations based on JWST data \protect\citep{pacucci23,ziparo26}, and low-mass stacking results likewise from JWST \protect\citep{brooks26,geris26}. In different ways, these all attempt to account for observational biases including selection effects that complicate the interpretation of BH-galaxy relations and the existence of overmassive BHs in the early Universe \citep{silverman25}.

Despite large variation and potential systematics, observations with JWST consistently suggest that massive black holes should begin to grow in appreciable numbers (and/or in the mean) above our $10^3$\msun seed mass for galaxies with $M_\star \gtrsim 10^{6-8}$\msun. However, the massive black holes in our simulations grow little via gas accretion. Most of the growth, in the rare cases that it does occur, is due to binary mergers between two black holes. This suggests that (i) our fiducial Bondi-Hoyle-Lyttleton gas accretion model prevents BH growth at these mass scales, (ii) our seed masses are too low, and/or (iii) we do not capture other growth channels such as stellar collisions in dense environments. Our relatively low seed mass certainly hinders growth due to its quadratic dependence. In addition, the key assumptions of Bondi -- of a homogeneous (zero angular momentum) medium subject to no forces other than the gravity of the BH itself -- are clearly invalid, particularly in the highly dynamic environment of rapidly accreting high-redshift galaxies \citep{hobbs12}. 

On the other hand, it may be that the local gas conditions near the BHs are simply not conducive to their growth (\textcolor{blue}{Kurinchi-Vendhan et al. in prep}). In particular, in our simulations we see that the ejective action of supernovae frequently depletes galaxies of gas. Idealized simulations of intermediate mass black holes have also shown the strong coupling between BH accretion and supernovae \citep{shi26}, including the ability of stellar feedback to strongly suppress or entirely terminate accretion on to BHs \citep{partmann25,petersson25}. In addition, thermal feedback from the BH itself suppresses gas accretion, by heating gas, increasing its sound speed, and pushing it outwards, lowering the local density around the BH. Our test simulations that omit BH feedback show higher BH accretion rates, indicating that this effect is non-negligible (not shown).

We also explore the impact of assuming different gas accretion models, efficiency parameters, SMBH seed masses, seeding redshifts, and so on (\textcolor{blue}{Jacob et al. in prep}). Figure \ref{fig_bh} includes such a model variation: the growth of these same massive black holes assuming free-fall gas accretion, where $\dot{M}_{\rm BH} = \epsilon_{\rm ff} M_{\rm gas}(<R) / t_{\rm ff}$ given the free-fall time $t_{\rm ff} = [\pi^2 R^3 / (8 G M_{\rm tot})]^{1/2}$ where $M_{\rm tot}$ is the total mass enclosed within $R$. To do so we follow the same BHs and integrate their evolution in post-processing, starting from the same $10^3$\msun seed masses, and adopting the same formation redshift, dynamical positions within the galaxy, and neighborhood sizes $R$ at all snapshots (\textcolor{blue}{Jacob et al. in prep}). The efficiency $\epsilon_{\rm ff}$ is a free-parameter of this model, and any value up to unity is theoretically reasonable. We show $\epsilon_{\rm ff} = 10$\% (open diamonds) and $\epsilon_{\rm ff} = 1$\% (open squares). In both cases, massive BHs can experience non-negligible growth, and BH masses increase with increasing galaxy mass, reaching up to $M_{\rm BH} \sim 10^6$\msun at $M_\star \sim 10^9$\msun, in the ballpark of observational inferences. 

We conclude that massive black holes cannot effectively grow from $10^3$\msun seeds under the assumption of Bondi-Hoyle-Lyttleton accretion in realistic, high-redshift galaxy environments where the effects of both stellar and AGN feedback are self-consistently included (\textcolor{blue}{Kurinchi-Vendhan et al. in prep}). However, early BH growth via gas accretion can be efficient under different assumptions, particularly those that -- unlike Bondi -- may be more applicable in the rapidly evolving environments of high-redshift galaxies. Future work will more thoroughly explore massive black hole growth and dynamics in these simulations. 


\section{Summary and Conclusions} \label{sec_conclusions}

In this paper we introduce the new VESTRAL suite of cosmological hydrodynamical simulations that aims to advance our understanding of the formation and evolution of high-redshift galaxies down to $z=5.5$, capturing the first billion years of cosmic time and extending to the end of the epoch of reionization.

Our simulations employ a new galaxy formation model that directly resolves the full phase structure of the interstellar medium. They incorporate non-equilibrium cooling and chemistry including molecular $\rm H_2$, star formation with discrete IMF sampling, and star-by-star stellar evolution models for mass and metal return, tracking 27 individual species, as well as radiation and feedback energetics. Nearly every individual supernova explosion, individual HII region, and each massive star is explicitly resolved. We also model the formation, growth, dynamics, and feedback from massive black holes. We achieve $\sim 3$\msun baryon mass resolution, resulting in sub-parsec spatial resolution.

Focusing on a broad overview of the properties and evolution of the simulated galaxies, our main results are:

\begin{itemize}
    \item The stellar and gaseous morphologies of high-redshift galaxies are diverse. Our sample of $\sim 35$ galaxies spans $10^5 < M_\star / \rm{M}_\odot < 10^9$, corresponding to $10^8 < M_{\rm halo} / \rm{M}_\odot < 10^{10}$, and includes a heterogeneous mixture, from compact spheroids, to irregular associations of star clusters, to extended and disk-like systems. Stellar components in particular are often (although not always) characterized by large numbers of star clusters.
    \item Star formation histories feature quasi-periodic outbursts and oscillatory behavior. While 100\,Myr time-scale SFHs follow a tight relation with stellar mass, 10\,Myr averaged SFHs have much more scatter. The ratio of these, as a measure of star formation variability, ranges across $\pm$\,1 dex, indicating short time-scale stochasticity and highly bursty SFHs.
    \item Stellar mass growth is prodigious. Star formation efficiencies $\epsilon_\star = M_\star / f_{\rm b} M_{\rm halo}$ range from $10^{-3}$ at low mass to $0.1$ for our more massive galaxies. The build-up of stellar mass can occur either slowly and continuously, or in extremely rapid bursts. The resulting stellar to halo mass ratio (SHMR) is intermediate between various current semi-empirical models and cosmological simulations.
    \item Star formation typically occurs in high-density gas at these epochs, $\sim 10^2 - 10^6 \,\rm{cm}^{-3}$. In the dense ISM, a large fraction of gas is ionized and near $\sim 10,000$\,K. Simultaneously, substantial cooling down to $\sim 20$\,K traces rapid halo-scale accretion, while supernovae drive galactic-scale outflows that heat gas to $\sim 10^5 - 10^7$\,K at high velocity. The gaseous halos of these high-redshift galaxies are a highly dynamic mixture of in- and outflows across multiple scales.
    \item Low-mass galaxies easily enrich to levels of $\sim 0.01 \,\rm{Z}_\odot$, while more massive galaxies reach $\sim \,\rm{Z}_\odot$ by the end of reionization. The gas-phase mass-metallicity relation (MZR) is reasonable with respect to recent JWST observations at the high-mass end. However, future observations that push towards $M_\star \lesssim 10^8$\msun will be particularly critical. Stellar metallicities cover a similar range, and often (although not always) evidence a significant rise at some particular time during the EoR, reflecting rapid periods of self-enrichment.
    \item Galaxies are small. Typically stellar sizes are $\sim 100$\,pc (half-mass radii), while $\rm{H\alpha}$-traced gas sizes are about ten times larger. These are broadly consistent with (extrapolated) JWST measurements. Although the size-mass relation is generally well-established throughout the EoR, we also find that galaxy sizes can fluctuate significantly, and on short time-scales. As galaxies exceed $M_\star \gtrsim 10^7$\msun, they frequently (although not always) undergo significant compaction events, that can rapidly decrease stellar sizes by factors of a few, to ten, becoming extremely compact and high-density, $\sim 10$s of pc in size. These episodes correspond to strong bursts of star-formation, stellar mass growth, and consequently, galactic and halo-scale outflows that can -- at least temporarily -- quench star formation and largely evacuate halos of their gas.
    \item All the galaxies in our current sample form a massive black hole by $z=5.5$. Most massive galaxies host more than one massive BH as a result of hierarchical structure formation, and BH-BH mergers occasionally occur. However, a combination of stellar feedback, energy release from the BHs themselves, and non-favorable local gas conditions prevent significant gas accretion by the end of the EoR. 
\end{itemize}

VESTRAL allows us to study a wide variety of science. This includes the high-redshift baryon cycle and feedback-driven outflows (\textcolor{blue}{Smith et al. in prep}), the emergence of early disky, rotationally supported galaxies (\textcolor{blue}{Anirudh. et al. in prep}), the impact of individually resolved supernovae explosions on the interstellar medium (\textcolor{blue}{Saha et al. in prep}), large-scale metal enrichment of the nearby intergalactic medium (\textcolor{blue}{Kapahtia et al. in prep}), the difficulty of growing supermassive black holes via gas accretion (\textcolor{blue}{Kurinchi-Vendhan et al. in prep}), the formation of ultra-compact nuclear star clusters (\textcolor{blue}{Pillepich et al. in prep}), the clustered nature of high-redshift star formation and the origin of star clusters (\textcolor{blue}{Nelson et al. in prep}), the role of mergers in star formation activity (\textcolor{blue}{Rohr et al. in prep}), the first generation of stars (\textcolor{blue}{Kordt et al. in prep}), the production and escape of Lyman-alpha and Lyman continuum radiation (\textcolor{blue}{Byrohl et al. in prep}), the growth and spin evolution of supermassive black holes via super-Eddington accretion episodes (\textcolor{blue}{Jacob et al. in prep}), the small-scale phase structure of dark matter (\textcolor{blue}{Arjona Galvez et al. in prep}), and the origin of high [N/O] galaxies and other unique metal abundance ratios (\textcolor{blue}{Wang et al. in prep}).

In the future we can enrich the scope of the VESTRAL simulation suite by including more massive galaxies, and their more massive black holes. This will increase the overlap with currently available high-redshift galaxy observations, particularly from JWST and ALMA. We can also extend our time horizon by including simulations down to lower redshift, from cosmic noon to $z=0$. In both cases, single-star galaxy formation simulations will open up novel discovery space.

The current VESTRAL simulations also provide a foundation upon which we can advance the sophistication of our physical modeling. Future work can consider the impact of magnetic fields, on-the-fly radiative transfer, cosmic rays, dust, and more sophisticated chemistry. On larger scales, an explicit treatment of Pop III stars, including their distinct mass function and feedback effects remains for the next generation. Likewise, our current model for massive black holes can be improved, particularly in their seeding and growth. This will allow us to better understand the physics of the first stars and AGN within primordial galaxies.


\section*{Data Availability}

Data related to this publication is available on request from the corresponding author. The simulations themselves will be publicly released in the future, with data and access structures similar to the IllustrisTNG release \citep{nelson19a}.

\section*{Acknowledgments}

DN acknowledges funding from the Deutsche Forschungsgemeinschaft (DFG) through an Emmy Noether Research Group (grant number NE 2441/1-1). This work is co-funded by the European Union (ERC, COSMIC-KEY, 101087822, PI: Pillepich). This work is supported by the Deutsche Forschungsgemeinschaft (DFG, German Research Foundation) under Germany's Excellence Strategy EXC 2181/1 - 390900948 (the Heidelberg STRUCTURES Excellence Cluster). The simulations have been partly run on compute time awarded under the CosmoGASSISM project on the HoreKa and HoreKa 2 supercomputers at the National High-Performance Computing Center NHR@KIT, funded by the Ministry of Science, Research and the Arts Baden-Württemberg, by the Federal Ministry of Education and Research, and the state governments participating in the National High-Performance Computing (NHR) joint funding program (Project ID p0024779, PIs: Nelson/Smith). The authors acknowledge support by the High Performance and Cloud Computing Group at the Zentrum für Datenverarbeitung of the University of Tübingen, the state of Baden-Württemberg through bwHPC and the German Research Foundation (DFG) for funding under Project number 455787709 (bwForCluster BinAC 2). We also acknowledge computing resources provided through bwHPC under grant INST 35/1597-1 FUGG, and access to the data storage infrastructure SDS@hd funded through grants INST 35/1803-1 FUGG and INST 35/1804-1 LAGG. Additional simulations and analysis have used the Vera cluster of the Max Planck Institute for Astronomy (MPIA), as well as the Raven and Viper clusters, all operated by the Max Planck Computational Data Facility (MPCDF).

\bibliographystyle{aa}
\bibliography{refs}

\clearpage
\begin{appendix}

\section{Computational Details} \label{sec:appendix}

\begin{figure*}
\centering
\includegraphics[angle=0,width=0.49\textwidth]{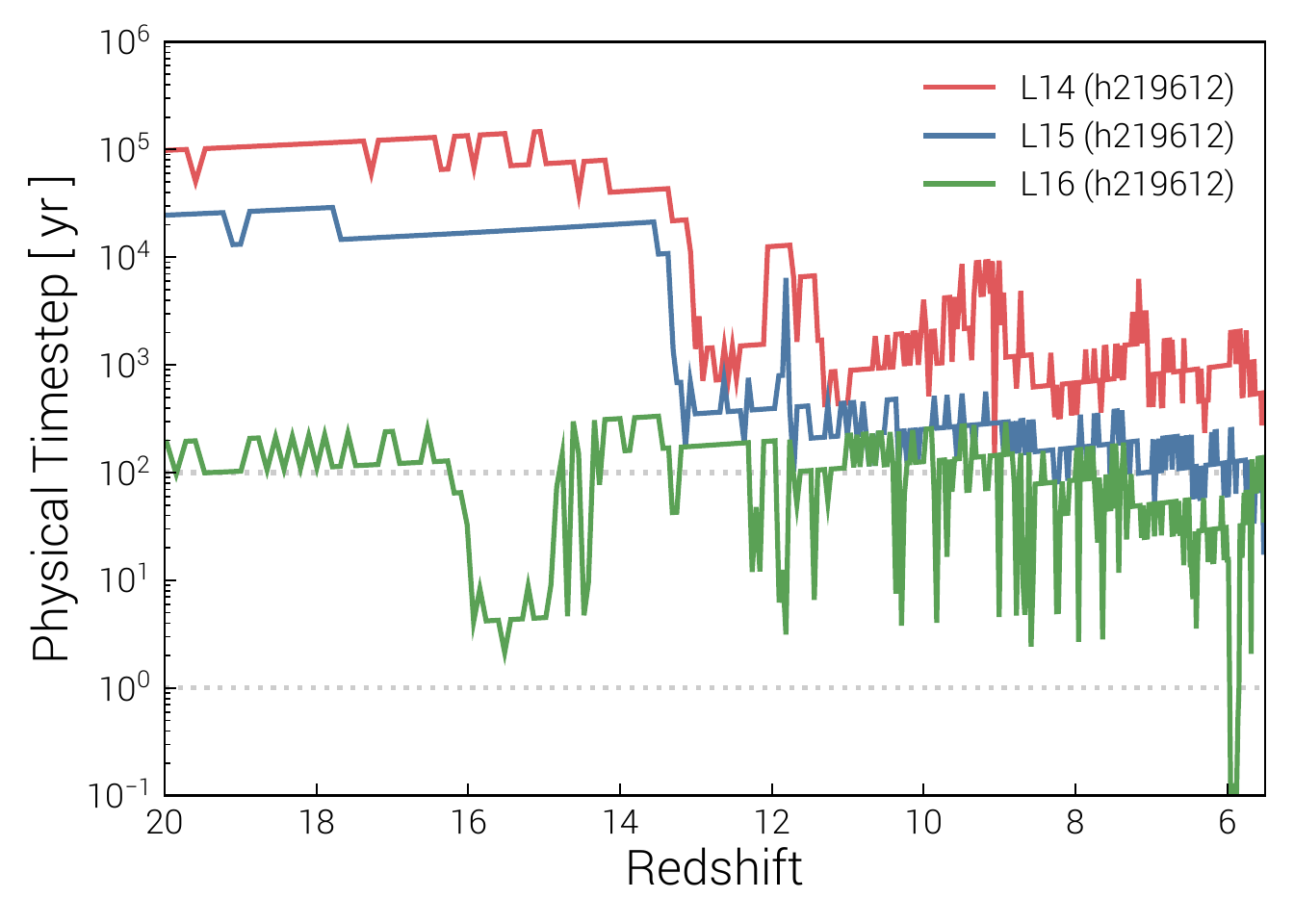}
\includegraphics[angle=0,width=0.49\textwidth]{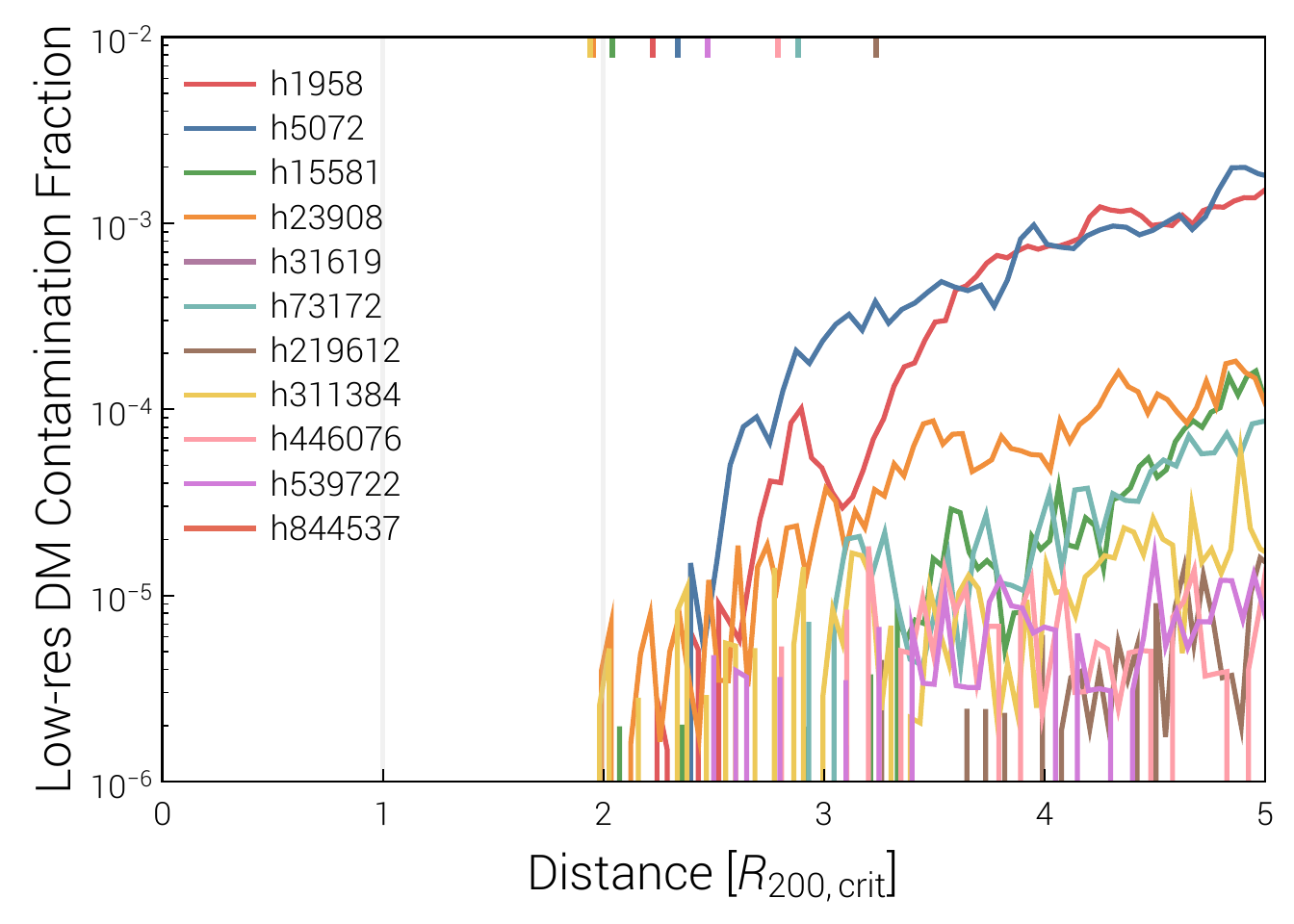}
\includegraphics[angle=0,width=0.49\textwidth]{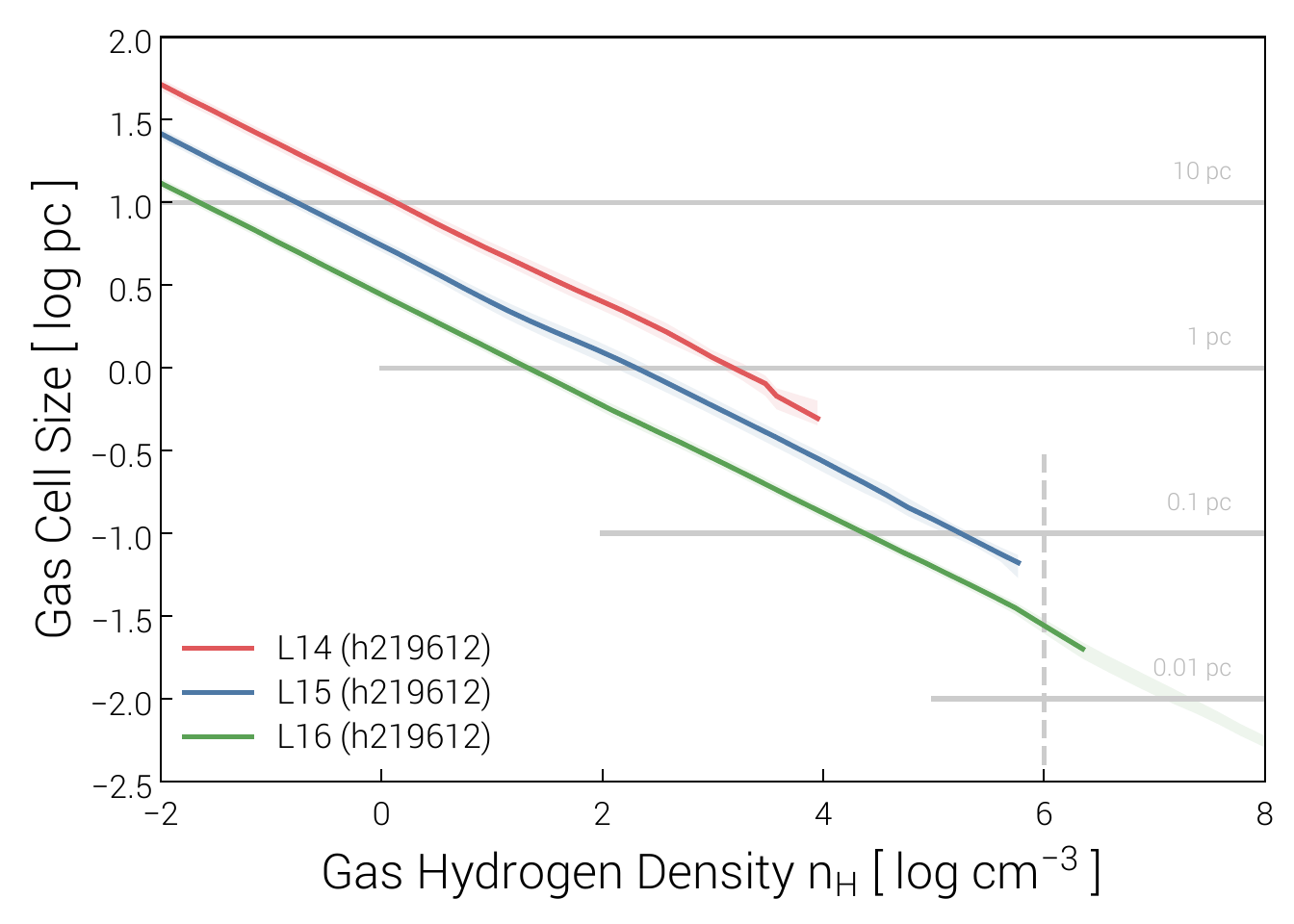}
\includegraphics[angle=0,width=0.49\textwidth]{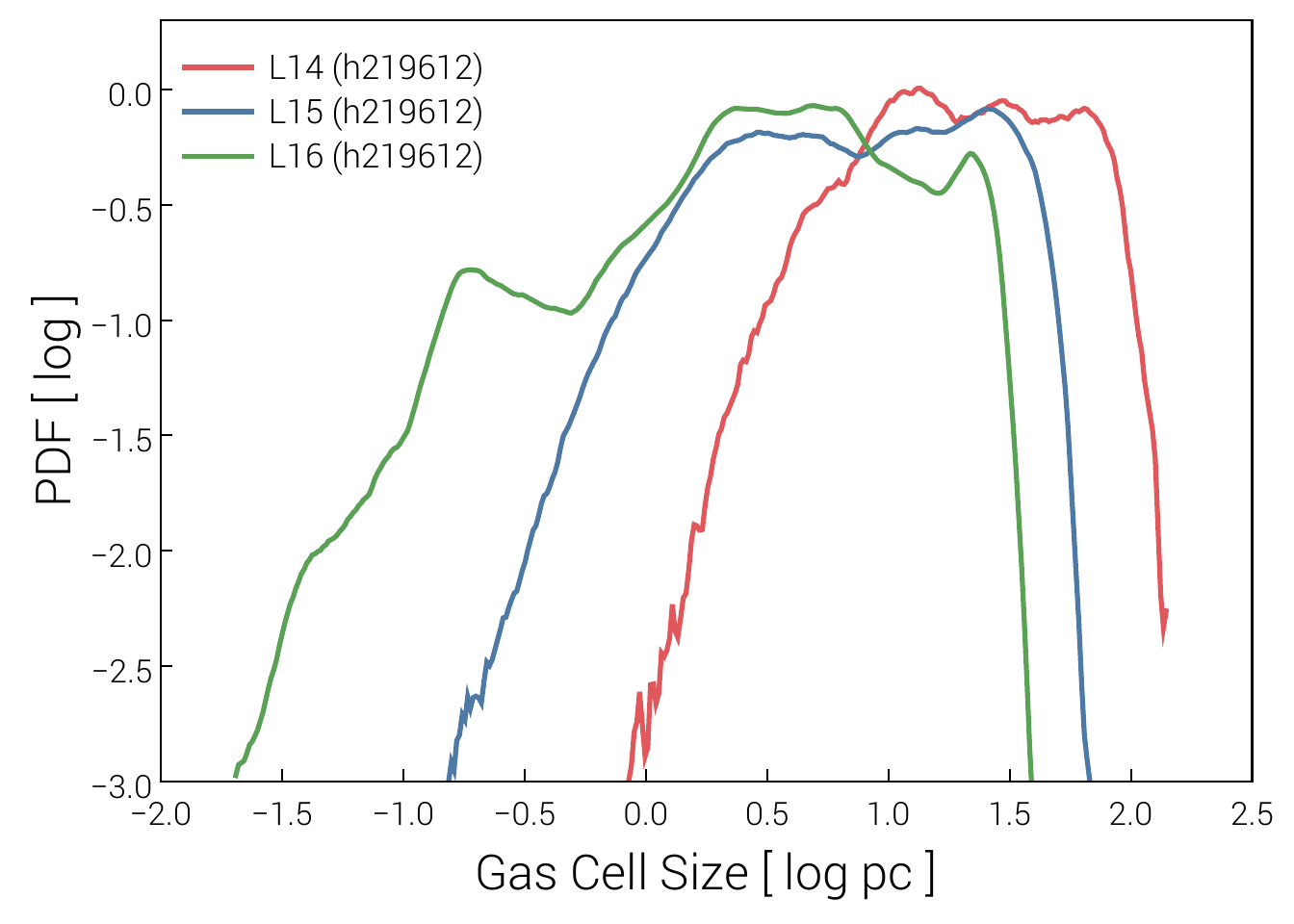}
\includegraphics[angle=0,width=0.49\textwidth]{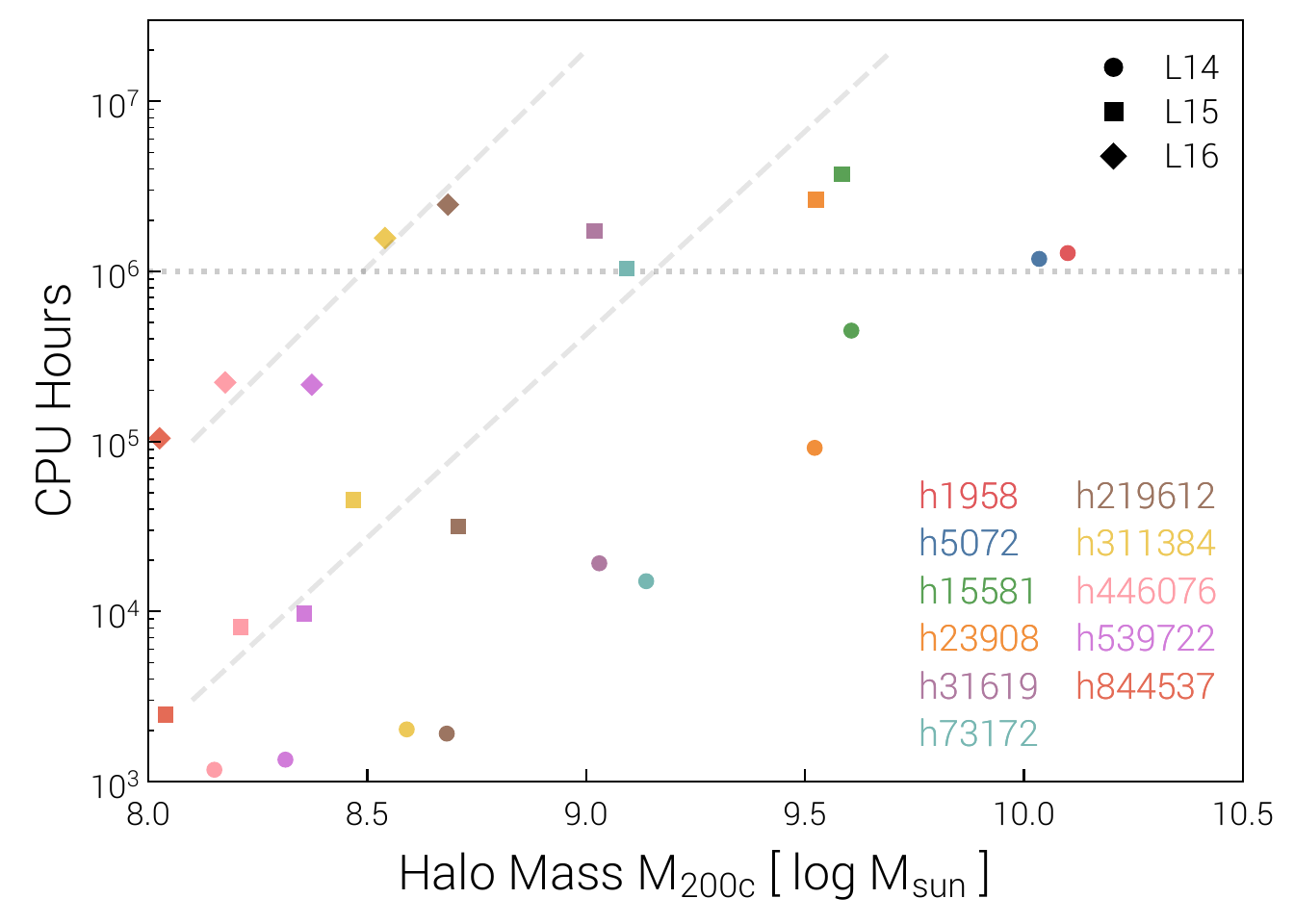}
\includegraphics[angle=0,width=0.49\textwidth]{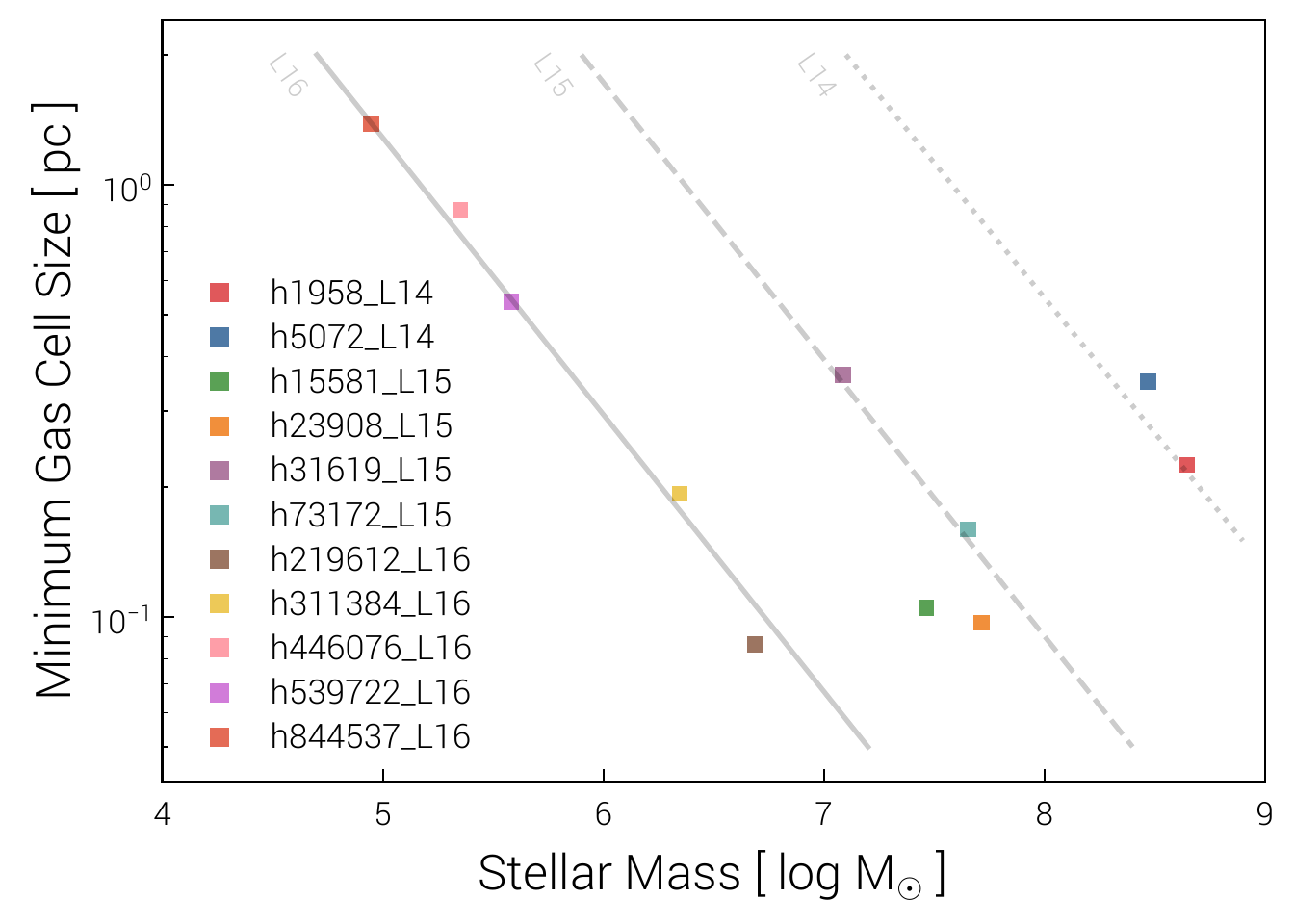}
\caption{ Numerical details, resolution, and performance in VESTRAL. \textbf{Top left:} The duration of the timesteps taken during the evolution of the simulation, from $z=20$ to $z=5.5$, in years. We show one representative halo (h219612) at its three levels of increasing numerical resolution: L14 (red), L15 (blue), and L16 (green). For reference, values of one and one hundred years are marked with horizontal dotted lines. \textbf{Top right:} Radial profiles of (dark matter) particle contamination, showing the relative fraction of low-resolution (LR) to high-resolution (HR) particles as a function of distance from the primary zoom target galaxy. Small vertical ticks at the top of the panel indicate the distance to the closest LR particle. \textbf{Center left:} Spatial resolution in the gas as a function of gas density. The quasi-Lagrangian nature of AREPO means that denser gas is resolved at correspondingly higher numerical resolution. \textbf{Center right:} distributions of gas spatial resolution. \textbf{Lower left:} CPU hours required for each simulation run. Different halos are given different colors, while the resolution levels are indicated with circles (L14), squares (L15), and diamonds (L16). \textbf{Lower right:} Spatial resolution metric, here taken as the time-averaged mean of the smallest gas cell size in the simulation. Trend lines for L16, L14, and L14 are indicated.
 \label{fig_app_comp}}
\end{figure*}

Figure \ref{fig_app_comp} provides several assessments of numerical resolution and performance for the simulation suite. First, we consider the temporal resolution, in terms of the duration of numerical timesteps in physical years. The upper left panel shows the evolution of the (smallest) simulation timestep with resolution, and contrasts three levels of increasing numerical resolution: L14 (red), L15 (blue), and L16 (green). Over the bulk of the time when our early galaxies assemble, $z \lesssim 15$, the high resolution L16 runs typically evolve these systems with typical (mean) timesteps of a few $\sim 100$s of years, decreasing to $\sim 10$s of years during highly dynamic moments. During intense starbursts, when gas densities reach high values of $\sim 10^{6}$\,cm$^{-3}$, simulation timesteps fall to values as small as $0.07$ years (one month). The hierarchical individual timestepping method of ARPEO is crucial in our ability to evolve these short time-scale components across cosmological timescales. The temporal dynamic range of these simulations, i.e. the ratio between the shortest and longest timesteps at any given moment in time, is of order $\sim 10^6$, while the ratio of the simulation time-scale of 1\,Gyr to the shortest timesteps is $\sim 10^{10}$.

The upper right panel shows `contamination' i.e. the presence of low-resolution background (dark matter) particles close to the Lagrangian zoom regions of interest. Radial profiles give the fractional number of low-resolution (LR) to high-resolution (HR) particles as a function of distance from the primary zoom target galaxy, at the final snapshot $(z=5.5)$. In all cases, regions out to $2 R_{\rm 200c}$ of the halo are uncontaminated. This is sufficient for studying our target galaxies and their extended halos. We also note that the more massive simulations, in particular, contain numerous additional halos in addition to the primary target that are also uncontaminated. These galaxies (always displayed as open colored circles in the main text) provide additional statistics, albeit in highly biased environments near more massive halos.

The center left panel shows spatial resolution in the gas, as a function of gas density. The quasi-Lagrangian nature of AREPO means that denser gas is resolved at correspondingly higher numerical resolution. Our (de)refinement criterion keeps all gas cell masses within a factor of $\pm 2$ of the target (mean) mass, leading to much smaller volumes i.e. sizes at high density. Where star formation sets in $(n_{\rm H} \gtrsim 100\,\rm{cm}^{-3})$, the mean gas cell size (spherical volume equivalent) is $\simeq 1\,\rm{pc}$ at L16 in this galaxy. Star formation continues up to $(n_{\rm H} \sim 10^6\,\rm{cm}^{-3})$, where gas cell sizes decrease to $\sim 0.05\,\rm{pc}$. This extreme resolution at high densities reflects our ability to follow cooling and collapse to small scales, resolving the sites of star formation. The three lines indicate L14, L15, and L16 as before, and each shifts in normalization by a factor of two, reflecting their factor of eight spacing in mass resolution. In addition, and perhaps more importantly, we see that higher resolution runs resolve regions of higher density, allowing the resolution scaling to continue further rightwards. These three lines all show h219612 at the single snapshot between $5.5 < z < 6$ where the highest gas density in the central galaxy is present. We see that L16 resolves gas densities of $n_{\rm H} \gtrsim 10^{6}\,\rm{cm}^{-3}$, when required by the underlying gas dynamics. This upper limit is set by our density threshold of $n_{\rm H} = 10^{6}\,\rm{cm}^{-3}$ for prompt star formation (vertical dashed line; see methods), as we do not include relevant chemistry and cooling physics at such high densities. 

The center right panel shows the distributions of gas spatial resolution, within the FoF halo of the primary target galaxy, at the same times. The mean sizes shift by a factor of two with each resolution level. In all cases, the tails (left) towards small $\sim 0.01 - 1\,\rm{pc}$ gas cells reflect the dense star-forming ISM, while the tails (right) towards larger $\sim 10-100\,\rm{pc}$ cells reflect the extended gaseous halo, outflows, and so on. The L16 line in particular shows how moments of high compression and rapid collapse lead to resolving gaseous structures on $\lesssim 0.1$\,pc scales. Note that in both central panels we show a low halo mass case, while higher mass galaxies tend to reach higher densities and thus have correspondingly better spatial resolution.

The lower left panel assesses the computational cost of our simulations. VESTRAL is run with AREPO in a pure CPU, pure MPI configuration. We therefore show the total number of CPU core hours required to reach $z = 5.5$, and only for those simulations that are complete. Circles, squares, and diamonds show L14, L15, and L16 runs, respectively. The horizontal dotted line marks one million CPU hours. The two diagonal dashed lines indicate approximate relations for the L16 and L15 runs. There are strong trends with both resolution level and halo mass. Perfect scaling would give a factor of 16 increase in cost per resolution level, as well as a linear cost with halo mass (i.e. total Lagrangian volume). This makes the high resolution runs of the massive halos demanding. At L16, the lower mass halos take $\sim 100\rm{k} - 1\rm{M}$ CPU hours each, while the more massive halos require $\sim 10 - 20\rm{M}$ CPU hours each.

Finally, the lower right panel shows the spatial resolution of the gas as a function of halo i.e. galaxy mass. In particular, we measure the smallest gas cell size in each run, showing the time-averaged mean `smallest grid cell size' i.e. spatial resolution achieved. This is comparable to the grid size of the highest refinement level in AMR simulations. We plot these values as a function of final $(z=5.5)$ galaxy stellar mass. At our fiducial L16 resolution, the time-averaged minimum gas cell size is $\sim 0.1 - 2$\,physical pc, reaching smaller values for more massive galaxies. The minimum at any moment in time typically occurs during periods of intense compression preceding starbursts, and this is largely independent of galaxy mass. Note that these values always occur in the dense interstellar medium in the central regions of galaxies, and our refinement methodology means that the spatial resolution is substantially lower in all regions of lower density.

\begin{figure*}
\centering
\includegraphics[angle=0,width=0.49\textwidth]{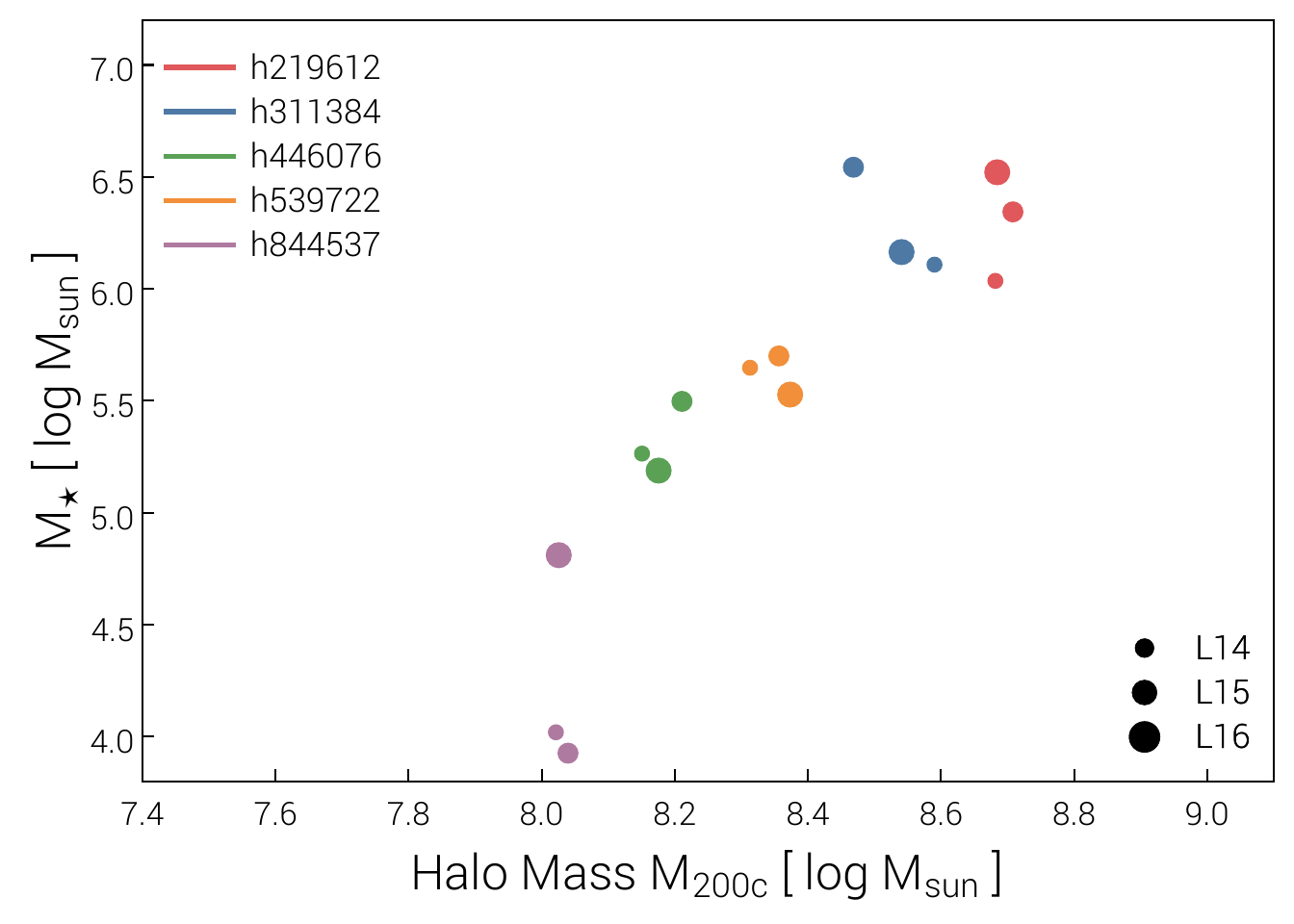}
\includegraphics[angle=0,width=0.49\textwidth]{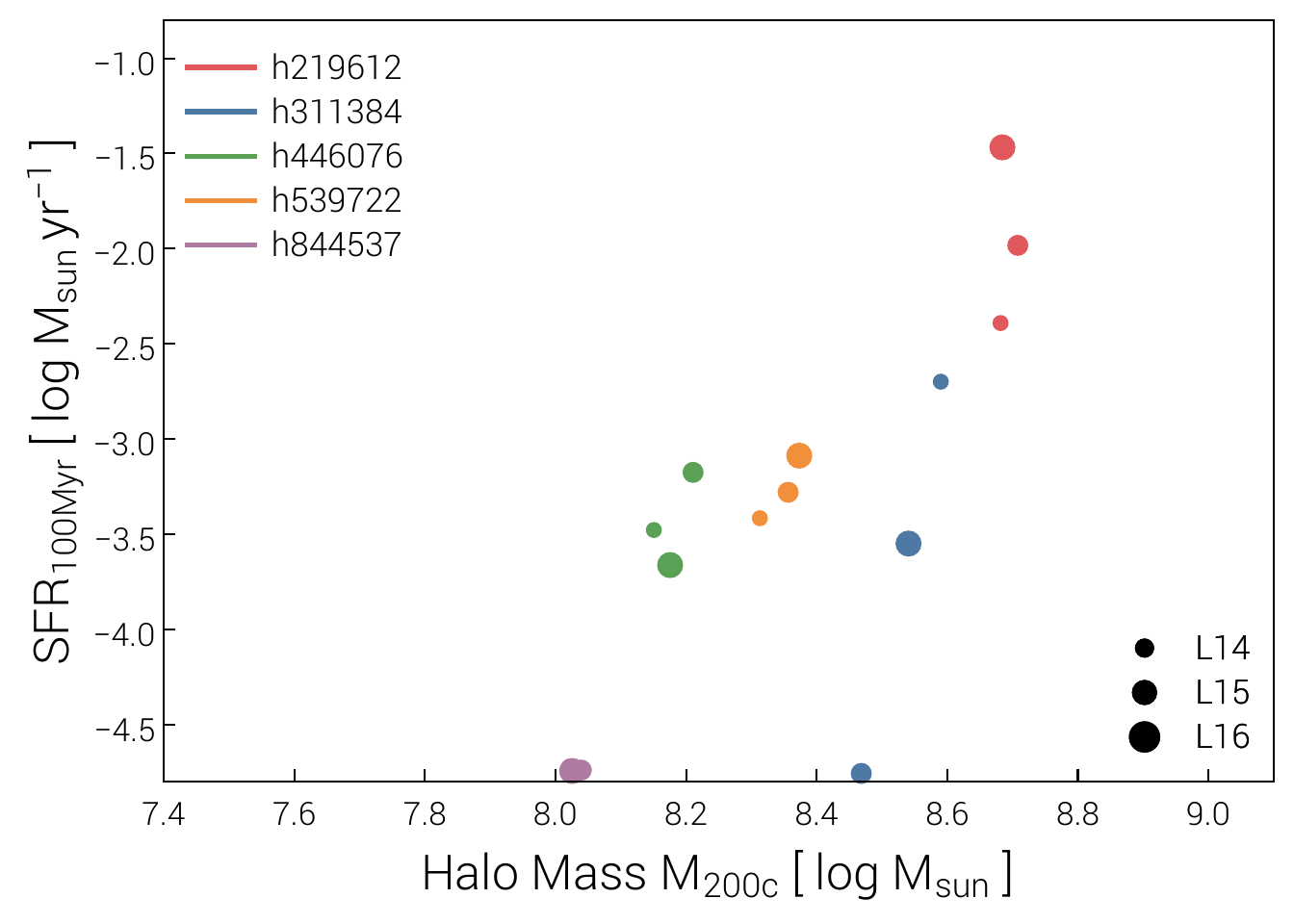}
\includegraphics[angle=0,width=0.49\textwidth]{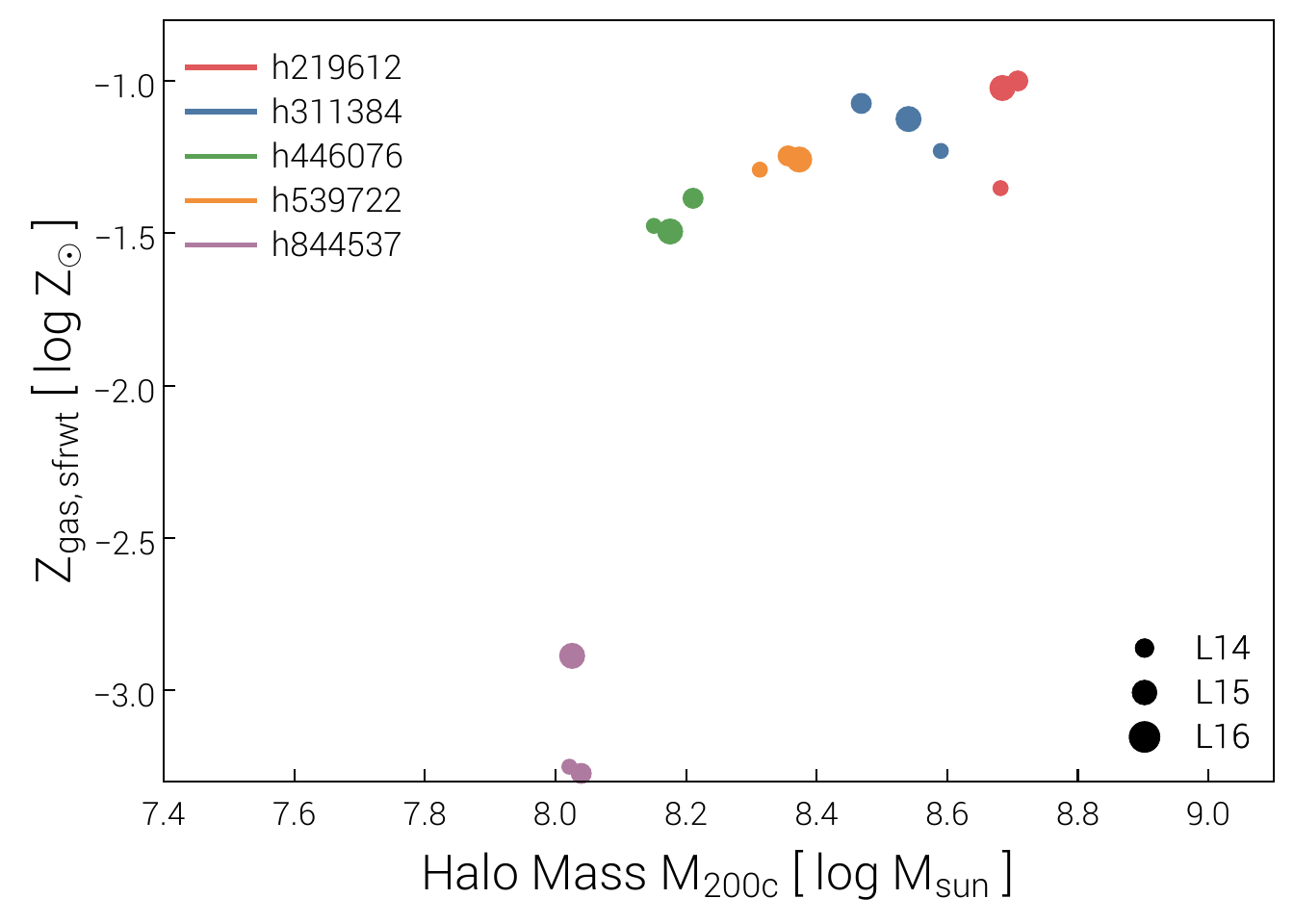}
\includegraphics[angle=0,width=0.49\textwidth]{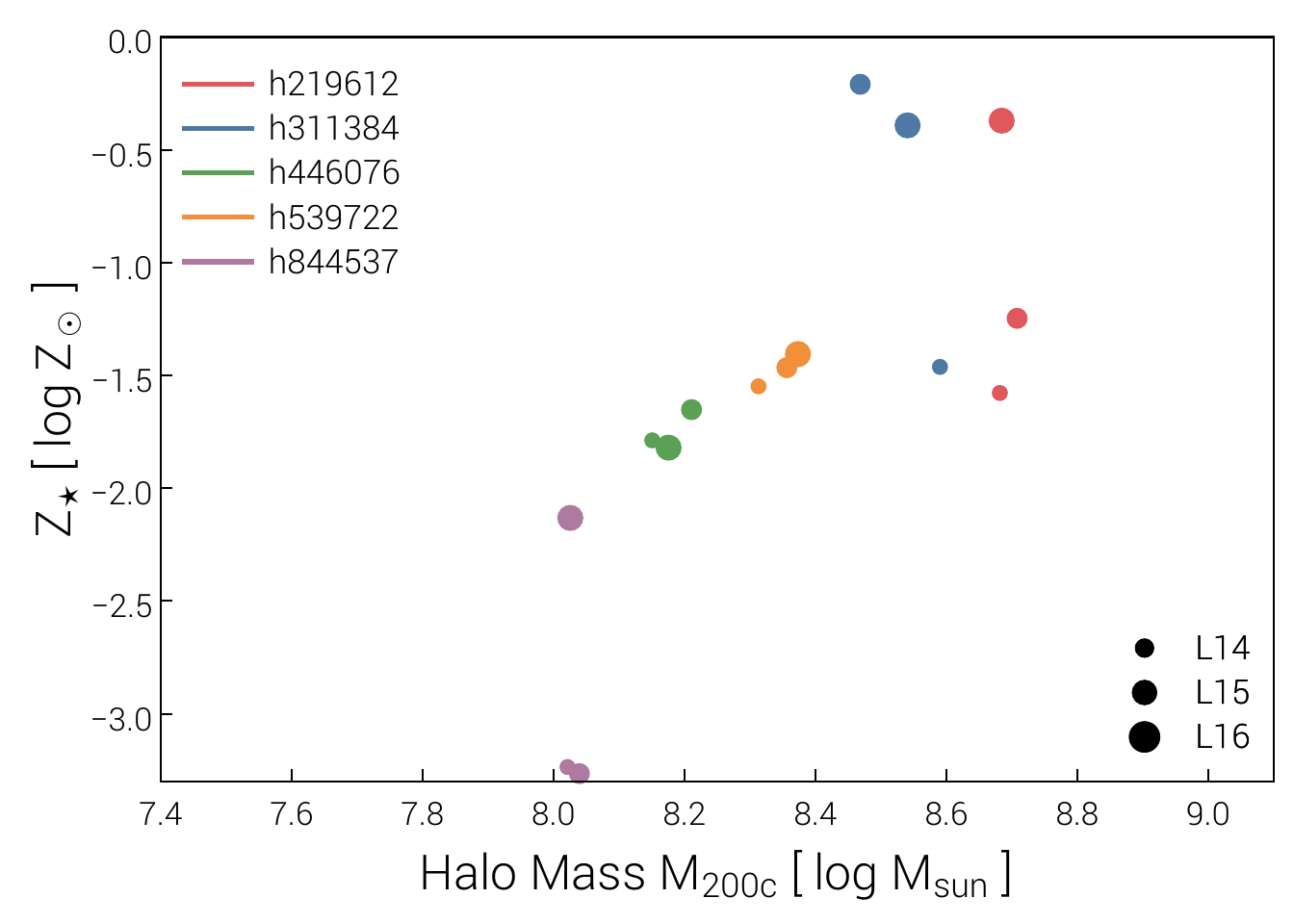}
\includegraphics[angle=0,width=0.49\textwidth]{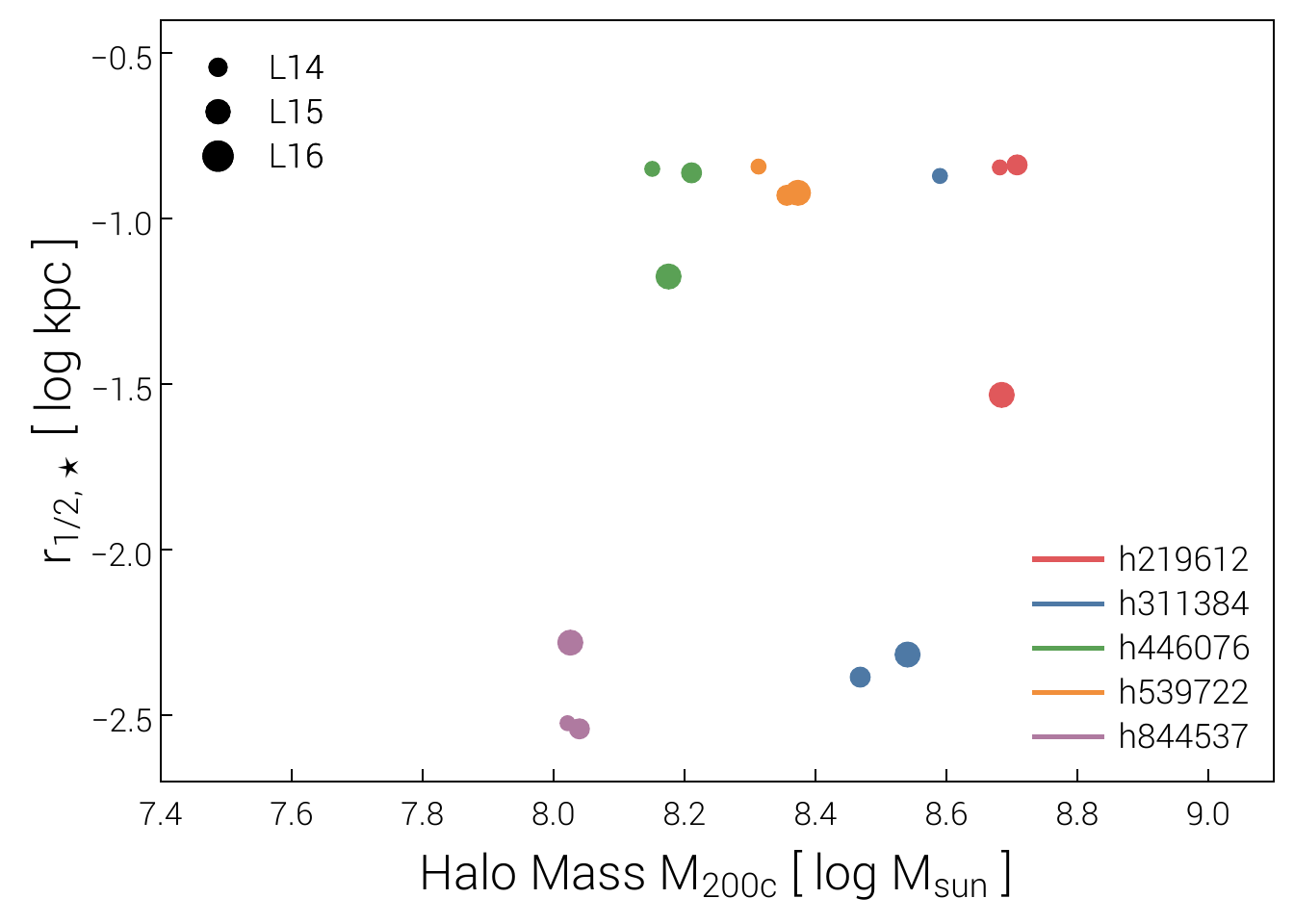}
\includegraphics[angle=0,width=0.49\textwidth]{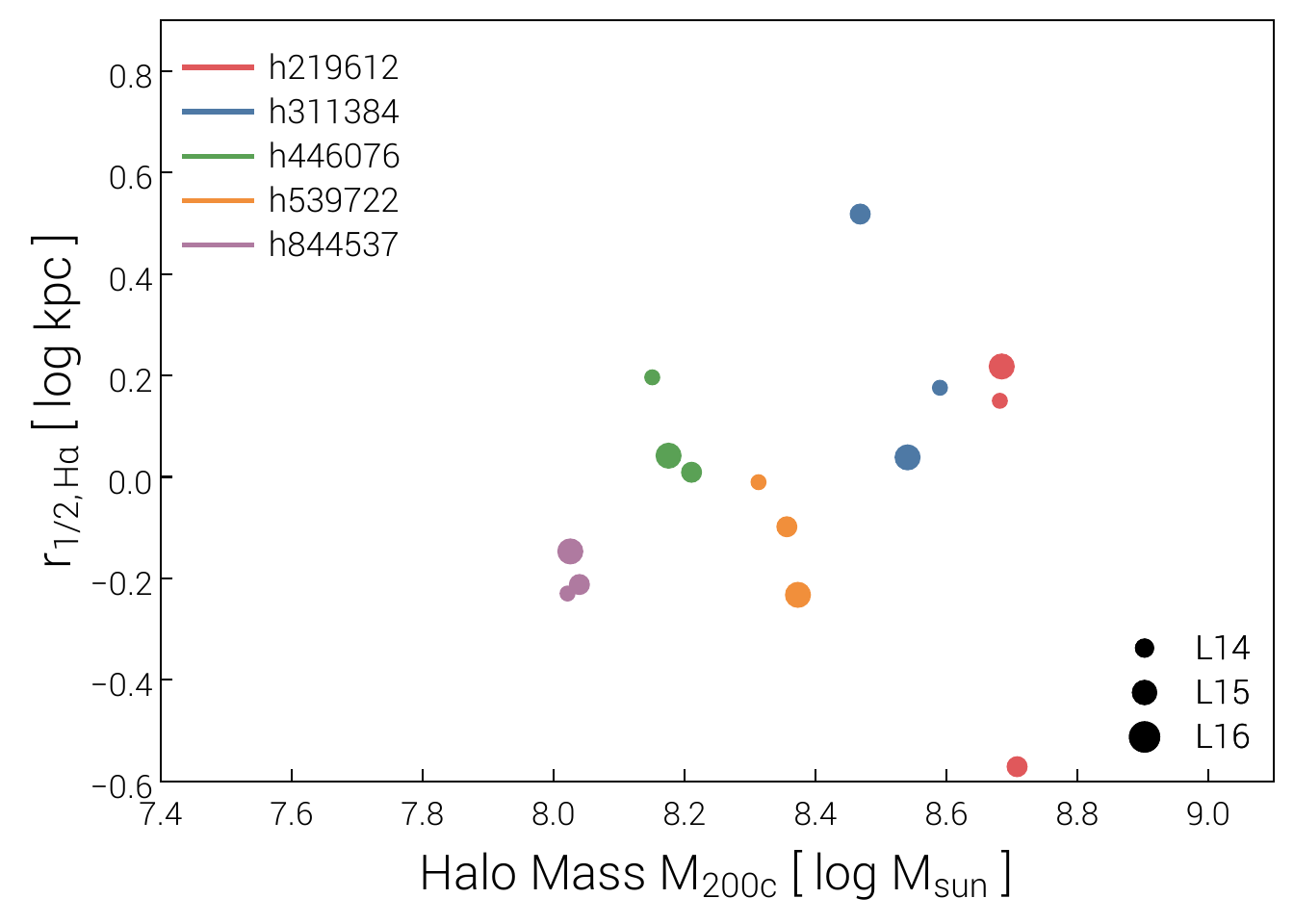}
\caption{ Numerical resolution convergence in VESTRAL. Our suite is designed to quantitatively assess the level of resolution convergence, by comparing L14, L15, and L16 resolution runs for each galaxy in the VESTRAL sample. These correspond to baryon mass resolutions of $190$\msun, $24$\msun, and $3$\msun, respectively. Here we assess the level of (dis)agreement between final $(z=5.5)$ galaxy properties at these three resolutions, plotting various quantities always as a function of total halo mass. From top to bottom, left to right, these are: stellar mass, 100\,Myr star formation rate, gas metallicity, stellar metallicity, stellar size, and $\rm{H}\alpha$-traced gas size. In each panel, the three resolution levels are indicated by progressively larger markers. We identify broadly similar behavior regardless of the specific physical property. Namely, that there are no monotonic trends as a function of resolution, i.e. integral properties of galaxies are well converged at both L15 and L16 resolution levels.
 \label{fig_res_convergence}}
\end{figure*}

Figure \ref{fig_res_convergence} provides an assessment of the numerical resolution convergence of our simulation results. In particular, we show six different physical quantities of the final $z=5.5$ galaxies, where every system has been simulated at our three levels of increasing resolution. These are L14, L15, and L16, corresponding to baryon mass resolutions of $190$\msun, $24$\msun, and $3$\msun, respectively.

Regardless of the physical property, we reach the same broad conclusion: there are no monotonic trends with resolution. For instance, while individual galaxies have their highest stellar mass at L16 (e.g. h219612), others do not (e.g. h311384). Of particular interest are the differentials between L15 and L16 quantities, as these suggest whether or not physical galaxy properties are well-converged at our fiducial L16 resolution level. While many galaxies show an increased or higher value of some property at L16 versus L15, roughly an equal number show the opposite trend. We therefore conclude that any resolution trends, if present, are sub-dominant to stochasticity effects i.e. `butterfly effect' type perturbations \citep{genel19,keller19}. Our high-redshift galaxies are particularly susceptible to small variations between different realizations, as the impact of effects such as a nuclear starburst strongly depends on its exact timing \citep[see also][]{borrow23}. This makes comparisons between resolution levels challenging.

Overall, we conclude that there are no strong resolution trends beyond stochastic variation. Differences between the three resolution levels give a sense of this underlying stochasticity. Some quantities are more sensitive than others. Stellar masses fluctuate by $0.1 - 0.5$\,dex between realizations, while 100\,Myr star formation rates vary by up to $\sim 2$\,dex. We also note that some galaxy properties, such as stellar half mass radius, are mainly sensitive to the timing of the measurement, and whether or not the galaxy has undergone any of its (handful of) rapid evolutionary moments.

\section{VESTRAL at $z=10$} \label{sec:appendix_z10}

\begin{figure*}
\centering
\includegraphics[angle=0,width=0.49\textwidth]{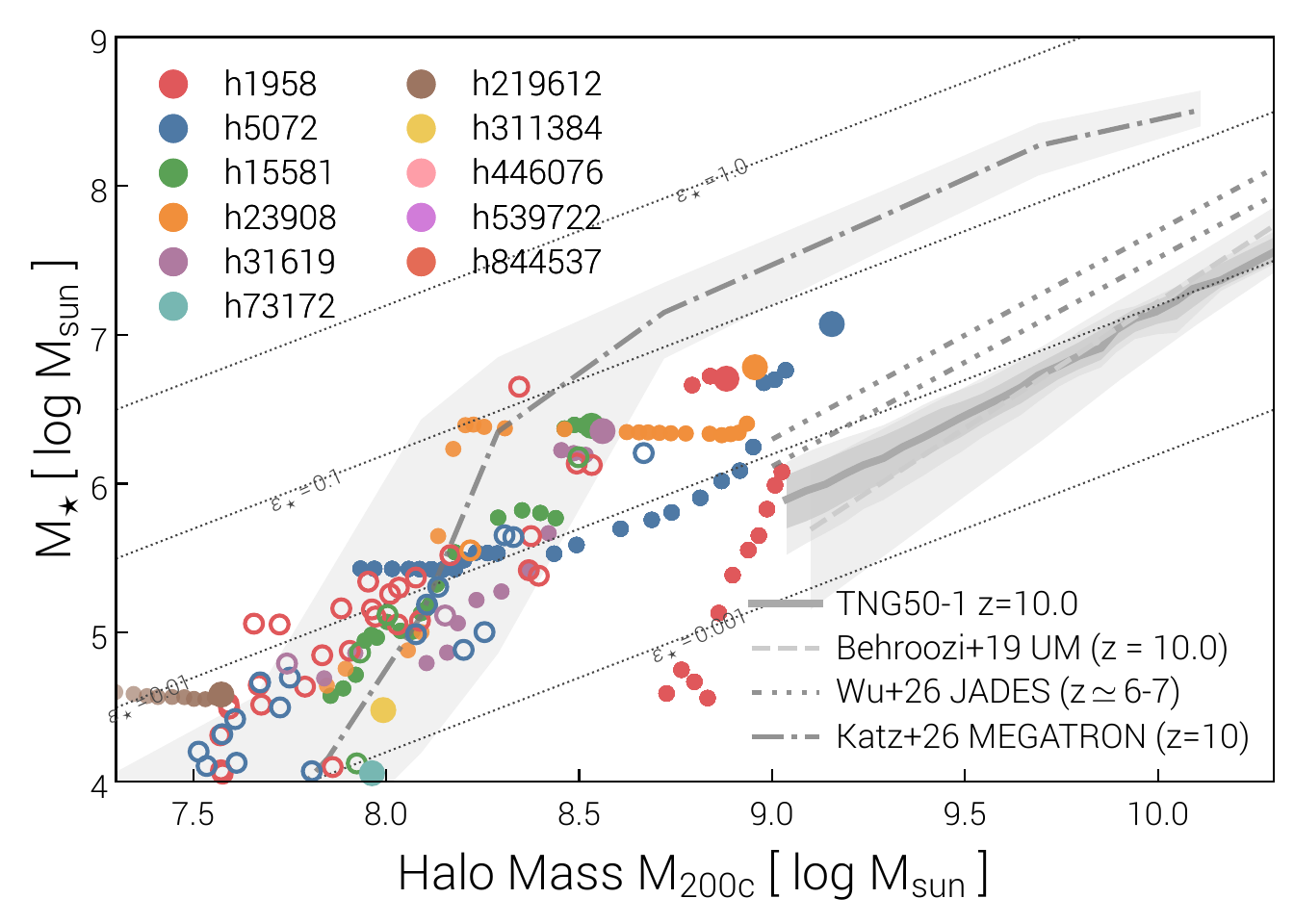}
\includegraphics[angle=0,width=0.49\textwidth]{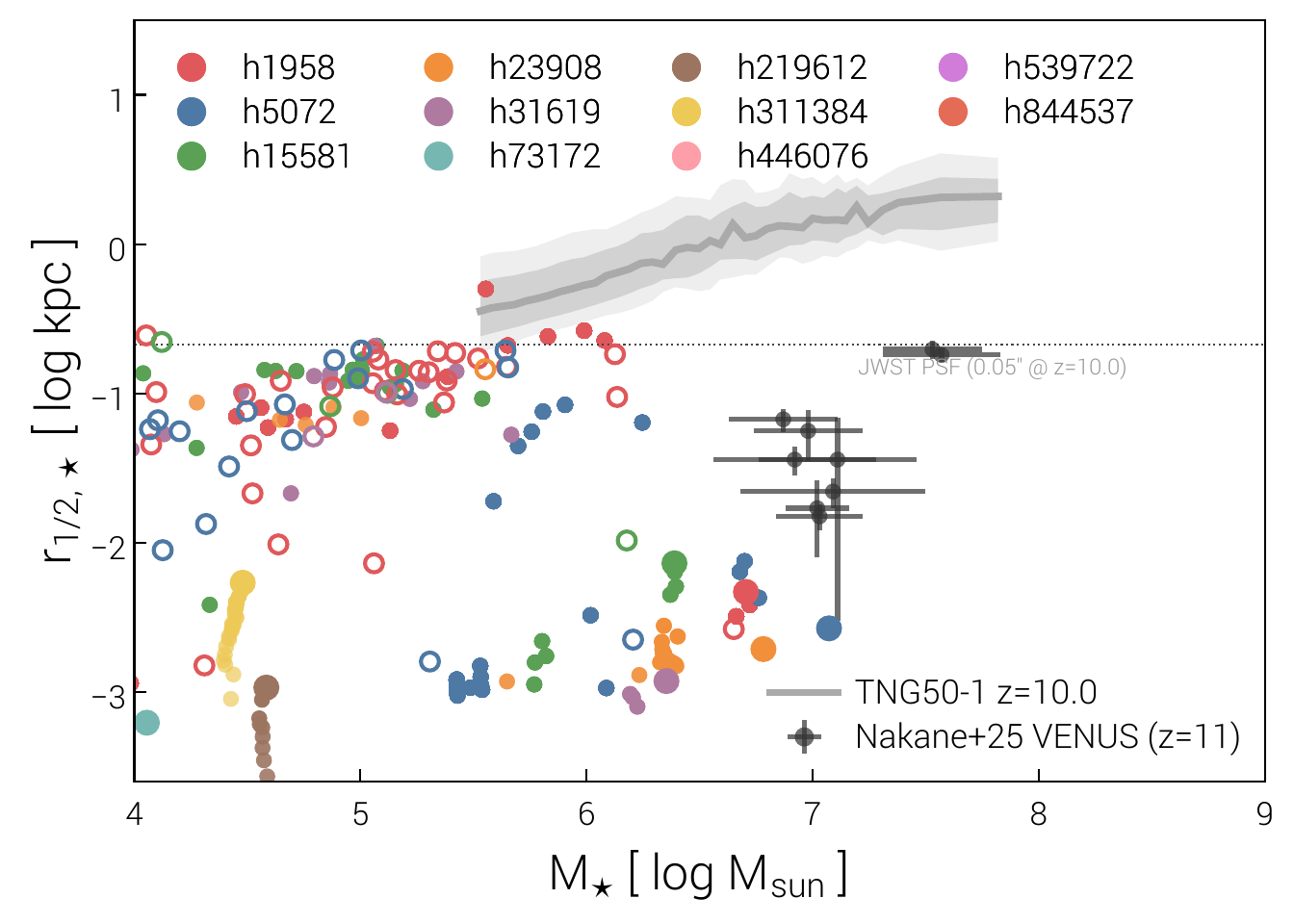}
\includegraphics[angle=0,width=0.49\textwidth]{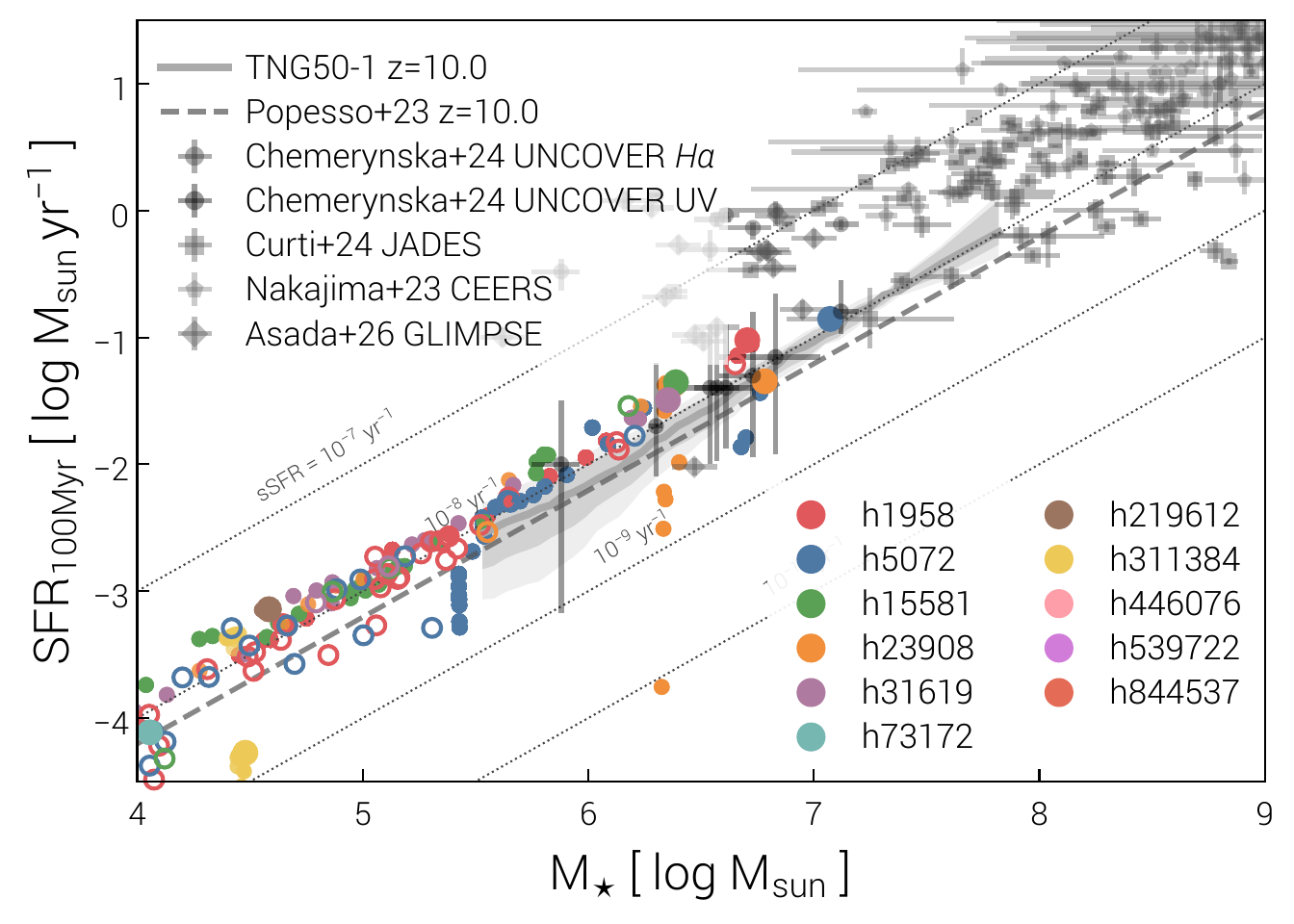}
\includegraphics[angle=0,width=0.49\textwidth]{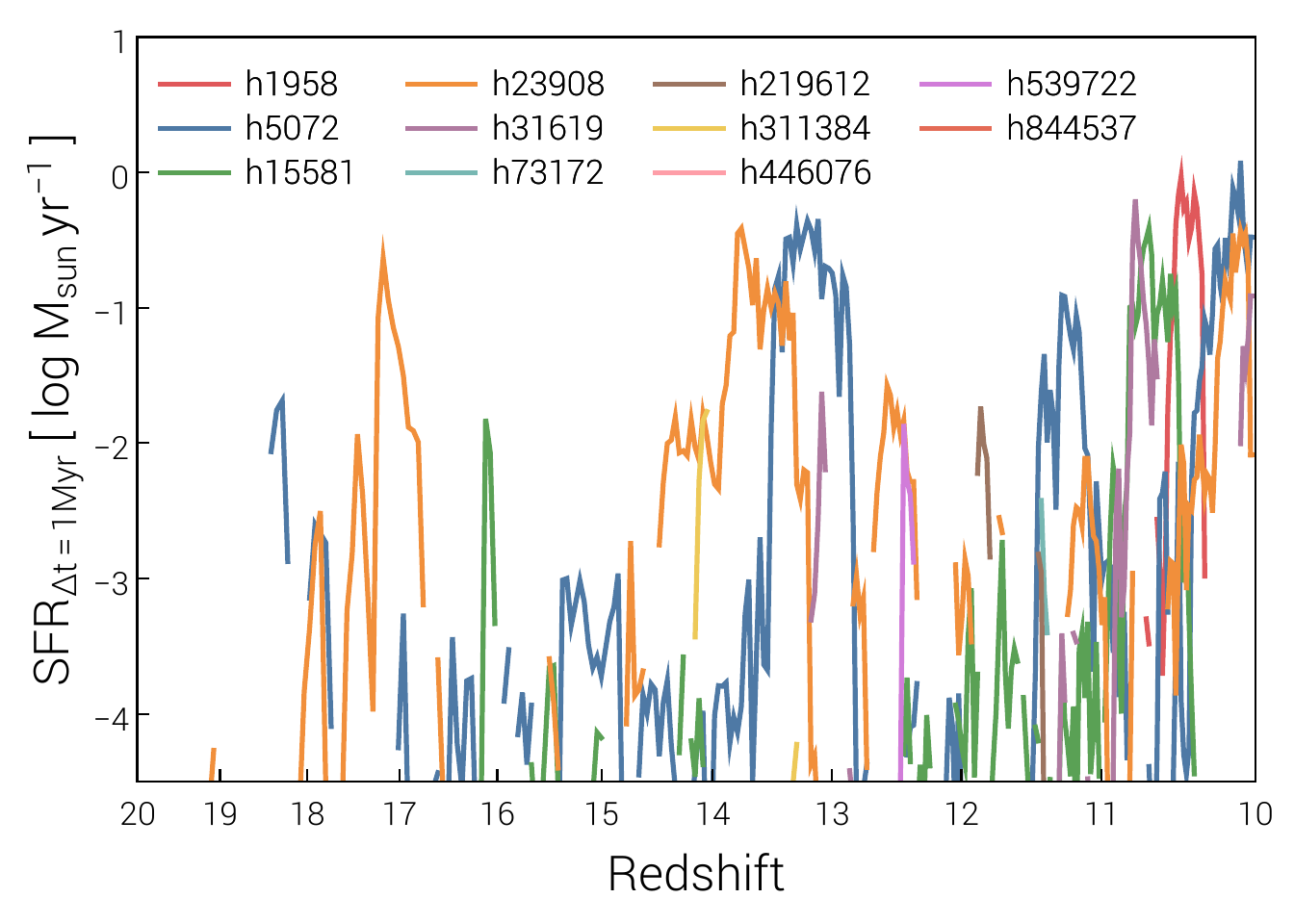}
\includegraphics[angle=0,width=0.49\textwidth]{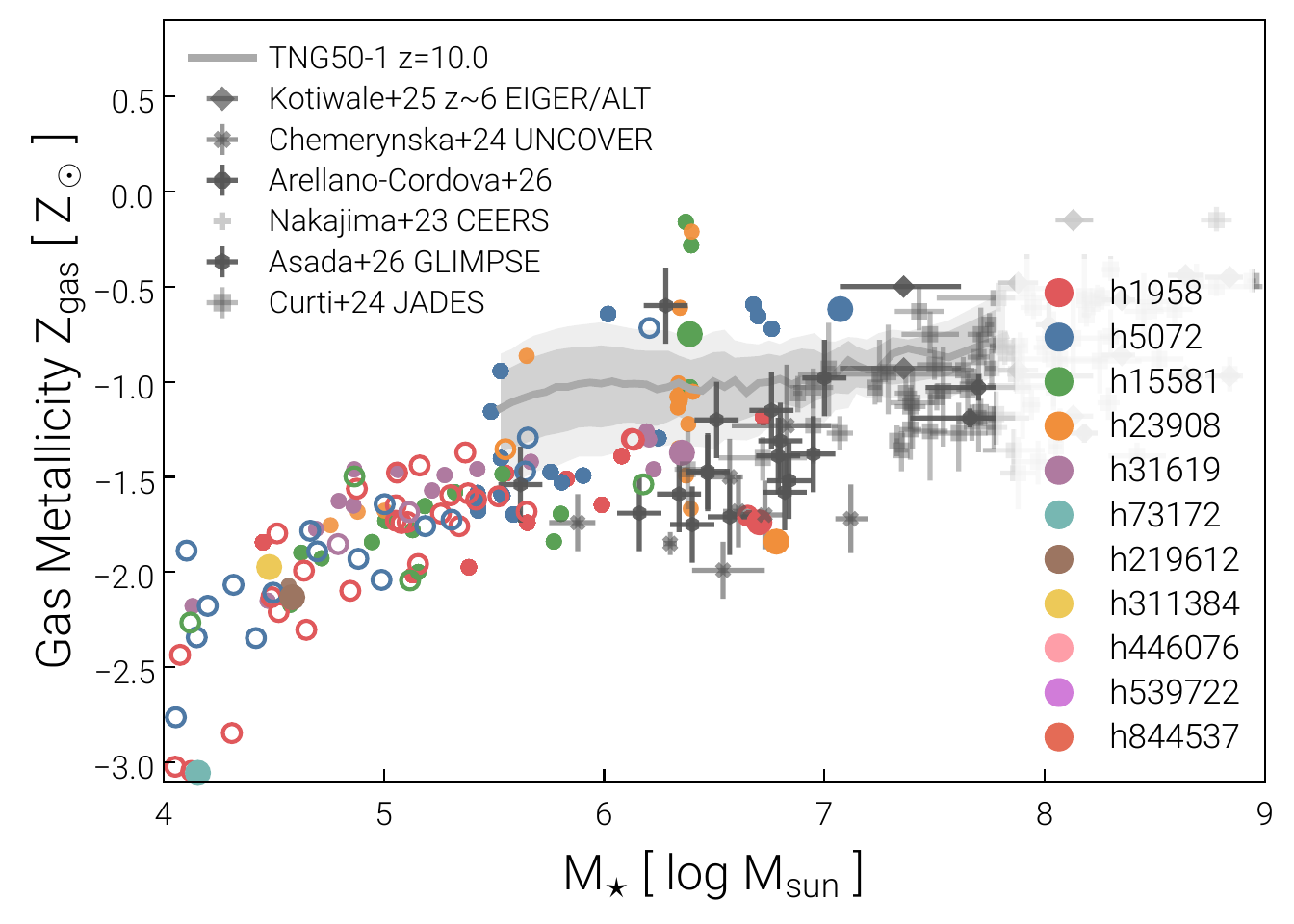}
\includegraphics[angle=0,width=0.49\textwidth]{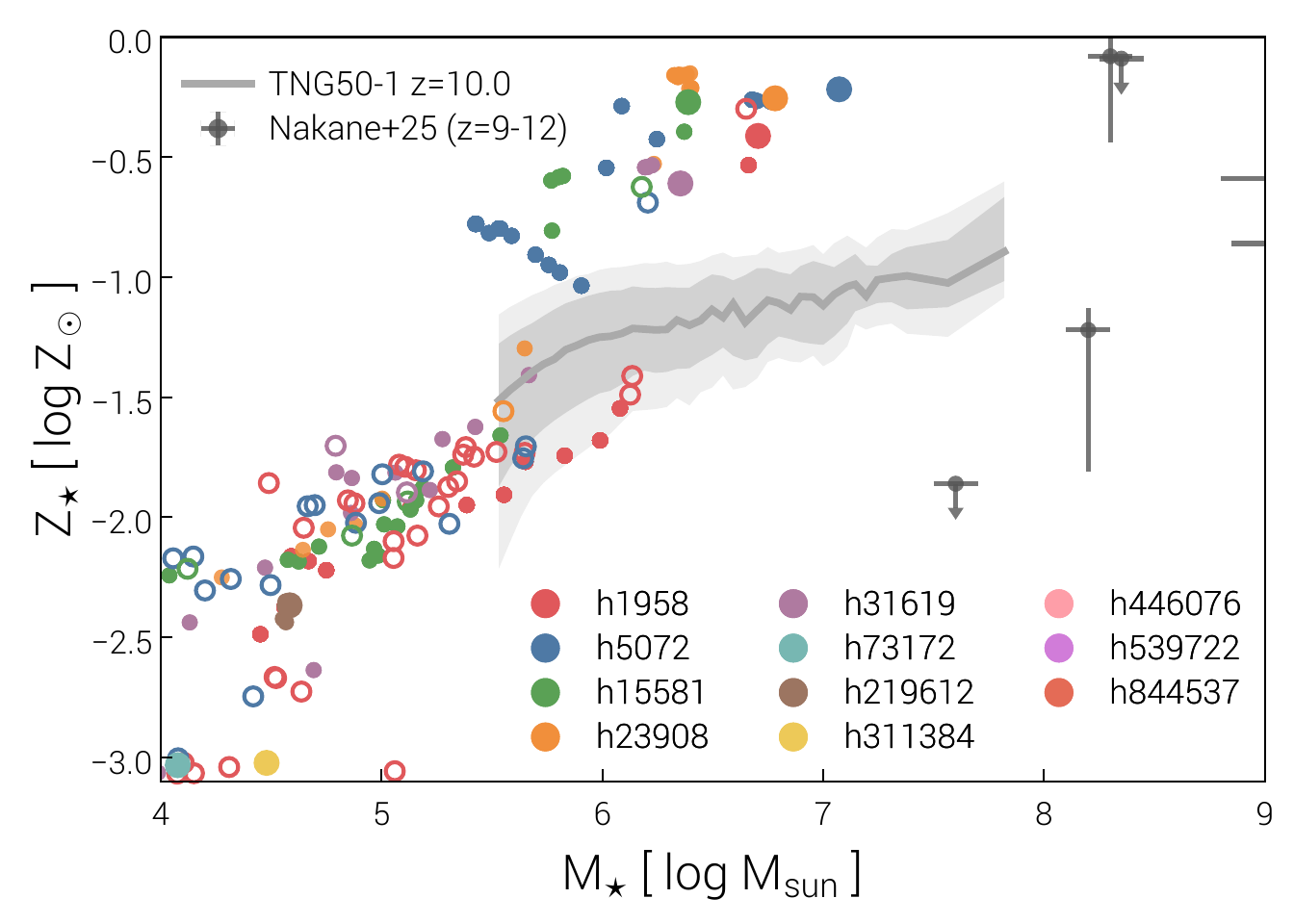}
\caption{ VESTRAL galaxies at $z=10$, and their progenitors up to $z=15$. Several analyses are repeated from the main text, showing the sample at $z=10$ instead of $z=5.5$, together with progenitors up to $z=15$. These are: the stellar-to-halo mass relation (top left, Figure \ref{fig_mstar}), the stellar half mass radii (top right, Figure \ref{fig_sizes}), the 100\,Myr time average star formation rates (middle left, Figure \ref{fig_sfr}), the star formation histories back to $z=20$ (middle right, Figure \ref{fig_sfr}), the gas-phase mass metallicity relation (lower left, Figure \ref{fig_metal}), and the stellar mass metallicity relation (lower right, Figure \ref{fig_metal}). The sample at this early epoch includes stellar masses up to $\sim 10^7$\msun, and active star formation histories extend back to $z \sim 17$.
 \label{fig_z10}}
\end{figure*}

Many galaxies in the VESTRAL sample are already formed at much earlier cosmic epochs. We briefly highlight the $z=10$ population, by repeating many of the same analyses as in the main text. Figure \ref{fig_z10} shows the stellar-to-halo mass relation (top left), the stellar half mass radii (top right), the 100\,Myr time average star formation rates (middle left), the star formation histories back to $z=20$ (middle right), the gas-phase mass metallicity relation (lower left), and the stellar mass metallicity relation (lower right). All symbols are the same as in the main text. We likewise include evolutionary tracks, from each $z=10$ galaxy back to $z=15$ in the same $\Delta z = 0.2$ steps.

At $z=10$, the age of the Universe is only 470\,Myr, and at $z=15$ it is 270\,Myr. Across these entire span of these two hundred million years, many of the progenitors of the $z=5.5$ VESTRAL galaxies are already present. By $z=10$, our sample contains stellar masses up to $\sim 10^7$\msun, star formation rates up to $\sim 0.1 \,\rm{M}_\odot \,\rm{yr}^{-1}$, and metallicities up to half solar. The star formation histories of these $z=10$ galaxies reveal episodic and bursty formation episodes of star formation that extend at least to $z \sim 18$, just 200\,myr after the Big Bang.

The VESTRAL simulations therefore also provide a rich sample of the very first galaxies for future analyses. These are also available at even higher numerical resolution than their lower redshift descendants, e.g. h73172, h31619, and h15581 are already available at L16 (3\msun baryon resolution), while h5072 and h1958 are already available at L15 (24\msun baryon resolution; not presented in this work).

\end{appendix}

\end{document}